\documentclass[aps,prl,twocolumn,superscriptaddress,showpacs,preprintnumbers,longbibliography]{revtex4-1}
\usepackage[colorlinks,bookmarks=false,citecolor=blue,linkcolor=red,urlcolor=blue]{hyperref}
\usepackage{physics}
\IfFileExists{pdfcolor.tex}{\input pdfcolor.tex}{}
\usepackage{colortbl,amsthm,txfonts}
\usepackage{verbatim}
\usepackage{graphicx}
\graphicspath{{figures/}}
\usepackage{epsfig}
\usepackage{dcolumn}
\usepackage{bm}
\usepackage{xcolor}
\usepackage{booktabs}
\usepackage{placeins}
\usepackage{float}
\newcommand{\tnem}{t_{\mathrm{nem}}}

\usepackage{amsmath,amssymb}

\usepackage{appendix}

\newcommand{\upa}{\uparrow}
\newcommand{\dna}{\downarrow}

\begin{document}

\title{Fluctuation-Stabilized Pair-Density Wave and Lifshitz transition of Bogoliubov Fermi surface in a Nematic d-Wave Superconductor}
\author{Amrutha N Madhusuthanan}
\author{Madhuparna Karmakar}
\email{madhuparna.k@gmail.com}
\affiliation{Department of Physics and Nanotechnology, 
SRM Institute of Science and Technology, 
Kattankulathur, Chennai 603203, India}

\date{\today}

\begin{abstract}
Pair-density waves (PDW) are usually associated with strong correlations or explicit time-reversal symmetry breaking, and their relation to electronic nematicity remains unsettled because mean-field treatments of nematic superconductors do not find them. We study a two-dimensional attractive extended Hubbard model with a Pomeranchuk-type $B_{1g}$ nematic distortion of the hopping, tuned by $t_{\rm nem}$, using static path approximation Monte Carlo that retains thermal pairing-field fluctuations, supported by variational mean-field theory. As nematicity increases, the pairing symmetry evolves, in the energy minimization, from $d+is$ through $d_{x^2-y^2}$ at the self-dual point $t_{\rm nem}=1.0$ to a gapless extended $s_{\pm}$ state, with Lifshitz transitions of the Bogoliubov Fermi surface (BFS). In sharp contrast to mean field, fluctuations stabilize a ${\bf q}=(0,\pi)$ PDW over an intermediate window centered on the self-dual point, where the system is a set of weakly coupled one-dimensional chains. A uniform state reappears at strong nematicity, where $T_c$ rises to nearly three times its value without nematicity. A Zeeman field turns the PDW into a polarized PDW and then into a two-dimensional Larkin-Ovchinnikov phase, before the normal state is reached. We identify the BFS, density-of-states and gap-map signatures of each phase, which ARPES, QPI and tunneling measurements can test.
\end{abstract}

\maketitle

\textit{Introduction:}
Finite-momentum pairing has attracted sustained interest since the proposals of Fulde and Ferrell and of Larkin and Ovchinnikov~\cite{larkin1964,fulde1964}. In the conventional route, the Cooper pairs acquire a center-of-mass momentum because time-reversal symmetry (TRS) is broken explicitly. This happens either through an applied Zeeman field in solid-state systems~\cite{casalbuoni2004,matsuda2007,vorontsov2005,zhou2009} or through a population imbalance in ultracold Fermi gases~\cite{karmakar_pra2016,karmakar_pra2018}. Its field-free, correlation-driven counterpart is the pair-density wave (PDW), in which spatially modulated pairing arises without explicit TRS breaking. The PDW has been studied extensively in theory~\cite{agterberg2020,fradkin_rmp2015,berg2009,himeda2002,berg2009njp,lee2014} and has now been seen in experiment in cuprates~\cite{hamidian2016,ruan_natphys2018,edkins_science2019,du_nature2020,chen_pnas2022}, iron-based superconductors~\cite{kong2025,zhao_nature2023,liu_nature2023}, kagome materials~\cite{chen_nature2021,deng_nature2024} and other systems~\cite{davis_science2021,gu_nature2023,wei_prb2024}. Stabilizing a PDW generally requires a reconstructed band structure with an anisotropic Fermi surface, which breaks the lattice symmetry~\cite{berg2009,papaj2026}.

Electronic nematicity is among the most important sources of such Fermi-surface anisotropy, alongside externally applied strain and multi-orbital interactions. A nematic state breaks the fourfold rotational symmetry of the lattice down to twofold. From the itinerant viewpoint, it is the Pomeranchuk instability of the Fermi liquid in the $d$-wave ($B_{1g}$) channel~\cite{pomeranchuk1958}, which spontaneously deforms the Fermi surface~\cite{kivelson1998,oganesyan2001,halboth2000,yamase2000,fradkin2010}. This instability has been analyzed in Hubbard-type and $t$-$J$ models~\cite{halboth2000,yamase2000,valenzuela2001,hankevych2002,neumayr2003,metzner2003,khavkine2004,yamase2005,lawler2006,nag2026} and is closely tied to quasi-one-dimensional Fermi surfaces~\cite{halboth2000,yamase2000}. Nematicity is observed widely in cuprates~\cite{ando2002,hinkov2008,daou2010,lawler2010} and iron-based superconductors~\cite{fernandes2014,chu2010,fernandes2012,chubukov2016,liang2014,chuang2010,kasahara2012,fernandes2013}. In both families it competes and cooperates with superconductivity (SC), and it is part of the phase diagram~\cite{kivelson2003,vojta2009,lederer2015,yamase2007}. In FeSe, tuning the parent state between a normal and a nematic metal changes the SC pairing symmetry~\cite{matsuda_sciadv2018}. In doped FeSe$_{1-x}$S$_x$, quasiparticle interference (QPI) and scanning tunneling spectroscopy (STS)~\cite{neto_natphys2024,matsuda_sciadv2018}, together with angle-resolved photoemission spectroscopy (ARPES) on iron chalcogenides~\cite{lu_natcom2015,lee_prl2016}, reveal a strongly anisotropic SC gap, which connects the Fermi-surface anisotropy produced by nematicity, and hence the structure of the Bogoliubov Fermi surface (BFS), to the observed modulation of the SC gap.
\begin{figure}
\includegraphics[height=6cm,width=8cm,angle=0]{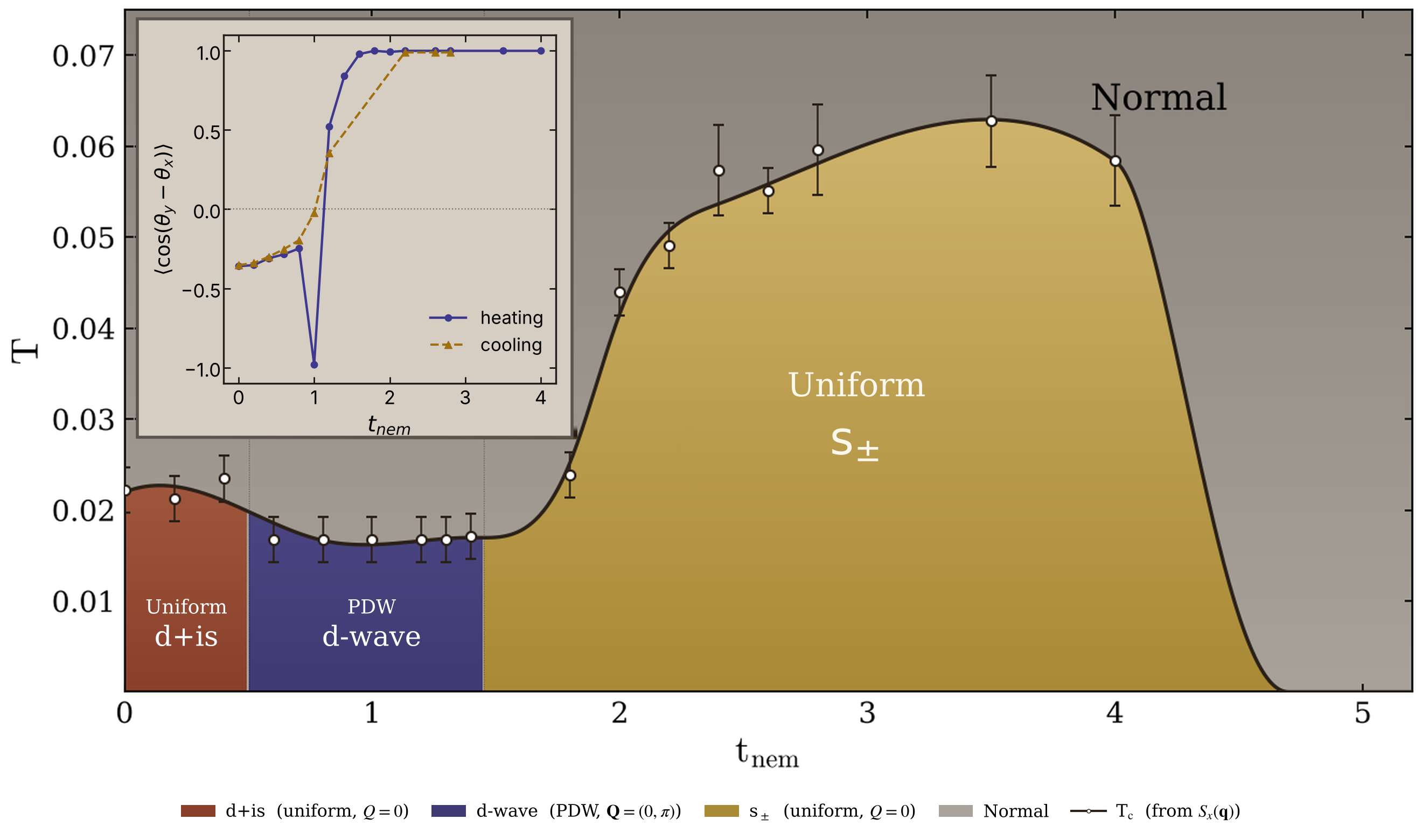}
\caption{Thermal phase diagrams of the nematic superconductor. $t_{nem}-T$ plane at $h=0$, showing the $d+is$, $d$-wave (${\bf Q}=(0,\pi)$) and extended $s$-wave ($s_{\pm}$) phases, with the symmetry labels taken from the energy minimization. The points with error bars are the $T_c$ values obtained from $S_x({\bf q})$, and the lines are guides to the eye.}
\label{fig1}
\end{figure}

Theory has treated the interplay of nematicity, SC and Fermi-surface deformation with mean-field theory (MFT)~\cite{yamase2005,fernandes2014,yamase2007,diazreynoso2026}, renormalization-group (RG) and functional-RG methods~\cite{halboth2000,shankar1994,metzner2012,eberlein2014}, and Landau theory~\cite{oganesyan2001,yamase2005}. These approaches yield $d$-wave, $s$-wave and $d+is$ pairing as the main SC phases. They also suggest that an anisotropic Fermi surface can seed hidden finite-momentum instabilities that compete with uniform $d$-wave pairing~\cite{agterberg2020,berg2009}. More recently, MFT on a multiband low-energy model reproduced the SC gap modulations measured in doped FeSe~\cite{neto_natphys2024}. However, MFT cannot access states that are stabilized by fluctuations, and the role of thermal fluctuations in selecting a finite-momentum paired ground state in a nematic superconductor has remained open.

In this Letter, we show that non-perturbative thermal fluctuations stabilize a robust PDW in a two-dimensional (2D) nematic $d$-wave superconductor. An effective attractive interaction produces inter-site $d$-wave pairing in our model Hamiltonian. Lattice nematicity enters through momentum-dependent hopping integrals, which realize a Pomeranchuk-type $B_{1g}$ distortion of the Fermi surface. We treat the pairing field with static path approximation (SPA) Monte Carlo~\cite{karmakar_pra2016,karmakar_pra2018,karmakar_jpcm2020,ciuchi_scipost2021,fratini_prb2023,kivelson_pans2023,mayr_prl2005,tarat_epjb2015,karmakar_prr2022,karmakar_prr2025,kumar_epjb2006,karmakar_prb2016,karmakar_jpcm2024}, supported by variational MFT. Fig.~\ref{fig1} summarizes the thermal phase diagram in the nematicity--temperature ($t_{\rm nem}$--$T$) plane. Our thermodynamic and spectroscopic signatures show the following: (i) As nematicity increases, the SC pairing symmetry evolves from $d+is$ through $d_{x^2-y^2}$ to extended $s_{\pm}$-wave, accompanied by Lifshitz transitions of the BFS~\cite{agterberg2017,brydon2018,lifshitz1960}. (ii) Over an intermediate range of $t_{\rm nem}$, centered on the self-dual point where the system becomes quasi-one-dimensional, low-energy fluctuations stabilize a PDW ground state. This is in sharp contrast to MFT, which does not find it. (iii) A Zeeman field drives the PDW into a polarized PDW and then into a 2D Larkin-Ovchinnikov (LO) phase.

Our single-band model does not capture the multiband nature of the iron-based superconductors. It does, however, give a microscopic handle on how nematic Fermi-surface anisotropy and fluctuations can stabilize finite-momentum pairing. It also predicts sharp spectroscopic signatures that ARPES, QPI and tunneling-conductance measurements can test.

\textit{Theoretical model:} We model the system using a single-band extended attractive Hubbard Hamiltonian on a two-dimensional square lattice with a Pomeranchuk-type ($B_{1g}$) nematic anisotropy \cite{pomeranchuk1958,kivelson1998,oganesyan2001,halboth2000,yamase2000,fradkin2010,valenzuela2001,hankevych2002,neumayr2003,metzner2003,khavkine2004,yamase2005,lawler2006}, 
\begin{eqnarray}
\hat{H} &=& -\sum_{\langle ij\rangle,\sigma}(t_{ij}+t_{\mathrm{nem}}\eta_{ij})(\hat{c}_{i,\sigma}^{\dagger}\hat{c}_{j,\sigma}+\mathrm{h.c.}) \nonumber\\
&&- |U|\sum_{\langle ij\rangle}\hat{n}_{i}\hat{n}_{j}-\sum_{i,\sigma}(\mu+\sigma h)\hat{n}_{i,\sigma},
\label{eq:ham}
\end{eqnarray}
where $t_{ij}=t=0.5$ is the isotropic nearest-neighbor hopping amplitude and sets the reference energy scale of the system. All energies ($t_{\rm nem}$, $|U|$, $\mu$, $h$) and the temperature $T$ quoted in this work are absolute numbers in this unit system, so that $t_{\hat y}$ vanishes at $t_{\rm nem}=1.0$. The spin-independent anisotropic hopping describes the $d_{x^{2}-y^{2}}$ nematic distortion of the lattice \cite{halboth2000,yamase2000,ando2002,hinkov2008,daou2010,lawler2010,fernandes2014}, with $t_{\mathrm{nem}}$ quantifying the strength of the deformation. The momentum-dependent hopping elements read as $t_{\hat{x}}=t+t_{\mathrm{nem}}/2$ and $t_{\hat{y}}=t-t_{\mathrm{nem}}/2$. The Zeeman magnetic field $h$ introduces a population imbalance between the two spin species and can favor finite-momentum paired Fulde-Ferrell-Larkin-Ovchinnikov (FFLO) phases \cite{fulde1964,larkin1964,karmakar_pra2016,karmakar_pra2018,karmakar_jpcm2020,casalbuoni2004,matsuda2007,vorontsov2005,zhou2009}. The $d_{x^{2}-y^{2}}$-wave superconducting (SC) pairing is brought in via the effective nearest-neighbor attractive interaction $|U|>0$, the chemical potential $\mu$ controls the fermionic number density in the system (see SM). 

The model is made numerically tractable by treating the four-fermion interaction term via Hubbard-Stratonovich (HS) decomposition \cite{hs1,hs2}, introducing a fluctuating complex scalar auxiliary field $\Delta_{ij}=|\Delta_{ij}|e^{i\theta_{ij}}$ which couples to the spin-singlet pairing operator $(\hat{c}_{i\uparrow}\hat{c}_{j\downarrow}+\hat{c}_{j\uparrow}\hat{c}_{i\downarrow})$. For most of our calculations the pairing amplitude is fixed as $|\Delta_i^x|=|\Delta_i^y|=|\Delta_i|$, while the corresponding phases $\theta_i^x$ and $\theta_i^y$ are allowed to fluctuate independently. Further, a different protocol of $|\Delta_i^x| \neq |\Delta_i^y|$ and $\theta_i^{x} \neq \theta_i^y$ has been verified for the stability of the phases. (see SM) The relative phase $\theta_{rel}=\theta_i^y-\theta_i^x$ distinguishes between the $d_{x^{2}-y^{2}}$-wave ($\theta_{rel}=\pi$) and extended $s$-wave ($\theta_{rel}=0$) pairing symmetries.

Our primary numerical approach to the finite temperature physics is the static path approximation (SPA) Monte Carlo which treats the bosonic auxiliary field as a classical variable and maps the Hamiltonian onto an effective spin-fermion model \cite{ciuchi_scipost2021,fratini_prb2023,kivelson_pans2023, mayr_prl2005,tarat_epjb2015,karmakar_pra2016,karmakar_pra2018,karmakar_jpcm2020,karmakar_prr2022,karmakar_prr2025,kumar_epjb2006,karmakar_prb2016,karmakar_jpcm2024}. 
For the ground state, SPA is supplemented by a set of variational mean-field theory (MFT) calculations, with the SC pairing field amplitude, relative phase and center-of-mass pairing momentum serving as variational parameters for the minimization of the free energy (see SM).
\begin{figure}
\includegraphics[height=6cm,width=8cm,angle=0]{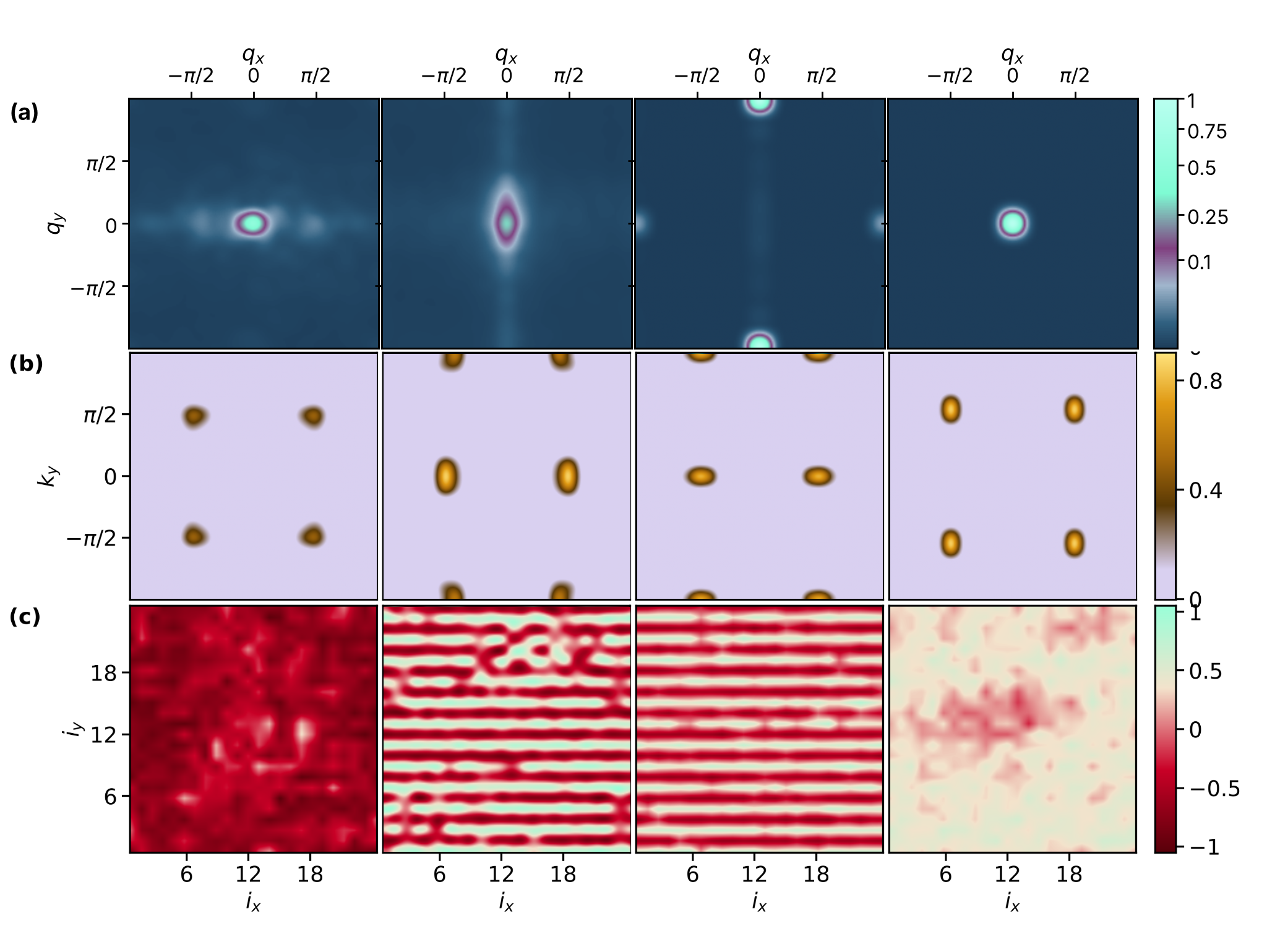}
\caption{Momentum and real space signatures of the pairing symmetry at $T=0.005$ and $h=0$, for $t_{nem}=0$, $0.6$, $1.0$ and $2.4$ (left to right). (a) Pairing field structure factor $S({\bf q})$, (b) low energy spectral weight $A({\bf k},0)$ mapping the Fermi surface, and (c) real space maps of the signed pairing field $\vert\Delta_{i}\vert\cos\theta_{i}^{x}$ from a single Monte Carlo snapshot.}
\label{fig2}
\end{figure}

The thermodynamic phases and transition scales are quantified in terms of: (i) the pairing field structure factor $S(\mathbf{q})=(1/N)\sum_{ij}\langle\Delta_i\Delta_j^{*}\rangle e^{i\mathbf{q}\cdot(\mathbf{r}_i-\mathbf{r}_j)}$, (ii) the spin-resolved single-particle density of states (DOS), $N^{\sigma}(\omega)$,  (iii) the net magnetization $m=(1/N)\sum_i\langle\hat{n}_{i\uparrow}-\hat{n}_{i\downarrow}\rangle$, (iv) real-space maps of the SC pairing field amplitude $|\Delta_i|$, the signed pairing field $|\Delta_i|\cos\theta_i^{x}$ and the local magnetization $m_i=\langle\hat{n}_{i\uparrow}-\hat{n}_{i\downarrow}\rangle$, (v) the spin-resolved low-energy spectral weight distribution $A^{\sigma}(\mathbf{k},0)$, mapping out the Fermi surface and (vi) SC gap map ($\Delta_k$) (see SM). Here, $N=L^{2}$ is the total number of lattice sites. SPA Monte Carlo simulations are carried out at $\vert U \vert = 4.0$ in the grand canonical ensemble with $\mu=-0.2$ ($n \sim 0.9$), on a square lattice of size $L=24$ and 
$L=40$. 

\textit{The ground state:} Fig.~\ref{fig1} maps out the nematicity tuned superconducting transition in the $t_{nem} - T$-plane. The ground state superconducting phases are demarcated based on two primary quantifiers, 
(i) the pairing wave vector and (ii) the pairing state symmetry. Fig.~\ref{fig1} shows that the regime of weak nematicity $0 < t_{nem} \lesssim t_{nem}^{c1} \sim 0.5$ corresponds to a uniform ${\bf q} = 0$ paired superconducting state which gives way to a ${\bf q} = (0, \pi)$ paired 
PDW state~\cite{agterberg2020,fradkin_rmp2015,berg2009,himeda2002,berg2009njp,lee2014,hamidian2016,kong2025,durrnagel2026,papaj2026} stabilized over the regime $t_{nem}^{c1} < t_{nem} \lesssim t_{nem}^{c2} \sim 1.5$. A re-entrant ${\bf q} = 0$ phase is observed 
in the strong nematicity regime $t_{nem}^{c2} < t_{nem} \lesssim t_{nem}^{c3} \sim 4.7$, before it gives way to the normal state. We understand 
these phases based on the thermodynamic and spectroscopic signatures at $T = 0.005$ shown in Fig.~\ref{fig2} at the representative $t_{nem}$. 
The $x$-component of the pairing field structure factor ($S_{x}(\bf q)$) shows a sharp peak at ${\bf q} = (0, 0)$ at $t_{nem} = 0$ (Fig.~\ref{fig2}(a)) corresponding to a spatially uniform, phase cohered SC state as observed from the real-space $\Delta_{ij}$ map in Fig.~\ref{fig2}(c). The underlying Bogoliubov Fermi surface typifies a $d_{x^{2}-y^{2}}$-wave symmetry with spectral weight at the point nodes ($\pm \pi/2, \pm \pi/2$), Fig.~\ref{fig2}(b). 

Across $t_{nem}^{c1}$ the optimal pairing momentum switches discontinuously from ${\bf q} = (0, 0)$ to ${\bf q} = (0, \pi)$ and the nodal points of the $d$-wave state inflate into Bogoliubov Fermi pockets~\cite{agterberg2017,brydon2018}. For ${\bf q} = (0, \pi)$ the gap, with a relative phase of $\pi/2$ between $x$ and $y$ bonds in the energy minimization (variational MFT), has $\vert \Delta_{\bf k}\vert^{2} \propto \cos^{2} k_{x} + {\sin^{2} k_{y}}$ and vanishes only at four isolated points, so the gap zeros change from lines to points. The finite pairing momentum makes the spectrum asymmetric and opens pockets around these points. The BFS is shown in Fig.~\ref{fig2}(b) at $t_{nem} = 0.6$ with elliptic hot-spots at $(\pm \pi/2, \pm \pi)$ and $(\pm \pi/2, 0)$. The ${\bf q} {\neq} 0$ pairing of the PDW state is observed in the $S_{x}(\bf q)$ maps (Fig.~\ref{fig2}(a)) and in 1D real-space modulation as shown in Fig.~\ref{fig2}(c). At $t_{nem}=0.6$ the weight in $S_{x}({\bf q})$ sits at ${\bf q}\approx(0,0.17\pi)$, elongated along $q_y$. The ${\bf q} = (0, \pi)$ pairing corresponds to the real space order parameter $\Delta_{i, i+\hat x} = \Delta_{0}\cos(\pi i_{y}) = \Delta_{0}(-1)^{i_{y}}$, i. e. uniform in $x$ and alternating sign row by row in $y$. 
\begin{figure}
\includegraphics[height=7cm,width=8.3cm,angle=0]{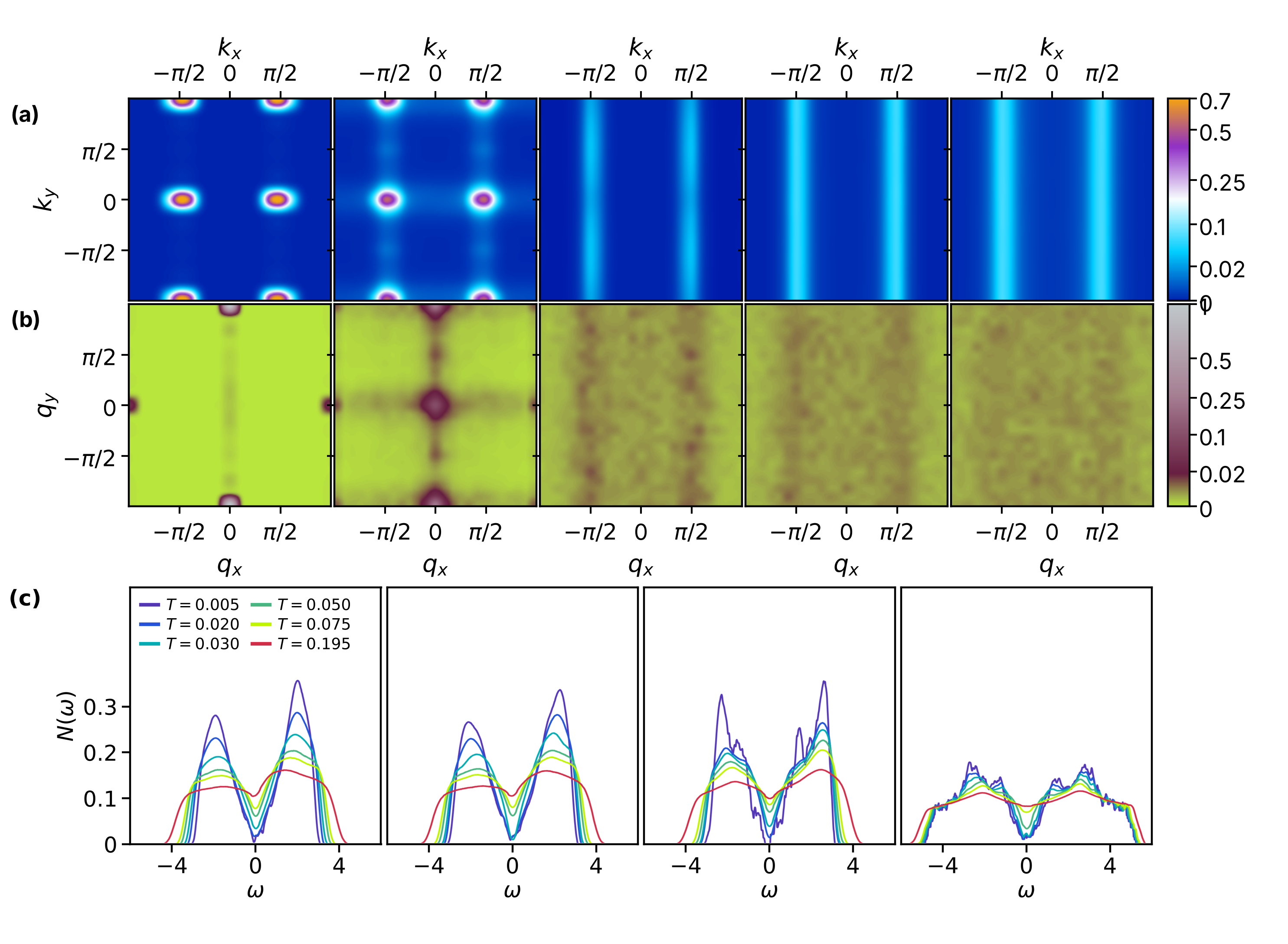}
\caption{Temperature evolution of the momentum space signatures at $t_{\rm nem}=1.0$ and $h=0$, for $T=0.005$, $0.010$, $0.030$, $0.050$ and $0.105$ (left to right). (a) Low energy spectral weight $A({\bf k},0)$ mapping the Fermi surface, and (b) pairing field structure factor $S({\bf q})$. (c) Density of states $N(\omega)$ for $t_{\rm nem}=0$, $0.4$, $1.0$ and $2.4$ (left to right), for $T=0.005$, $0.020$, $0.030$, $0.050$, $0.075$ and $0.195$.}
\label{fig3}
\end{figure}

$t_{nem} = 1.0$ corresponds to a special point wherein the hopping along the $y$-direction vanishes and the system now represents 
a set of decoupled 1D chains along the $x$-direction. The hot spots shrink and are pinned to $k_{x} = \pm \pi/2$. With $k_{y} = 0$ the ${\bf q} = (0, \pi)$ and ${\bf q} = (0, 0)$ give identical spectra and shifting $k_{y}$ by $\pi/2$ maps one to the other. The BFS along with the ${\bf q} \neq 0$ paired $S_{x}(\bf q)$ and spatially modulated real-space maps are shown in Fig.~\ref{fig2}. The Bogoliubov Fermi pockets grow with $t_{nem}$ and at $t_{nem}^{c2}$ the PDW to uniform SC transition is accompanied by another first-order BFS Lifshitz transition~\cite{lifshitz1960} wherein the Fermi pockets revert back to elliptic (along $y$-axis) point-like nodes at ($\pm \pi/2, \pm \pi/2$). For the representative $t_{nem} = 2.4$ the nodal Fermi surface is shown in Fig.~\ref{fig2}(b). The robust ${\bf q} = 0$ peak in the $S_{x}(\bf q)$ map (Fig.~\ref{fig2}(a)) quantifies the uniform superconducting state with large $\Delta_{ij}$ as shown in Fig.~\ref{fig2}(c). We understand this re-entrance as follows: the hopping is symmetric at $t_{nem} = 1.0$ where it vanishes for $y$-direction and flips sign at $t_{nem} > 1.0$.  Close to this self-dual point the system is nearly (quasi) 1D with (weakly) $y$-coupled 1D chains. The weak inter-chain coupling makes a sign-alternating arrangement along $y$ energetically less expensive, a $(0, \pi)$ pairing can therefore be stabilized in this regime via thermal fluctuations. At $t_{nem} = 1.0$ the $(0, \pi)$ and $(0, 0)$  pairing are energetically degenerate. The PDW regime is therefore roughly centered around the self-dual point. Away from this self dual point a uniform pairing is stabilized both at the weak and the strong $t_{nem}$. The absence of fluctuations in the MFT thus explains the absence of the PDW in the mean field phase diagram (see SM and discussion section).  At still higher $t_{nem}$ the Bogoliubov Fermi pockets are stretched to Fermi arcs, the nodal lines of $\Delta_{x} \cos k_{x} + \Delta_{y}\cos k_{y}$ cut across these arcs. At $t_{nem} \approx t_{nem}^{c3}$ the Fermi surface is two open sheets along $k_{y}$ and the nodal lines cross them once per quarter because the sign of $\Delta_{\bf k}$ must flip along a sheet that runs from near $k_{y} = 0$ to $k_{y} = \pi$ (see SM).  

We next analyze these phases in terms of the SC gap symmetry. The inset of Fig.~\ref{fig1} shows relative phase between the $x$ and $y$ directions as a function of $t_{nem}$. The symmetry labels used in this work come from the energy minimization (variational MFT, see SM), which gives a $d+is$ state for $t_{nem}<1.0$ and a purely $d$-wave state only at $t_{nem}=1.0$. The raw restricted MC configurations (heating run, $T=0.005$) give the following. For $t_{nem} \leq 0.4$ the state is a TRS breaking $d + is$ state with $\langle \cos(\theta_{y}-\theta_{x})\rangle$ ranging from $-0.48$ to $-0.33$ and the corresponding relative angle $\theta_{rel} = \theta_{y}-\theta_{x}$ being $\sim 119^{\circ}$ to $\sim 109^{\circ}$. The corresponding distribution of $\theta_{rel}$ shows two broad peaks at $\theta_{rel}\approx 0.6\pi$--$0.7\pi$ and $\approx 1.3\pi$--$1.4\pi$ for $t_{nem}\leq 0.4$, which merge into a single peak at $\pi$ for $0.6 \leq t_{nem} < 1.0$, where $\langle \cos(\theta_{y}-\theta_{x})\rangle$ lies between $-0.82$ and $-0.94$, so in the MC configurations the phase is close to $d$-wave there (see SM). We note that on a square lattice the $d_{x^{2}-y^{2}}$ and $s$-wave channels belong to different symmetry classes and cannot mix, but the nematic distortion 
lowers the fourfold rotational symmetry to a twofold one, and then the two channels are allowed to mix and even replace each other \cite{fradkin2010,fernandes2014}. At the self-dual point $t_{nem} = 1.0$, the restricted MC ($\vert\Delta_x\vert=\vert\Delta_y\vert$) gives purely $d$-wave pairing with $\langle \cos(\theta_{y}-\theta_{x})\rangle \approx -0.95$ and  $\theta_{rel} = \theta_{y}-\theta_{x} \approx 180^{\circ}$ with $\theta_{rel}$ distribution peaking sharply at $\pi$ (see SM). This is the result for equal amplitudes; in the free MFT $\vert\Delta_x\vert=0$ at this point (see SM). For $t_{nem} > 1.0$ the pairing symmetry undergoes a crossover through the $d+is$ state ($1.0 < t_{nem} \lesssim 1.5$, with $\langle \cos(\theta_{y}-\theta_{x})\rangle = -0.81$ and $-0.08$ at $t_{nem}=1.2$ and $1.4$) to a gapless extended $s$-wave ($s^{\pm}$) state for $t_{nem} > t_{nem}^{c2}$ with $\langle \cos(\theta_{y}-\theta_{x})\rangle$ ranging between $0.72$ to $0.94$ for $t_{nem} \geq 1.6$, the corresponding $\theta_{rel} = \theta_{y}-\theta_{x}$ ranges between $\approx 44^{\circ}$ to $\approx 20^{\circ}$ \cite{mazin2008,kuroki2008}. The corresponding $\theta_{rel}$ peaks are at $\approx \pi$ for $t_{nem}=1.2$ and at $\approx 0$ for $t_{nem} \geq 1.6$, while at $t_{nem}=1.4$ the distribution is weak and broad with its maximum near $\pi$ (see SM). 

\textit{Thermal scales and phases:} The thermal scale shown in Fig.~\ref{fig1} quantifies the SC transition temperature $T_{c}$, estimated from the temperature dependence of the pairing field structure factor $S_x({\bf q})$. Across $T_{c}$ the (quasi) long range SC phase coherence is destroyed via second order Berezinskii-Kosterlitz-Thouless (BKT) transition \cite{berezinskii1971,kosterlitz1973,mermin1966}. For $t_{nem} < t_{nem}^{c1}$ the $T_c$ is close to its $t_{nem}=0$ value of $\approx 0.022$, with only a small non-monotonic variation. Across the PDW regime $t_{nem}^{c1} < t_{nem} \lesssim t_{nem}^{c2}$ the $T_{c}$ drops down to $\approx 0.017$ and is almost independent of $t_{nem}$. $T_{c}$ rises sharply in the regime $t_{nem}^{c2} < t_{nem} \lesssim t_{nem}^{c3}$, reaching a maximum of $\approx 0.063$ at $t_{nem} \approx 3.5$, which is nearly three times its value at $t_{nem}=0$. Further increase in $t_{nem}$ progressively destroys it and $T_{c}$ drops to zero at $t_{nem} \approx 4.7$. The magnitude of the $T_{c}$ is dictated by the phase fluctuations of the competing correlations. At weak and intermediate $t_{nem}$ fluctuations from the ${\bf q} = (0, 0)$ and $(0, \pi)$ compete with each other and the corresponding soft modes suppress the $T_{c}$. At $t_{nem} > t_{nem}^{c2}$ the pairing is locked to ${\bf q} = (0, 0)$ and $\theta_{rel} \approx 0$ (for $t_{nem} \gtrsim 1.6$), the competing fluctuations are absent in this regime and the $T_{c}$ rises rapidly with $t_{nem}$. At $t_{nem} \sim t_{nem}^{c3}$ the pairing amplitude is strongly suppressed, bringing down the $T_{c}$. 
\begin{figure}
\includegraphics[height=12cm,width=8cm]{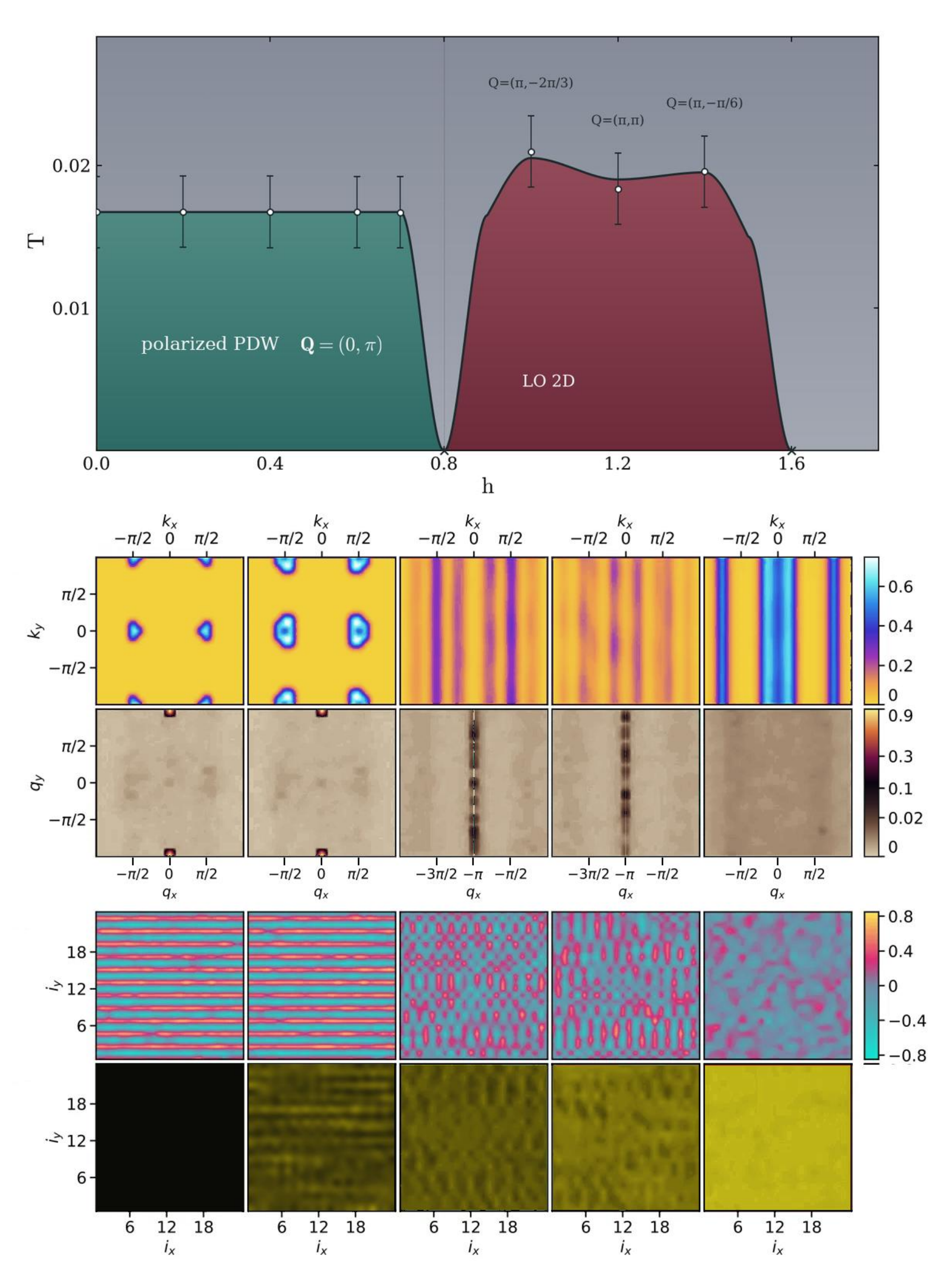}
\caption{Evolution with the Zeeman field at $t_{\rm nem}=1.0$ and $T=0.005$, for $h=0$, $0.2$, $1.0$, $1.4$ and $1.6$ (left to right). (a) $h$-$T$ phase diagram, where the crosses mark the fields at which no order was found, (b) low energy spectral weight $A({\bf k},0)$ mapping the Fermi surface, (c) pairing field structure factor $S({\bf q})$, with $q_x\in[-2\pi,0]$ in the third and fourth columns and $q_x\in[-\pi,\pi]$ in the others, (d) real space maps of the signed pairing field $\vert\Delta_{i}\vert\cos\theta_{i}^{x}$, and (e) local magnetization $m_i=n_{i\uparrow}-n_{i\downarrow}$, all from a single Monte Carlo snapshot.}
\label{fig4}
\end{figure}

The thermal melting of the PDW phase is tracked in terms of the BFS and $S_{x}({\bf q})$ maps at the representative $t_{nem} = 1.0$, as shown in Fig.~\ref{fig3}. Starting from the MFT ground state the system is heated up to pin down the $T_{c}$ at which the (quasi) long range phase coherence is destroyed. Both the heating and cooling protocols yield finite-momentum pairing correlations around the self-dual point, although the corresponding structure-factor peaks differ in strength and position, indicating a second order thermal phase transition (see SM). At the lowest temperature $S({\bf q})$ (Fig.~\ref{fig3}(b)) of the PDW phase has sharp peaks at ${\bf q}=(0,\pm\pi)$ that give way to broad spots near $q_x\approx\pm0.6\pi$ with tails stretching along $q_y$ at $T=0.010$. For $T > T_{c}$ short range pair correlations survive in the system, the spots disappear completely and only two faint vertical bands 
at $q_x\approx\pm\pi/2$ are left, which fade out further as the temperature is raised. The thermal evolution of the BFS (Fig.~\ref{fig3}(a)) tracks that of $S_{x}({\bf q})$ such that the low temperature elliptic hot spots at $(\pm\pi/2,0)$ and $(\pm\pi/2,\pm\pi)$ undergo thermal broadening and leads to two nearly straight vertical lines at $k_x\approx\pm\pi/2$ at $T > T_{c}$. At $t_{nem} = 1.0$ the normal state Fermi surface corresponds to those of decoupled 1D chains. Once the pairing gap is washed out by the thermal fluctuations, what we see is simply this open Fermi surface, and its weight gets broader with increasing $T$. 

Temperature dependence of the single particle DOS ($N(\omega)$) at the selected $t_{nem} = 0$, $0.4$, $1.0$ and $2.4$ are shown in Fig.~\ref{fig3}(c). In the uniform SC phase $N(\omega) \rightarrow 0$ as $\omega \rightarrow 0$ at the lowest temperature in agreement with the point node gap structure of the $d_{x^{2}-y^{2}}$ pairing state symmetry. The sharp van Hove singularities at the gap edges show (quasi) long range phase coherence. In the PDW regime the single particle DOS develops low energy van Hove singularities due to the finite momentum scattering of the quasiparticles. In the $s^{\pm}$ state the magnitude of $N(\omega)$ is suppressed and there is large transfer of spectral weight away from the Fermi level leading to broad coherence peaks. The state is gapless and the low energy van Hove singularities are strongly suppressed due to the absence of finite momentum scattering of quasiparticles. Independent of $t_{nem}$ thermal fluctuations accumulate spectral weight at the Fermi level leading to the rapid closure of the gap. Notably, close to the Fermi level the spectral weight is depleted and the resulting dip survives up to $T \gg T_{c}$ signifying the survival of the short range SC correlations long after the (quasi) long range order is destroyed by phase fluctuations. 

\textit{Zeeman field:} We next switch on the Zeeman field at a representative nematicity of $t_{nem}=1.0$, which corresponds to the ${\bf Q}=(0,\pi)$ PDW regime at $h=0$, and show the resulting $h-T$ phase diagram in Fig.~\ref{fig4}(a). At the ground state the pairing momentum remains locked at ${\bf q} = (0, \pi)$ up to the critical $h_{c1} \sim 0.8$. The corresponding $T_{c}$ is largely immune to $h$ and remains pinned to the PDW $T_{c}$ for $h=0$. We understand this phase as follows: the $(0, \pi)$ PDW state at $h = 0$ is a $Z_{2}$-type Ising state which cannot change continuously in terms of the pairing wave vector. This state already has low energy quasiparticle weight at the BFS hot spots, where quasiparticles accumulate and behave almost as a metal. Applying $h$ polarizes these unpaired quasiparticles and since there is no pair breaking involved the process is energetically favorable. The resulting $h \neq 0$ state is a PDW with a small but finite magnetization, i. e. a polarized PDW state. Unlike the standard quantum breached pair (QBP) state~\cite{sarma1963,liu2003} with coexisting gapless SC and magnetization,  where the spectra is rendered gapless by $h$, in the polarized PDW state the low energy quasiparticle weight is inherited from the $h=0$ PDW state itself (at the self-dual point the analytic estimate in the SM gives a small gap minimum of $\vert\mu\vert$ on $k_x=\pm\pi/2$ at $h=0$, which closes for $h>\vert\mu\vert$). The Ising order is immune to $h$ as the condensation energy remains largely unchanged w. r. t the PDW state, the corresponding $T_{c}$ is therefore independent of $h$. The PDW to polarized PDW is a crossover at the ground state, at $T \neq 0$ the polarized PDW undergoes a second order thermal phase transition to the normal state. 
\begin{figure}
\includegraphics[height=10cm,width=8.3cm,angle=0]{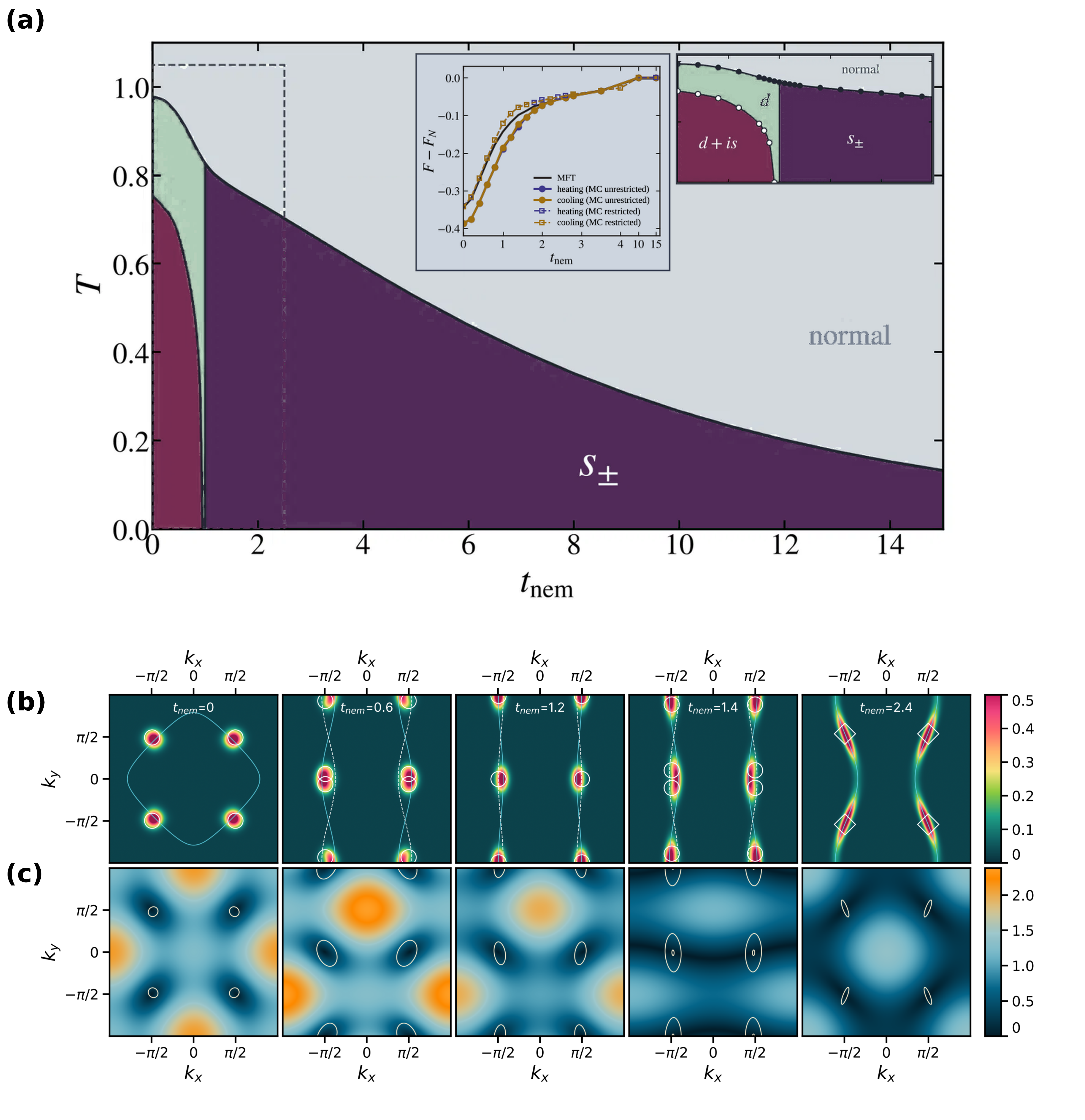}
\caption{Fermi surface reconstruction and gap structure at $h=0$ and $T=0.005$. The columns are for $t_{\rm nem}=0$, $0.6$, $1.2$, $1.4$ and $2.4$, from left to right. (a) Ground state phase diagram from the free MFT, with the energy comparison in the inset, (b) low energy spectral weight $A({\bf k},0)$ mapping the Fermi surface, and (c) momentum resolved gap, where the white lines outline the low energy pockets seen in (b).}
\label{fig5}
\end{figure}

Fig.~\ref{fig4}(b)-(e) shows the thermodynamic and spectroscopic signatures at selected $h$ values. For $h < 0.8$ the BFS exhibits isolated Fermi pockets with significant spectral weight accumulation akin to the $h=0$ PDW phase. The pairing wave vector remains locked at $(0, \pi)$ and $\vert \Delta_{ij} \vert$ is uniaxially modulated. Magnetization doesn't show any modulation, is small but finite at $h = 0.2$ and coexists with the modulated $\vert \Delta_{ij} \vert$, a polarized PDW phase.    

At the critical field of $h_{c1} \sim 0.8$ the Ising domains are fragmented as the $(0, \pi)$ locking is destroyed by $h$. The system undergoes a first order phase transition from the polarized PDW to the 2D LO phase with commensurate bidirectional modulation in both $\vert \Delta_{ij} \vert$ and $m_{i}$. The level crossing is accompanied by a narrow sliver of normal state at $h=0.8$. Fig.~\ref{fig4} shows that the 2D LO regime ($h=1.0, 1.4$) is quantified by spin-spin line-node BFS which is open along $k_{y}$, the corresponding pairing wave vector is non-collinear as ${\bf q} = (\pm \pi, q)$ as observed via $S_{x}({\bf q})$. Within the 2D LO phase, first order phase transition takes place between the various non-collinear orders at the ground state,  the thermal transition to the normal state is weakly first order (see SM for details and MFT estimates).  The magnetization is large;  $\vert \Delta_{ij}\vert$ and $m_{i}$ show checkerboard modulations and are complementary to each other.  The 2D LO gives way to the normal state at $h_{c2} \sim 1.5$ and $h = 1.6$ represents the loss of (quasi) long range SC correlations with the normal state BFS, absence of $S_{x}({\bf q})$ peak, strongly suppressed $\vert \Delta_{ij}\vert$ and large magnetization in Fig.~\ref{fig4}(b)-(e).   

\textit{Discussion and conclusions:} Nematicity has been widely discussed in the context of high temperature superconductors \cite{kivelson1998,kivelson2003,vojta2009,gupta2023} and more recently iron superconductors \cite{fernandes2014,chu2010,fernandes2012,chubukov2016,liang2014,chuang2010,kasahara2012,fernandes2013}. It was proposed that the $T \neq 0$ pseudogap and strange metal phase in these materials can be understood in terms of nematic correlations competing with $d$-wave superconductivity \cite{lederer2015,yamase2007}. Moreover, based on renormalization group (RG) \cite{shankar1994,halboth2000},  functional RG \cite{metzner2012,eberlein2014}, Landau theory \cite{oganesyan2001,yamase2005} etc. it was suggested that an anisotropic hopping can potentially bring forth hidden finite-${\bf q}$ instabilities that compete with the uniform $d$-wave state \cite{berg2009,agterberg2020}.  In a microscopic model nematicity can be taken into account either in the form of electronic instability such as, Pomeranchuk instability or via band structure anisotropy \cite{yamase2005,yamase2000,nag2026}. The existing literature is largely based on the MFT and its derivatives and provides a mechanism of tuning the SC pairing state symmetry between $d$- and $s$-wave as a function of nematicity. The ground state phase diagram that emerges out of these works establishes (i) $d$-wave, (ii) $s$-wave and (iii) $d+is$-wave as the key SC phases \cite{yamase2007,fernandes2014,diazreynoso2026}. The free MFT, with unrestricted pairing field amplitudes and phases along the $x$-and $y$-directions, doesn't stabilize a finite momentum paired SC phase as the ground state of this system, while the constrained MFT (fixed amplitude and phase relation) does (see SM). Further, the $\vert \Delta_{x}\vert = \vert \Delta_{y}\vert$ MFT, with equal pairing amplitudes and free phases ($\theta_{x} \neq \theta_{y}$), yields the same outcome as the free MFT barring a quantitative difference in the free energy (see SM).  In Fig.~\ref{fig5}(a) we show the ground state phase diagram as obtained by our free variational MFT with $\vert \Delta_{x}\vert$, $\vert \Delta_{y}\vert$, $\theta_{x}$ and $\theta_{y}$ being the variational parameters over which the free energy is minimized. The phases are sharply demarcated across the self-dual point $t_{nem} = 1.0$ with $t_{nem} < 1.0$ stabilizing a $d+is$-SC state and $t_{nem} > 1.0$ leading to an extended $s$-wave $s^{\pm}$ SC state. At the self-dual point the pairing symmetry is identically $d_{x^{2}-y^{2}}$-wave. The ground state pairing symmetry is carried over to the finite temperature as well. 

Apart from the over estimation of both the $T_{c}$ scales and the ground state stability of the $s^{\pm}$ regime the MFT agrees with the Monte Carlo results at weak and strong $t_{nem}$ (Fig.~\ref{fig1}). However, in sharp contrast to the MFT estimates, thermal fluctuations stabilize a PDW phase at intermediate $t_{nem}$ at and around the self-dual point. We understand this observation as follows: close to the self-dual point 
the system is (quasi) 1D with weak coupling along the $y$-axis. The instability towards the (quasi) 1D state is primarily driven by the fermions on the Fermi surface near the nodes $(0, \pi)$ and $(\pi, 0)$ \cite{yamase2000,halboth2000}. The phase modes in the (quasi) 1D regime are soft and the energy difference between the $(0, 0)$ and $(0, \pi)$ states is small. Thermal fluctuations tilt the balance in favor of the $(0, \pi)$ state, stabilizing a PDW phase with a momentum locking at ${\bf q} = (0, \pi)$, in agreement with the proposed scenario for this model \cite{berg2009,agterberg2020}.  Owing to the absence of fluctuations in the MFT protocol the SC state remains stuck in the $(0, 0)$ basin in the pairing momenta landscape and fails to access the PDW phase. Restricting the MFT to fixed amplitude and phases brings in symmetry protected stability to the pairing field manifold, thereby trapping the state in 
a finite-${\bf q}$ metastable minimum with an energy higher than the true (free MFT) ground state (see SM).  

We compare the ground state free energy estimated between the MFT and two different Monte Carlo protocols in the inset of Fig.~\ref{fig5}(a).  
The MFT calculations are carried out by treating both the amplitude and the phases of the pairing field as free variational parameters. The Monte Carlo protocols are: (a) constrained pairing field amplitude and phase with $\vert \Delta_{x}\vert = \vert \Delta_{y}\vert$ and $\theta_{x} = \theta_{y} + \pi$ (restricted; the heating run is only seeded with this relation) and (b) free pairing field amplitudes $\vert \Delta_{x}\vert$, $\vert \Delta_{y}\vert$ and free phases (unrestricted). Complete spectrum of spatial fluctuations is taken into account in both the protocols. The lowest energy state as obtained via Metropolis algorithm is 
further optimized (relaxed) using gradient descent to reach the nearest local minimum for a given parameter set. In order to further rule out metastability  
along with simulated annealing the system from a random high temperature state we heat the system from the variational ground state and track the temperature at which the (quasi) long range order melts. Both the heating and the cooling runs lead to finite-momentum pairing around the self-dual point and their relaxed energies agree closely. The peak positions and weights are not identical in the two runs (see SM). 

The comparison pins the restricted Monte Carlo at a marginally higher energy as compared to the free MFT at and close to the self dual point.  The unrestricted Monte Carlo gives the most favorable estimates by a significant margin for $t_{nem}\lesssim1.6$ and coincides with the restricted Monte Carlo at larger $t_{nem}$ (see SM). From both Monte 
Carlo protocols a finite-${\bf q}$ is found to be stabilized at and close to the self dual point, in contrast to the MFT observations (see SM for details). Our results show that beyond mean-field fluctuations are essential to kinetically stabilize a PDW state as the ground state in a nematic $d$-wave superconductor, in the regime where the system behaves as weakly coupled 1D chains. We analyze this in terms of the change in the BFS  topology as shown in Fig.~\ref{fig5}(b), where we compare our Monte Carlo results with the analytic estimates (see SM).  

The condition for the zero-energy quasiparticle manifold to exist is $(A_{\bf k} - h)^{2} = S_{\bf k}^{2} + \vert \Delta_{\bf q}(\bf k)\vert^{2}$, where, 
$A_{\bf k} = (\xi_{\bf k} - \xi_{\bf q - k})/2$, $S_{\bf k} = (\xi_{\bf k} + \xi_{\bf q - k})/2$ with $\xi_{k} = -2t_{x}\cos k_{x} - 2t_{y}\cos k_{y} - \mu$ and 
$\vert \Delta_{\bf q}(\bf k)\vert$ is the mean-field SC order parameter. 

(i) For the uniform ${\bf q} = 0$ regime $A_{\bf k} = 0$, $S_{\bf k} = \xi_{\bf k}$ and $E_{\pm}  = \pm\sqrt{\xi_{\bf k}^{2} + \vert \Delta(\bf k)\vert^{2}} - h$. For $h = 0$, the zero-energy manifold requires $\xi_{\bf k} = 0$ and $\Delta(\bf k) = 0$, i. e. the low energy weight sits close to the point where the gap node meets the BFS, the nodal points $\pm \pi/2, \pm \pi/2$ corresponding to $\cos k_{x} = \cos k_{y} = 0$, as observed at $t_{nem} = 0$ (the gap is smallest there, see SM).  

(ii) In the PDW regime ${\bf q} = (0, \pi)$, $A_{\bf k} = -2t_{y}\cos k_{y}$ and $S_{\bf k} = -2t_{x}\cos k_{x} - \mu$. With $h = 0$, the zero-energy condition is met only where the gap is small. For $\sin \theta_{rel} \neq 0$ the $x$-bond part of $\Delta(\bf k)$ vanishes when $\cos k_{x} = 0$ i. e. $k_{x} = \pm \pi/2$, where $S_{\bf k} = -\mu$. The quasiparticle energy is the smallest along this line. The PDW low-energy weight is therefore pinned at $k_{x} = \pm \pi/2$ as observed at $t_{nem} = 0.6$ and $t_{nem} = 1.2$. The BFS is elliptic along the $y$-direction. The condition for the zero-energy manifold is satisfied only if $\vert t_{y}\vert \ge \vert \mu\vert/2$. The analytic estimate of the PDW phase gives a wider range of its stability as compared to that obtained based on our restricted Monte Carlo calculation. We therefore carried out the same calculation within the scheme of unrestricted Monte Carlo and observed that finite-${\bf q}$ pairing and spatial modulations in the pairing field are stabilized at $t_{nem} = 0.2$, conforming to the analytic estimates (see SM).  

(iii) In the $s^{\pm}$ regime, $\theta_{rel} = 0$ and the gap vanishes on the nodal line $\Delta_{x}\cos k_{x} + \Delta_{y}\cos k_{y} = 0$. The condition for the zero-energy crossing are $k_{x} = \pm \pi/2$ and $\cos k_{y} = -\mu/2t_{y}$. The BFS curves inwards with increasing $t_{nem}$ as $k_{y}$ gets shifted towards $\pi/2$ with increasing $\Delta$, as observed at $t_{nem} = 2.4$. Instead of nodes the BFS is now Fermi arcs (see SM). Across the SC phases the BFS undergoes the first Lifshitz transition at $t_{nem} \sim 0.5$ and the second one at $t_{nem} \sim 1.5$. 

Fig.~\ref{fig5}(c) shows the momentum resolved gap, with white lines which outline the same low energy pockets as in (b). At $t_{\rm nem}=0$ the gap has fourfold symmetry. It is small close to the pockets and large near $(0,\pm\pi)$ and $(\pm\pi,0)$, like what we expect for a $d$ wave state. At $0.6$ the fourfold pattern is already broken, and the large gap region near $(0,\pm\pi)$ and $(\pm\pi,0)$ is no longer the same in the two directions, so the gap is clearly anisotropic. For $1.2$ and $1.4$ the small gap regions follow the pockets at $(\pm\pi/2,0)$ and $(\pm\pi/2,\pm\pi)$. At $2.4$ the gap varies smoothly over the zone and is largest in the middle, and the pockets become thin and tilted ellipses as in Fermi arcs.  The mirror symmetries along $x$ and $y$ are still there, so the pockets in the four quadrants are mirror images of each other.

The present findings are relevant to the recent observations of pair-density modulation in nematic superconductors~\cite{chen_pnas2022,kong2025} and complement the theoretical proposals for how nematicity can produce it~\cite{papaj2026,durrnagel2026}. In our model the modulation emerges from thermal fluctuations of the pairing field in a minimal single-band setting, and the same calculation yields spectroscopic fingerprints that can be compared with experiment. In ARPES, the PDW regime is characterized by Bogoliubov Fermi pockets pinned at $k_{x}=\pm\pi/2$, with elliptic hot spots at $(\pm\pi/2,0)$ and $(\pm\pi/2,\pm\pi)$, whereas the uniform $d$ and $s^{\pm}$ regimes show point nodes and Fermi arcs, respectively. The two Lifshitz transitions therefore appear as changes in the topology of the low-energy spectral weight, which are accessible to ARPES studies of iron chalcogenides~\cite{lu_natcom2015,lee_prl2016}. In tunneling spectroscopy, the PDW is marked by low-energy van Hove singularities in $N(\omega)$ and by a pairing field that alternates in sign from row to row along $y$, which should also be visible as a periodic gap modulation in STS and in the QPI patterns~\cite{neto_natphys2024,matsuda_sciadv2018}. Since $t_{\rm nem}$ plays the role of anisotropic strain, the non-monotonic $T_c$, with a suppression across the PDW window and a strong enhancement at large nematicity, can be tested by tuning uniaxial stress~\cite{gupta2023}. We note that these comparisons are qualitative. The ${\bf q}=(0,\pi)$ modulation is commensurate, the PDW window is centered at $t_{\rm nem}=1.0$ where the hopping along $y$ vanishes, which is a stronger anisotropy than is realized in most materials, and nematicity in the iron-based superconductors has a multi-orbital origin that a single-band $B_{1g}$ hopping anisotropy does not capture. What carries over is the mechanism, namely an anisotropic, quasi-one-dimensional Fermi surface in which soft phase modes allow thermal fluctuations to select a finite-momentum pairing state.

In summary, we have mapped out the ground state and thermal phase diagram of a nematic $d$-wave superconductor and showed that beyond mean-field fluctuations stabilizes a finite momentum paired PDW phase over a significant regime of nematicity. The transition across 
the SC phases is accompanied by Lifshitz transition of the BFS and leaves salient fingerprints on the experimentally measurable quantities such as, ARPES, QPI, STS etc. To the best of our knowledge, this is the first unbiased calculation including thermal fluctuations that establishes PDW as a ground state in the nematic $d$-wave superconductor. Nematic fluctuations and correlations are known to constitute a significant part of the phase diagram in iron-based superconductors~\cite{fernandes2014,meese2026}. It is therefore an obvious step to use our framework towards a material specific goal. In particular, a multi-orbital framework with correlation induced nematicity would be a promising starting point towards simulating the iron-based superconductors.

\textit{Acknowledgement:} MK would like to acknowledge the use of the high performance computing facility (AQUA) at the Indian Institute of Technology, Madras, India.  ANM acknowledges the support from Anusandhan National Research Foundation (ANRF), Govt. of India through 
 grant ANRF/ARG/2025/001620. MK acknowledges the support from Anusandhan National Research Foundation (ANRF), Govt. of India through grant ANRF/ARG/2025/001620 and Council of Scientific and Industrial Research (CSIR), Govt. of India through grant 03WS(009)/2023-24/EMR-II/ASPIRE.

\nocite{madhusuthanan2026pdw,stratonovich1957,nambu1960,degennes1966,emery1995,metropolis1953,liu1989,byrd1995,zhu1997,feynman1939,forbes2005}
\bibliography{refs}

\clearpage
\onecolumngrid
\renewcommand{\theequation}{S\arabic{equation}}
\renewcommand{\thefigure}{S\arabic{figure}}
\renewcommand{\thetable}{S\arabic{table}}
\renewcommand{\theHequation}{S\arabic{equation}}
\renewcommand{\theHfigure}{S\arabic{figure}}
\renewcommand{\theHtable}{S\arabic{table}}
\setcounter{secnumdepth}{3}
\makeatletter
\def\p@subsection{}
\def\p@subsubsection{}
\makeatother
\renewcommand{\thesection}{S\arabic{section}}
\renewcommand{\thesubsection}{\thesection\Alph{subsection}}
\setcounter{section}{0}\setcounter{subsection}{0}
\setcounter{equation}{0}\setcounter{figure}{0}\setcounter{table}{0}

\begin{center}
{\large\bfseries Supplemental Material for ``Fluctuation-Stabilized Pair-Density Wave and Lifshitz transition of Bogoliubov Fermi surface in a Nematic $d$-Wave Superconductor''}\\[6pt]
Amrutha N Madhusuthanan and Madhuparna Karmakar\\
{\small Department of Physics and Nanotechnology, SRM Institute of Science and Technology, Kattankulathur, Chennai 603203, India}
\end{center}
\maketitle

\section{Mean-field and Monte Carlo methods}
\label{sec:methods}

This section gives the methods behind the results of the main text: the free energy that all our calculations use (Sec.~\ref{sec:functional}), the three mean-field theories (MFT) (Sec.~\ref{sec:mft}), the static path approximation (SPA) Monte Carlo (MC) (Sec.~\ref{sec:mc}) and the relaxed MC (Sec.~\ref{sec:relax}). The model, the Hubbard-Stratonovich (HS) decoupling and the SPA are the same as in our earlier work on altermagnets \cite{madhusuthanan2026pdw}.

The main text uses the restricted MC, where the two bonds of a site share one amplitude, heated from the constrained MFT state (Table~\ref{tab:flavours}). The thermal evolution uses the raw configurations. The relaxed configurations are used for the $T=0.005$ structure-factor and Fermi-surface maps of Fig.~2 and, separately, for the energies of Fig.~5(a). The unrestricted MC, with independent amplitudes on the two bonds, enters through the energy in the inset of Fig.~5, and the cooling runs are a check. Throughout, all energies ($\tnem$, $|U|$, $\mu$, $h$) and the temperature $T$ are absolute numbers, with the nearest-neighbor hopping $t=0.5$ as the reference, so $\tnem=1.0$ is the self-dual point where the hopping along $y$ vanishes. The interaction is $|U|=4.0$.

\subsection{Model and free energy functional}
\label{sec:functional}

We start from Eq.~(1) of the main text. The nearest-neighbor attraction $-|U|\hat n_i\hat n_j$ in the spin-singlet channel is decoupled with a complex bond field $\Delta_{ij}=|\Delta_{ij}|e^{i\theta_{ij}}$, using the HS transformation \cite{stratonovich1957,hs1,hs2}. Every site has two bond fields, $\Delta_i^x$ and $\Delta_i^y$, with amplitudes $|\Delta_i^{x,y}|$ and phases $\theta_i^{x,y}$. The relative phase is $\theta_{\rm rel}=\theta^y-\theta^x$. In the SPA only the static part of $\Delta_{ij}$ is kept, with all of its spatial fluctuations \cite{mayr_prl2005,tarat_epjb2015,karmakar_pra2016}. In the Nambu basis $\Psi_i=(c_{i\upa},c^{\dagger}_{i\dna})^{T}$ the quadratic problem is the $2N\times2N$ Hermitian matrix
\begin{equation}
\mathcal H[\{\Delta\}]=
\begin{pmatrix}
\hat T-\mu-h & \hat D\\[2pt]
\hat D^{\dagger} & -(\hat T-\mu+h)
\end{pmatrix},
\label{eq:Hbdg}
\end{equation}
where $\hat T_{i,i+\hat x}=-t_{\hat x}=-(t+\tnem/2)$ and $\hat T_{i,i+\hat y}=-t_{\hat y}=-(t-\tnem/2)$ are the anisotropic hoppings of the main text. The pairing block is $\hat D_{ij}=\hat D_{ji}=\Delta_{ij}^{*}$ on every nearest-neighbor bond, and zero otherwise. We use periodic boundary conditions. All calculations are at $h=0$, $\mu=-0.2$, $|U|=4.0$ and $L=24$, except the Zeeman-field results of Sec.~\ref{sec:zeeman}.

Let $E_n$ ($n=1,\dots,2N$) be the eigenvalues of $\mathcal H$ and $f(E)=1/(e^{E/T}+1)$. The free energy of a pairing configuration is
\begin{equation}
F[\{\Delta\}]=-T\sum_{n=1}^{2N}\ln\!\left(1+e^{-E_n/T}\right)+\frac{2}{|U|}\sum_{\langle ij\rangle}|\Delta_{ij}|^{2}.
\label{eq:F}
\end{equation}
A constant that does not depend on $\{\Delta\}$ is dropped. The second term is the stiffness left over from the HS transformation, which is $(4/|U|)|\Delta_i|^2$ per site for equal amplitudes on the two bonds. All free energies are per site and measured from the normal state, $\Delta F/N=(F-F_N)/N$ with $F_N=F[\{\Delta=0\}]$. The thermal state is sampled with the weight $e^{-F/T}$.

\subsection{Variational mean-field theory}
\label{sec:mft}

In the MFT the pairing field is a fixed pattern with a few parameters, and the ground state is the pattern with the lowest $F$. We use three versions, which differ in how much freedom the pairing field has (Table~\ref{tab:flavours}).

\begin{table}[h]
\caption{The three mean-field theories (MFT) and the Monte Carlo (MC) protocols. $\Delta^{x}_{i},\Delta^y_{i}$ are the bond fields of site $i$. In the MFT the fields follow from a few variational parameters, in the MC they are independent on every site.}
\label{tab:flavours}
\footnotesize
\resizebox{\textwidth}{!}{%
\begin{tabular}{llll}
\toprule
Label & Amplitudes & Phases & Role\\
\midrule
MFT, constrained & $\Delta^x_i=-\Delta^y_i=\Delta_0\cos(\bm q\!\cdot\!\bm r_i)$ & $\theta_y=\theta_x+\pi$ & pure $d_{x^2-y^2}$; starting state of the MC heating run\\
MFT, $|\Delta_x|=|\Delta_y|$ & $|\Delta_x|=|\Delta_y|$ & $\theta_x,\theta_y$ free & uniform; allows $d+is$, $s^{\pm}$\\
MFT, free & $|\Delta_x|,|\Delta_y|$ free & $\theta_x,\theta_y$ free & uniform; allows $d+is$, $s^{\pm}$ (Fig.~5(a) of the main text)\\
\midrule
MC, restricted, raw (heating; cooling as a check) & $|\Delta^x_i|=|\Delta^y_i|=|\Delta_i|$ & $\theta^x_i,\theta^y_i$ free & thermal evolution of the main text; the stored configurations are the input of the relaxation\\
MC, restricted, relaxed & as raw & as raw & $T=0.005$ maps of Fig.~2 and energies of Fig.~5(a)\\
MC, unrestricted (heating, cooling) & $|\Delta^x_i|,|\Delta^y_i|$ independent & $\theta^x_i,\theta^y_i$ free & energy in the Fig.~5 inset\\
\bottomrule
\end{tabular}}
\end{table}

\emph{Constrained MFT.} This is the starting state of the MC heating run. The two bond fields are tied by $\Delta_x=-\Delta_y$ ($\theta_x=0$, $\theta_y=\pi$), so the gap is pure $d_{x^2-y^2}$, and the amplitude is a standing wave,
\begin{equation}
\Delta^{x}_i=-\Delta^{y}_i=\Delta_0\cos(\bm q\cdot\bm r_i),\qquad \bm q=\frac{2\pi}{L}(a,b),\quad a,b=0,\dots,L-1 .
\label{eq:constrained}
\end{equation}
We minimize the free energy over $\Delta_0$ and $\bm q$ at $T=10^{-5}$, which is essentially zero temperature. For $\bm q=0$ this is the uniform $d$-wave state. For $\bm q=(0,\pi)$ we have $\cos(\bm q\cdot\bm r_i)=(-1)^{i_y}$, so the pairing field changes sign from row to row along $y$, which is the PDW of the main text. The MC heating run starts from this state with $\bm q=(0,\pi)$ and $\Delta_0=0.78$.

\emph{$|\Delta_x|=|\Delta_y|$ MFT.} The two amplitudes are equal, but the relative phase $\theta_{\rm rel}=\theta_y-\theta_x$ is free. This is the mean-field version of the restricted MC. It allows the time-reversal-breaking $d+is$ state ($\theta_{\rm rel}\neq0,\pi$) and the extended $s^{\pm}$ state ($\theta_{\rm rel}=0$). The nematic distortion lowers the fourfold symmetry to a twofold one, so the two channels can mix \cite{fradkin2010,fernandes2014}.

\emph{Free MFT.} Here $|\Delta_x|$, $|\Delta_y|$, $\theta_x$ and $\theta_y$ are all varied independently. It has the most freedom, so it has the lowest mean-field energy at every $\tnem$. It is the MFT of Fig.~5(a) of the main text.

For the last two the pairing field is uniform, $\Delta^{\mu}_i=|\Delta_\mu|e^{i\theta_\mu}$ ($\mu=x,y$), so Eq.~\eqref{eq:Hbdg} is block-diagonal in momentum. In the basis $(c_{\bm k\upa},c^{\dagger}_{-\bm k\dna})$ we get $2\times2$ blocks \cite{nambu1960,degennes1966}
\begin{equation}
H_{\bm k}=
\begin{pmatrix}
\xi_{\bm k} & \Delta(\bm k)\\
\Delta^{*}(\bm k) & -\xi_{\bm k}
\end{pmatrix},\quad
\xi_{\bm k}=-2t_{\hat x}\cos k_x-2t_{\hat y}\cos k_y-\mu,\quad
\Delta(\bm k)=2|\Delta_x|e^{i\theta_x}\cos k_x+2|\Delta_y|e^{i\theta_y}\cos k_y,
\label{eq:Hk}
\end{equation}
with eigenvalues $\pm E_{\bm k}$, where $E_{\bm k}=\sqrt{\xi_{\bm k}^2+|\Delta(\bm k)|^2}$. The free energy per site is Eq.~\eqref{eq:F} for this field,
\begin{equation}
\frac{F_{\rm MF}}{N}=-\frac{T}{N}\sum_{\bm k}\ln\!\left[\left(1+e^{-E_{\bm k}/T}\right)\left(1+e^{E_{\bm k}/T}\right)\right]+\frac{2}{|U|}\left(|\Delta_x|^{2}+|\Delta_y|^{2}\right),
\label{eq:Fmf}
\end{equation}
with $\bm k$ on the $24\times24$ mesh of the lattice. The $|\Delta_x|=|\Delta_y|$ version has one amplitude and $\theta_{\rm rel}$ as parameters, and the free version has $|\Delta_x|$, $|\Delta_y|$ and $\theta_{\rm rel}$. We minimize at every $\tnem$ and, for the finite-temperature MFT, at every $T$.

The MFT has no fluctuations, so its $T_c$ is too high in two dimensions \cite{emery1995,kosterlitz1973,mermin1966}. It also only looks inside the chosen pattern, so a state with a different structure, such as the PDW around $\tnem=1.0$, is missed unless it is put into the ansatz. We therefore use the MFT as a benchmark and as the starting point of the MC.

\subsection{SPA Monte Carlo with the travelling cluster approximation}
\label{sec:mc}

The thermal physics comes from the SPA Monte Carlo, where the weight $e^{-F/T}$ is sampled with the Metropolis algorithm \cite{metropolis1953}. A trial move replaces the pairing field on one site by a random complex value, and it is accepted with probability $\min\{1,e^{-\delta F/T}\}$. Computing $\delta F$ directly needs two full diagonalizations per move, which is too expensive beyond very small lattices. So we use the travelling cluster approximation (TCA) \cite{kumar_epjb2006,mayr_prl2005}: $\delta F$ is taken from an $L_{cl}\times L_{cl}$ cluster around the site, with $L_{cl}=6$, as the difference of
\begin{equation}
F_{cl}=-T\sum_{n=1}^{2L_{cl}^{2}}\ln\!\left(1+e^{-E^{cl}_{n}/T}\right)+\frac{2}{|U|}\left(|\Delta^{x}_{c}|^{2}+|\Delta^{y}_{c}|^{2}\right)
\label{eq:Fcl}
\end{equation}
before and after the move, where $c$ is the central site. The cost of a sweep then grows only linearly with $N$, and sites whose clusters do not overlap are updated together.

\emph{Restricted MC, $|\Delta^x_i|=|\Delta^y_i|$.} The pairing field of a site is $(|\Delta_i|,\theta_i^{x},\theta_i^{y})$. This is the protocol of the main text. At each temperature we do $8000$ sweeps, discard the first $4000$ and store a configuration every $10$ sweeps. We run it in two directions.
\begin{itemize}
\item \emph{Heating.} The run starts at $T=0.005$ from the constrained MFT state of Eq.~\eqref{eq:constrained}, with $|\Delta_i|=0.78$ and $\bm q=(0,\pi)$, so $\theta^y_i-\theta^x_i=\pi$ everywhere. The temperature is then raised in steps up to $0.205$.
\item \emph{Cooling.} The run starts at $T=0.15$ from a random configuration and the temperature is lowered in steps down to $0.005$.
\end{itemize}
The two directions start from very different states, so comparing them shows whether the result depends on the initial condition (Sec.~\ref{sec:energies}).

\emph{Unrestricted MC, $|\Delta^x_i|\neq|\Delta^y_i|$.} The pairing field is $(|\Delta^x_i|,|\Delta^y_i|,\theta^x_i,\theta^y_i)$. A trial move changes the amplitude and phase of one of the two bonds of the site. The heating run starts from the uniform free-MFT state, and the temperatures and sweeps are the same as in the restricted case.

\subsection{Relaxed Monte Carlo}
\label{sec:relax}

A single MC configuration carries short-wavelength thermal noise in the amplitudes and phases on top of the ordered pattern. This noise raises $F$ above the free energy of the ordered state, and it broadens the peaks of $S(\bm q)$ and the distribution of the relative phase. To remove it, we relax the stored configurations on the full-lattice functional of Eq.~\eqref{eq:F}, which for equal bond amplitudes is
\begin{equation}
\frac{F}{N}=\frac1N\left[-T\sum_{n=1}^{2N}\ln\!\left(1+e^{-E_n/T}\right)+\frac{4}{|U|}\sum_i|\Delta_i|^{2}\right].
\label{eq:Frelax}
\end{equation}
We minimize it over the $3N$ variables $\{|\Delta_i|,\theta^x_i,\theta^y_i\}$ with $|\Delta_i|\ge0$, moving the fields downhill in $F$ with a bounded quasi-Newton (L-BFGS-B) algorithm \cite{liu1989,byrd1995,zhu1997}. The derivatives are obtained exactly from the Hellmann-Feynman theorem \cite{feynman1939},
\begin{equation}
\frac{\partial F}{\partial p}=\sum_nf(E_n)\langle n|\frac{\partial\mathcal H}{\partial p}|n\rangle+\frac{\partial F_{\rm cl}}{\partial p}=\mathrm{Tr}\!\left[\rho\,\frac{\partial\mathcal H}{\partial p}\right]+\frac{\partial F_{\rm cl}}{\partial p},\qquad \rho=\sum_nf(E_n)|n\rangle\langle n|,
\label{eq:HF}
\end{equation}
where $p$ is any of the $3N$ variables, $\rho$ is the Nambu density matrix and $F_{\rm cl}$ is the stiffness term. So one diagonalization per step gives all the derivatives. The relaxation removes the thermal part and keeps the main ordering pattern of the configuration, but it can also redistribute weight in $S(\bm q)$, as in Fig.~\ref{fig:sqheat}(a). It uses the full lattice and no cluster approximation, so the relaxed energies have no TCA error.

We relax ten stored configurations of every MC run (heating and cooling) at the same $\tnem$ and $T$, and the relaxed quantities are averages over these ten. The error bars in the figures are their spread. The difference between the raw and the relaxed free energy of a configuration is its thermal excess (Fig.~\ref{fig:diff}, right).

\section{Energetics and pairing symmetry: Monte Carlo versus mean-field}
\label{sec:comparison}

In this section we compare the MC with the three MFTs of Sec.~\ref{sec:mft}. All MC data are for the restricted MC of the main text (heating run), at $L=24$ and $T=0.005$, unless we say otherwise. Every free energy is evaluated with the same functional, Eq.~\eqref{eq:F}. The two uniform MFT ans\"atze, the free MFT and the $|\Delta_x|=|\Delta_y|$ MFT, describe uniform states, whereas the constrained MFT also permits finite-momentum pairing. The MC can also find states with a finite pairing momentum, such as the Fulde-Ferrell-Larkin-Ovchinnikov and pair-density-wave states \cite{fulde1964,larkin1964,agterberg2020,himeda2002,berg2009,fradkin_rmp2015,lee2014,hamidian2016}.

\subsection{Free energies}
\label{sec:energies}

\begin{figure}[!htb]
\includegraphics[width=0.48\columnwidth]{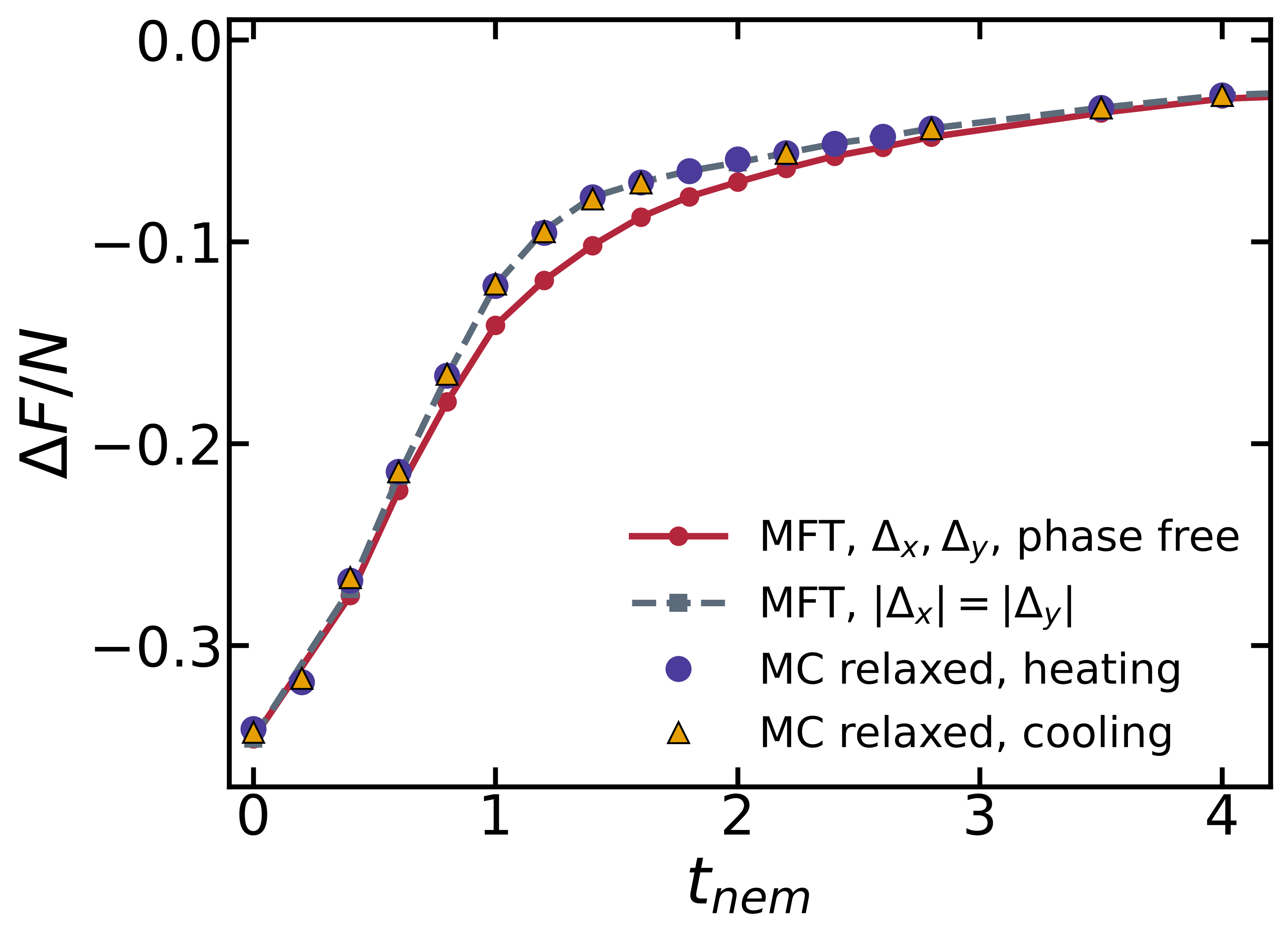}\hfill
\includegraphics[width=0.48\columnwidth]{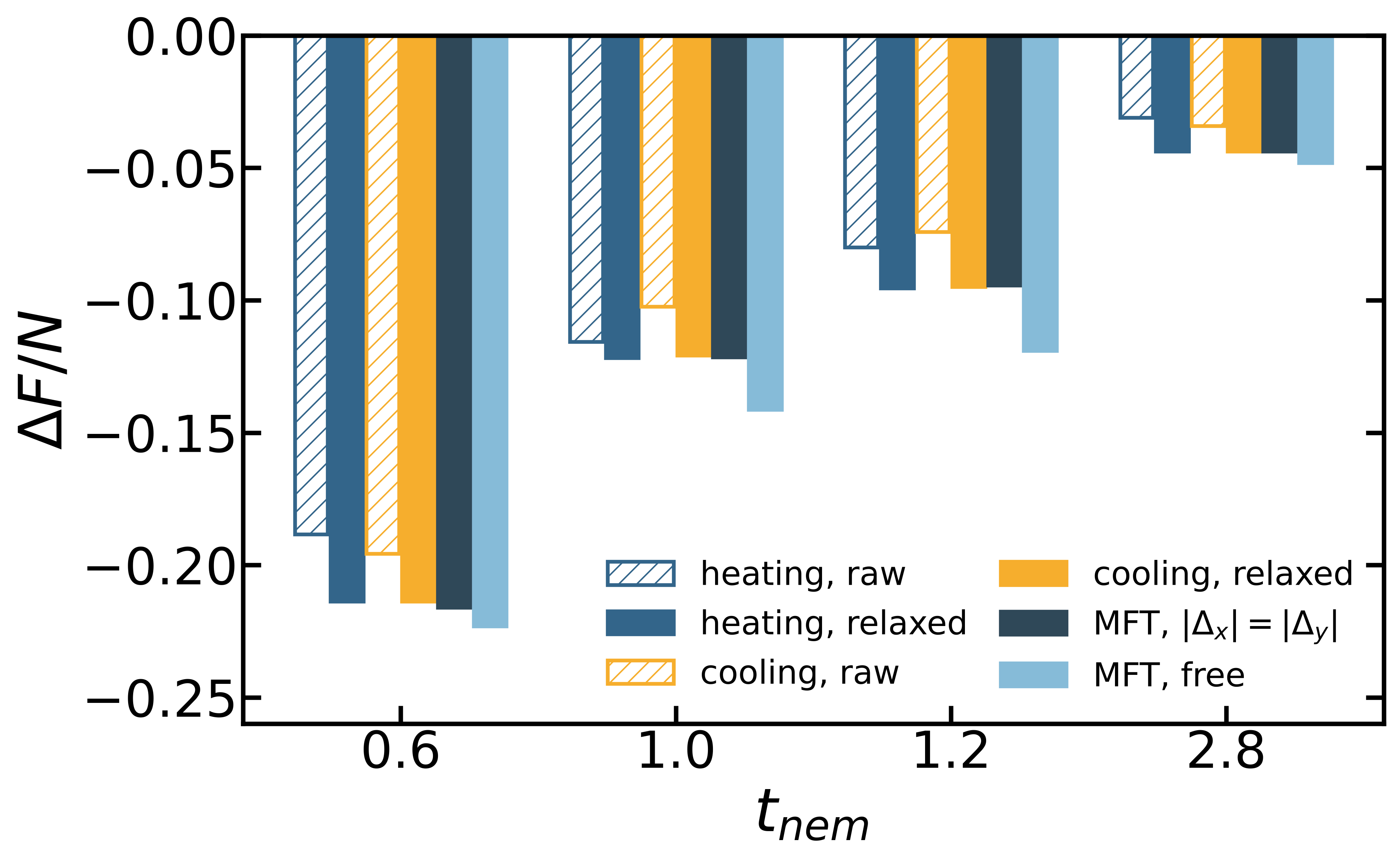}
\caption{Free energy per site measured from the normal state, $\Delta F/N$, at $T=0.005$ and $L=24$. Left: relaxed MC (heating, circles; cooling, triangles) against the $|\Delta_x|=|\Delta_y|$ MFT (dashed) and the free MFT (full) as functions of $\tnem$. Right: raw and relaxed MC (heating and cooling) and the two MFTs at $\tnem=0.6$, $1.0$, $1.2$ and $2.8$.}
\label{fig:energy}
\end{figure}

\begin{figure}[!htb]
\includegraphics[width=0.9\columnwidth]{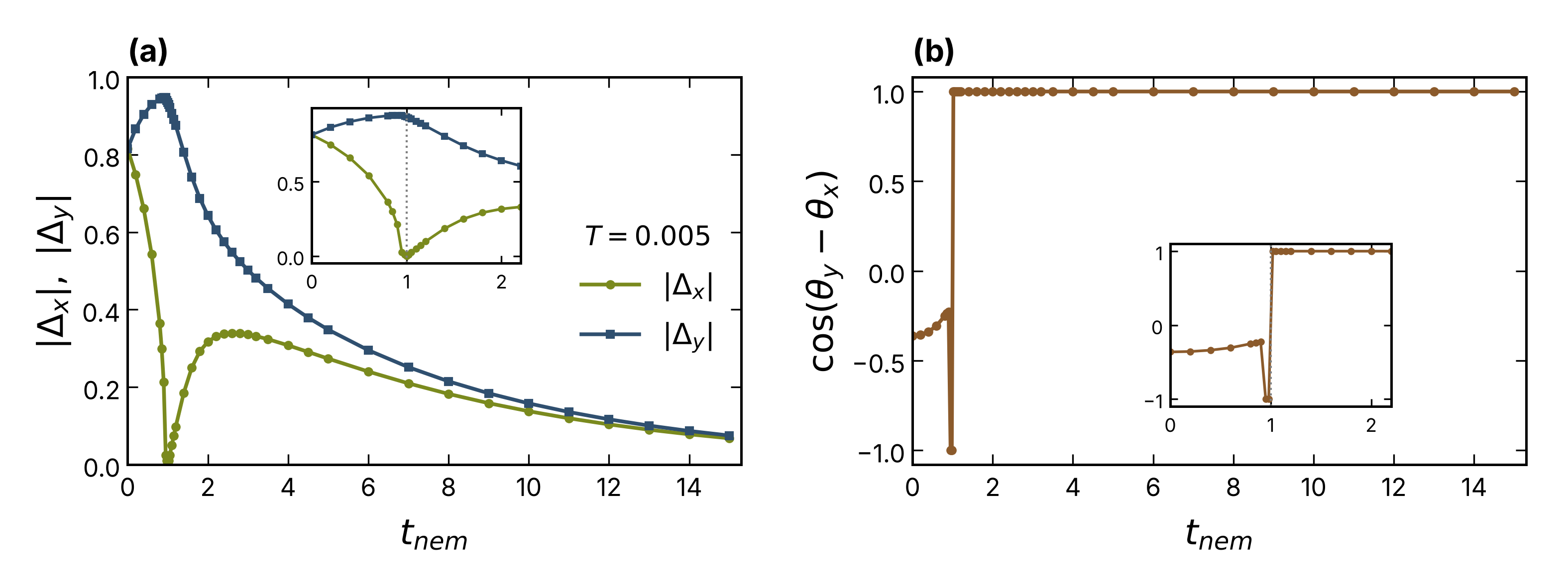}
\caption{Free MFT at $T=0.005$: (a) the amplitudes $|\Delta_x|$ and $|\Delta_y|$ and (b) $\cos(\theta_y-\theta_x)$ as functions of $\tnem$. The insets show $0\le\tnem\le2.2$.}
\label{fig:mftfree}
\end{figure}

Fig.~\ref{fig:energy} shows the free energies at $T=0.005$ as a function of $\tnem$, together with a bar comparison at four representative values. The free MFT is the lowest of the uniform states, as it must be, because it is the only one that can reduce $|\Delta_x|$ independently of $|\Delta_y|$. Its amplitudes show that $|\Delta_x|$ goes to zero at the self-dual point $\tnem=1.0$, where the hopping along $y$ vanishes (Fig.~\ref{fig:mftfree}(a)).

\begin{figure}[!htb]
\includegraphics[width=0.48\columnwidth]{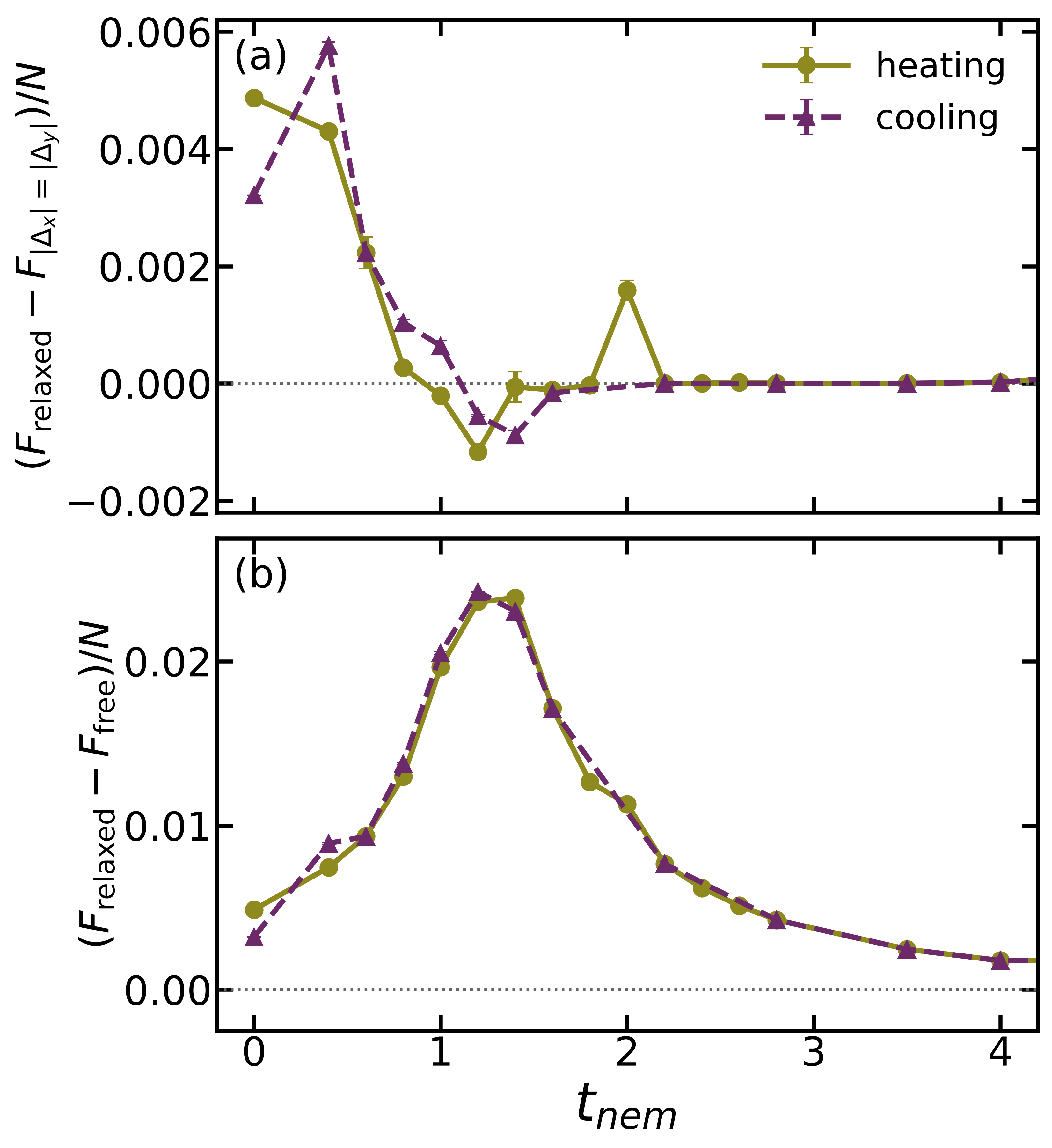}\hfill
\includegraphics[width=0.48\columnwidth]{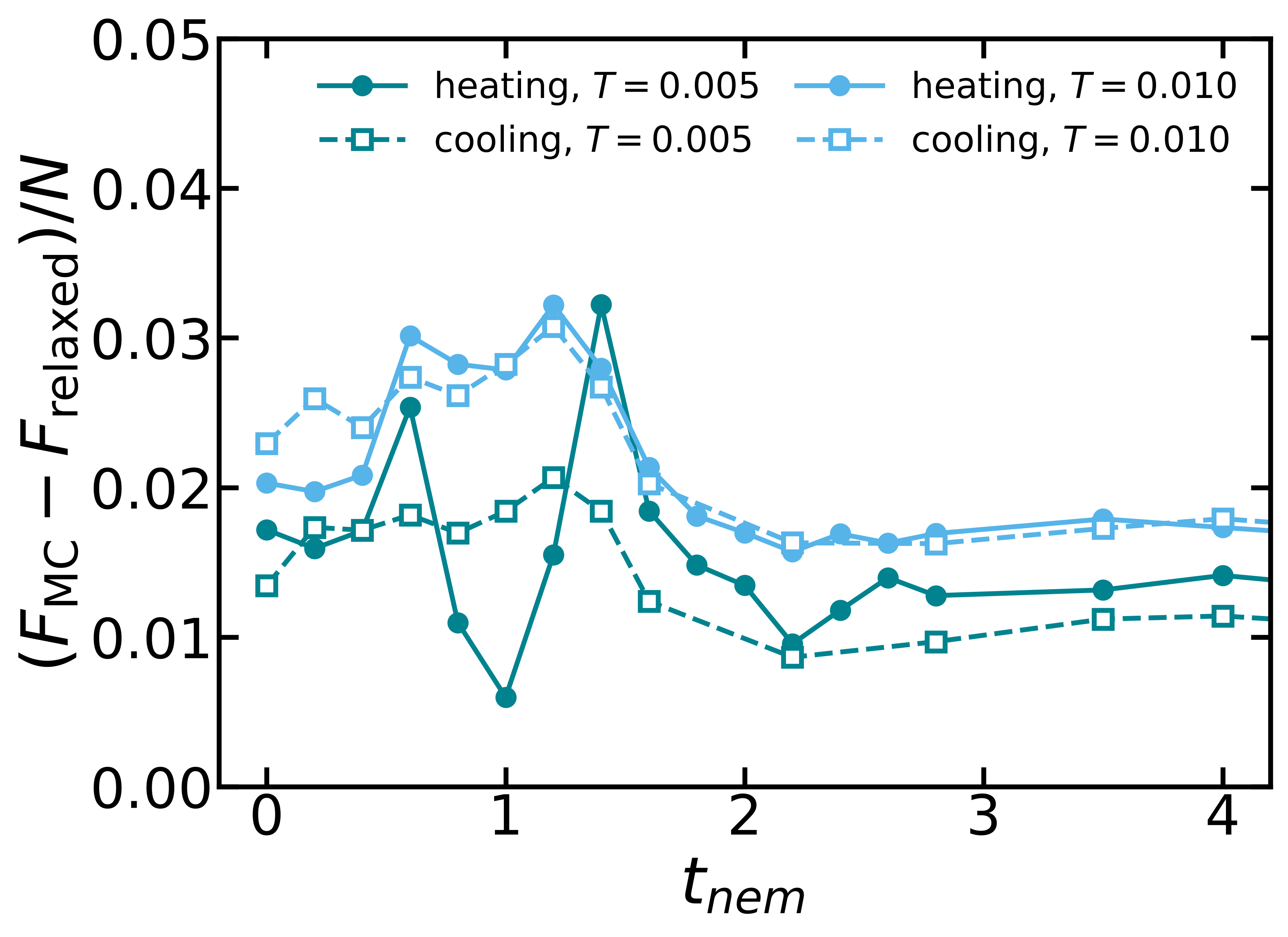}
\caption{Left: difference between the relaxed MC energy and (a) the $|\Delta_x|=|\Delta_y|$ MFT and (b) the free MFT, per site, at $T=0.005$; heating (full) and cooling (dashed). Right: thermal excess $(F_{\rm MC}-F_{\rm relaxed})/N$ of the raw MC configurations for the heating (full) and cooling (dashed) runs at $T=0.005$ and $0.010$.}
\label{fig:diff}
\end{figure}

The relaxed MC energy follows the $|\Delta_x|=|\Delta_y|$ MFT, which is the mean-field version of the MC protocol, over the whole range (Fig.~\ref{fig:diff}, left, panel (a)). For $\tnem<0.6$ the MC state is the uniform $d+is$ state and the relaxed MC lies slightly above the MFT, which we put down to leftover disorder. Around $\tnem=1.2$--$1.4$ it lies slightly below, and at large $\tnem$ the two agree. This small gain is where the modulated state wins over the uniform one. It is of the same order as the difference between the heating and the cooling run, so the energy alone cannot tell the PDW from the uniform state. The two are nearly degenerate there, and this is the near-degeneracy that we use in the main text to explain why thermal fluctuations can select the PDW around the self-dual point. The constrained MFT supports this. At $\tnem=1.0$ its energy is the same as that of the $|\Delta_x|=|\Delta_y|$ MFT and it lies very close to the relaxed MC, while at the other values it lies above the relaxed MC. The clear signal of the PDW is therefore not the energy but the pairing structure factor (Sec.~\ref{sec:sq}).

Compared with the free MFT, the relaxed MC lies higher, with the largest difference around $\tnem=1.2$--$1.4$ (Fig.~\ref{fig:diff}, left, panel (b)). The difference becomes small at large $\tnem$, where $|\Delta_x|$ and $|\Delta_y|$ are close again. At very large $\tnem$ the relaxation reaches the normal state, while the MFT keeps a very small gap, which is the same overestimate of the MFT that we see in $T_c$.

The raw MC energy lies above the relaxed one at every $\tnem$ (Fig.~\ref{fig:diff}, right). This difference is the thermal excess, the energy carried by the short-wavelength fluctuations that the relaxation removes. The raw energy is a poor estimate for the ordered state, which is why we compare the relaxed energy with the MFT.

The relaxed energies of the heating and the cooling run agree closely, and for large $\tnem$ they are the same (Fig.~\ref{fig:diff}, left). The raw energies of the two runs differ more, because each raw configuration carries its own thermal excess, and this difference is gone after the relaxation. The two runs end in states with the same free energy, so there is no hysteresis in the energy.

\subsection{Pairing symmetry}
\label{sec:cos}

We read the pairing symmetry from the relative phase $\theta_y-\theta_x$, through $\langle\cos(\theta_y-\theta_x)\rangle$. It is $-1$ for pure $d_{x^2-y^2}$ and $+1$ for extended $s$ ($s^{\pm}$), and it takes values in between for the time-reversal-breaking $d+is$ state. The uniform MFTs give the sequence known from earlier mean-field work \cite{fradkin2010,fernandes2014}. For $\tnem<1.0$ the state is $d+is$, with $\langle\cos(\theta_y-\theta_x)\rangle$ between $-0.36$ and $-0.23$. At $\tnem=1.0$ one bond amplitude vanishes, $|\Delta_x|=0$, so the pairing is on the $y$ bonds only and the relative phase is not defined; the free MFT gives $\langle\cos\rangle=-1$ at this point (Fig.~\ref{fig:mftfree}(b)). For all $\tnem>1.0$ it is $s^{\pm}$ with $\langle\cos\rangle=1$ (Fig.~\ref{fig:mftfree}(b)). The change from $d+is$ to $s^{\pm}$ is a jump at the self-dual point.

The restricted MC (heating run, raw configurations, as in the main text) gives the following (Table~\ref{tab:histpeaks}). For $\tnem\le0.4$ it is the $d+is$ state, with $\langle\cos(\theta_y-\theta_x)\rangle$ from $-0.48$ to $-0.33$, i.e.\ $\theta_{\rm rel}\approx119^{\circ}$ to $109^{\circ}$, and two broad peaks of the $\theta_{\rm rel}$ distribution on the two sides of $\pi$. For $0.6\le\tnem<1.0$ there is a single peak at $\pi$ and $\langle\cos\rangle$ is between $-0.82$ and $-0.94$. At $\tnem=1.0$ the pairing of the restricted MC ($|\Delta_x|=|\Delta_y|$) is $d$ wave, with $\langle\cos\rangle=-0.95$ and $\theta_{\rm rel}\approx180^{\circ}$. It is $-0.81$ at $\tnem=1.2$ and $-0.08$ at $1.4$, and for $\tnem\ge1.6$ it goes from $0.72$ to $0.94$ ($\theta_{\rm rel}\approx44^{\circ}$ to $20^{\circ}$), the gapless extended $s$ wave.

\begin{figure}[!htb]
\centering
\includegraphics[width=0.6\columnwidth]{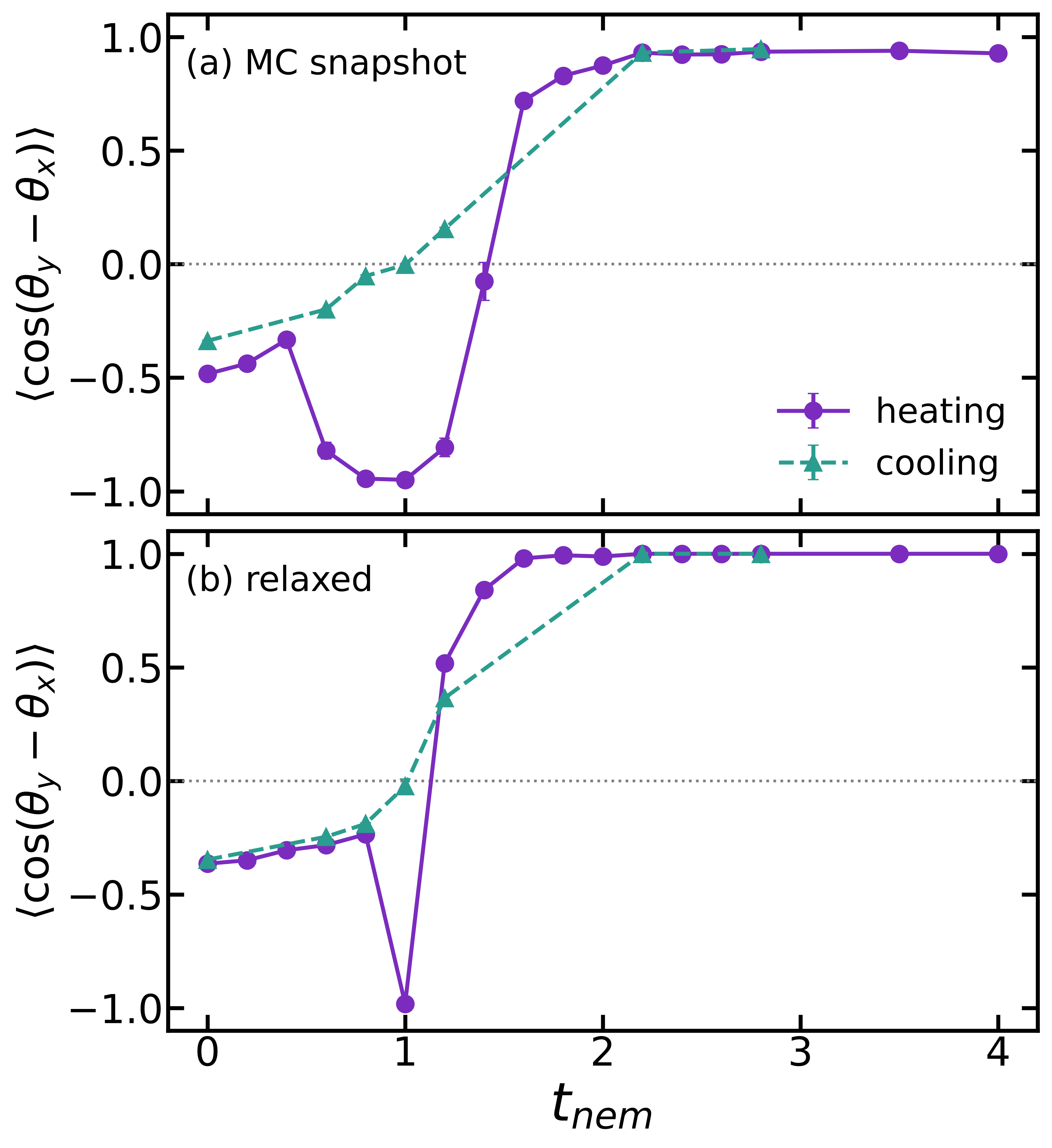}
\caption{$\langle\cos(\theta_y-\theta_x)\rangle$ against $\tnem$ at $T=0.005$ for (a) the raw and (b) the relaxed configurations, heating and cooling runs.}
\label{fig:cos}
\end{figure}

After the relaxation the MC gives the same sequence, but as a gradual change instead of a jump (Fig.~\ref{fig:cos}). For $\tnem<1.0$ it is the $d+is$ state with $\langle\cos(\theta_y-\theta_x)\rangle$ from $-0.36$ to $-0.23$, which means $\theta_{\rm rel}\approx111^{\circ}$ to $103^{\circ}$. At $\tnem=1.0$ the pairing of the relaxed restricted MC ($|\Delta_x|=|\Delta_y|$) is pure $d$ wave, with $\langle\cos\rangle\approx-1$ and $\theta_{\rm rel}\approx180^{\circ}$. For $1.0<\tnem\lesssim1.5$ it is $d+is$ again, and for larger $\tnem$ it goes to the gapless extended $s$ wave, with $\langle\cos\rangle$ between $0.52$ and $1$ ($\theta_{\rm rel}\approx59^{\circ}$ to $0^{\circ}$).

The raw configurations carry thermal noise in the phases, so their $\langle\cos\rangle$ sits closer to $-1$ in the PDW regime, because the heating run starts from the pure $d$-wave state and this memory is only removed by the relaxation (Fig.~\ref{fig:cos}(a), Table~\ref{tab:cosrel}). The relaxed cooling run, which starts from a random state, gives the same $d+is$ sequence at the other values of $\tnem$. Near the self-dual point the pure $d$-wave value is reached in the heating run, while the cooling run stays closer to $d+is$ (Table~\ref{tab:cosrel}).

\begin{table}[h]
\caption{$\langle\cos(\theta_y-\theta_x)\rangle$ of the restricted MC, averaged over the stored configurations, for the raw and the relaxed configurations of the heating and the cooling run.}
\label{tab:cosrel}
\footnotesize
\begin{tabular}{cc|rr|rr}
\toprule
 & & \multicolumn{2}{c|}{raw} & \multicolumn{2}{c}{relaxed}\\
$T$ & $\tnem$ & heating & cooling & heating & cooling\\
\midrule
0.005 & 0.6 & $-$0.8212 & $-$0.1971 & $-$0.2930 & $-$0.2480\\
0.005 & 0.8 & $-$0.9444 & $-$0.0526 & $-$0.2213 & $-$0.2313\\
0.005 & 1.0 & $-$0.9503 & $-$0.0016 & $-$0.9800 & $-$0.1411\\
0.005 & 1.2 & $-$0.8065 & $+$0.1563 & $+$0.5170 & $+$0.4802\\
\midrule
0.010 & 0.6 & $-$0.1678 & $-$0.2055 & $-$0.2904 & $-$0.2622\\
0.010 & 0.8 & $-$0.1597 & $-$0.0840 & $-$0.2532 & $-$0.2283\\
0.010 & 1.0 & $-$0.0865 & $+$0.0037 & $-$0.4118 & $-$0.0794\\
0.010 & 1.2 & $+$0.1363 & $+$0.1414 & $+$0.5468 & $+$0.4109\\
0.010 & 2.2 & $+$0.8796 & $+$0.8721 & $+$1.0000 & $+$1.0000\\
0.010 & 2.8 & $+$0.8980 & $+$0.9024 & $+$1.0000 & $+$1.0000\\
\bottomrule
\end{tabular}
\end{table}

Table~\ref{tab:cosq} lists, for the restricted MC (heating), the pairing amplitude and the position of the peak of $S(\bm q)=S_x+S_y$ in units of $2\pi/L$ (so $12$ is $\pi$). The peak is at $\bm q=(0,0)$ for $\tnem\le0.4$ ($d+is$). It is at $\bm q=(0,12)=(0,\pi)$ for $0.6\le\tnem\le1.4$, which is the PDW, and at $\bm q\approx0$, within one lattice step, for $\tnem\ge1.6$ ($s^{\pm}$). The two uniform MFTs have $\bm q=0$ throughout, so the PDW regime is the one they cannot reach. The rows $\tnem=10$ and $15$ are in the normal state, and the small $|\Delta|$ there is only the amplitude of the thermal noise of the field.

\begin{table}[h]
\caption{Restricted MC, heating run, $T=0.005$, $L=24$: pairing amplitude $|\Delta|$ and position $(Q_x,Q_y)$ of the peak of $S(\bm q)=S_x+S_y$ in units of $2\pi/L$.}
\label{tab:cosq}
\footnotesize
\begin{tabular}{c|rc}
\toprule
$\tnem$ & $|\Delta|$ & $\bm Q$\\
\midrule
0.0 & 0.7898 & (0,0) \\
0.2 & 0.7940 & (0,0) \\
0.4 & 0.7885 & (0,0) \\
0.6 & 0.7804 & (0,12) \\
0.8 & 0.7366 & (0,12) \\
1.0 & 0.6816 & (0,12) \\
1.2 & 0.6174 & (0,12) \\
1.4 & 0.5474 & (0,12) \\
1.6 & 0.4979 & (0,23) \\
1.8 & 0.4929 & (0,1) \\
2.0 & 0.4856 & (0,23) \\
2.2 & 0.4927 & (0,0) \\
2.6 & 0.4849 & (0,0) \\
2.8 & 0.4830 & (0,0) \\
3.5 & 0.4590 & (0,0) \\
10.0 & 0.0717 & (0,3) \\
15.0 & 0.0692 & (0,3) \\
\bottomrule
\end{tabular}
\end{table}

\subsection{Pairing structure factor and the PDW}
\label{sec:sq}

Here we show the pairing structure factors $S_x(\bm q)$ and $S_y(\bm q)$ behind Fig.~2(a) of the main text. A sharp peak at $\bm q=0$ means that the pairing field is the same everywhere. A sharp peak at $\bm q=(0,\pi)$ means that the pairing field flips sign from one row to the next along $y$, which is the PDW. We use the same definition as in the main text, for the $x$ and the $y$ bonds separately,
\begin{equation}
S_\alpha(\bm q)=\frac1N\sum_{ij}\langle\Delta^\alpha_i\Delta^{\alpha*}_j\rangle e^{i\bm q\cdot(\bm r_i-\bm r_j)},\qquad \alpha=x,y,
\label{eq:Sq}
\end{equation}
where $\langle\cdot\rangle$ is the average over the stored configurations. In the maps, $S_\alpha(\bm q)$ is divided by $N\langle|\Delta|^2\rangle$, so that its largest possible value is $1$ and every map uses the same color scale. ``Raw'' maps are made from the configurations as they come out of the MC, and ``relaxed'' maps from the same configurations after the relaxation of Sec.~\ref{sec:relax}.

\begin{figure}[!htb]
\centering
\begin{minipage}[c]{0.49\columnwidth}\centering
\includegraphics[width=\textwidth]{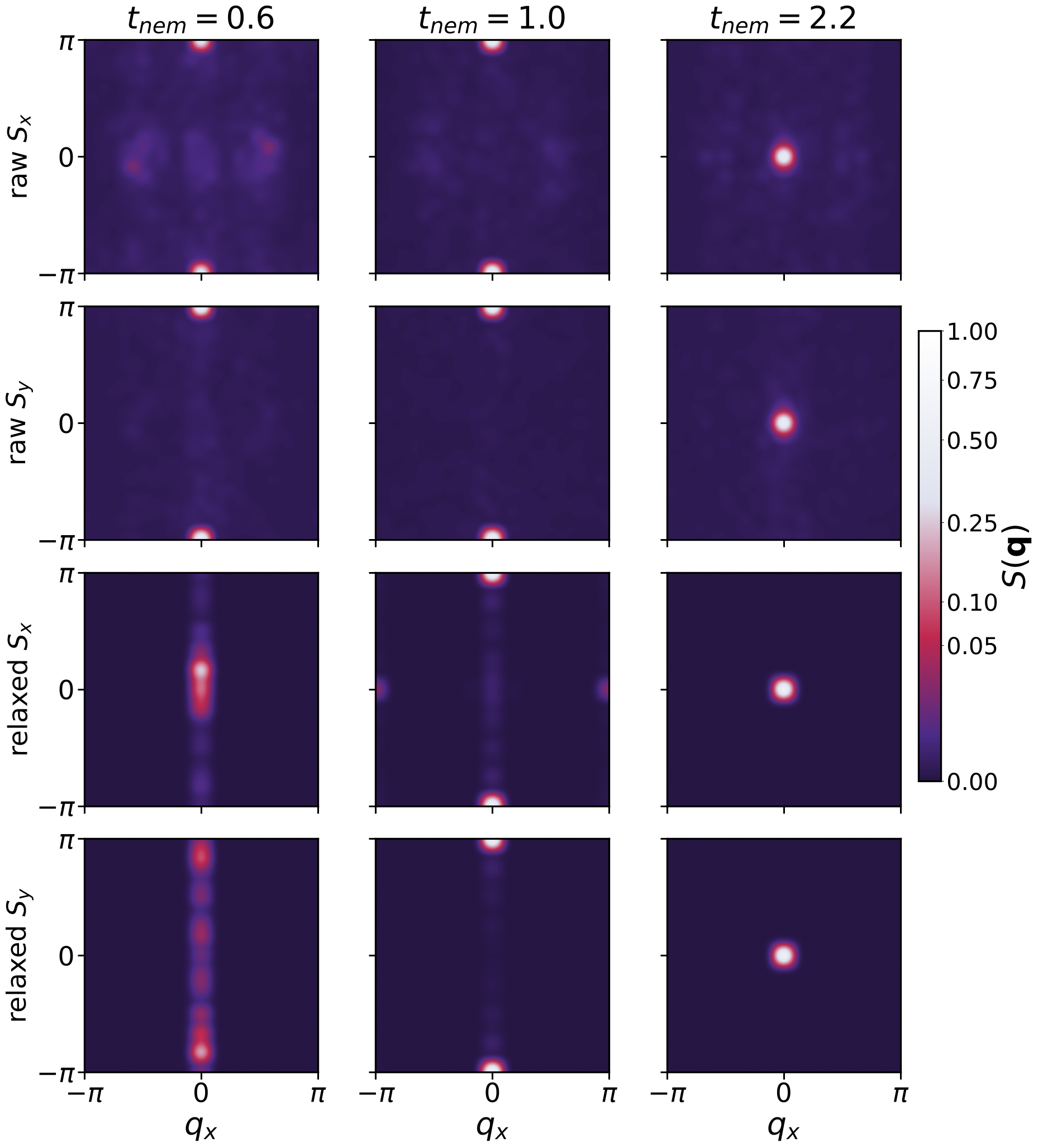}\\[2pt]{\small (a)}
\end{minipage}\hfill
\begin{minipage}[c]{0.49\columnwidth}\centering
\includegraphics[width=\textwidth]{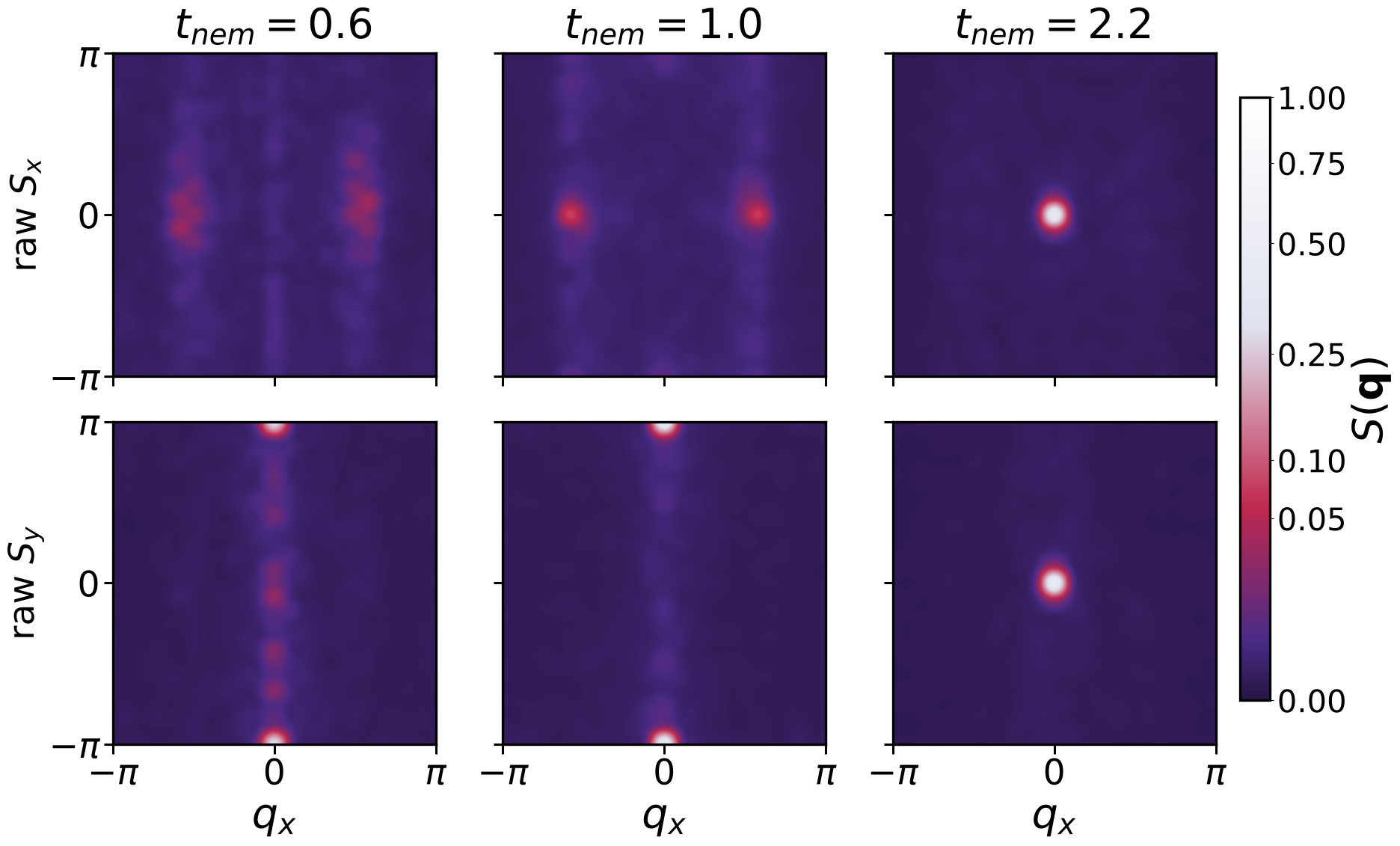}\\[2pt]{\small (b)}\\[8pt]
\includegraphics[width=0.72\textwidth]{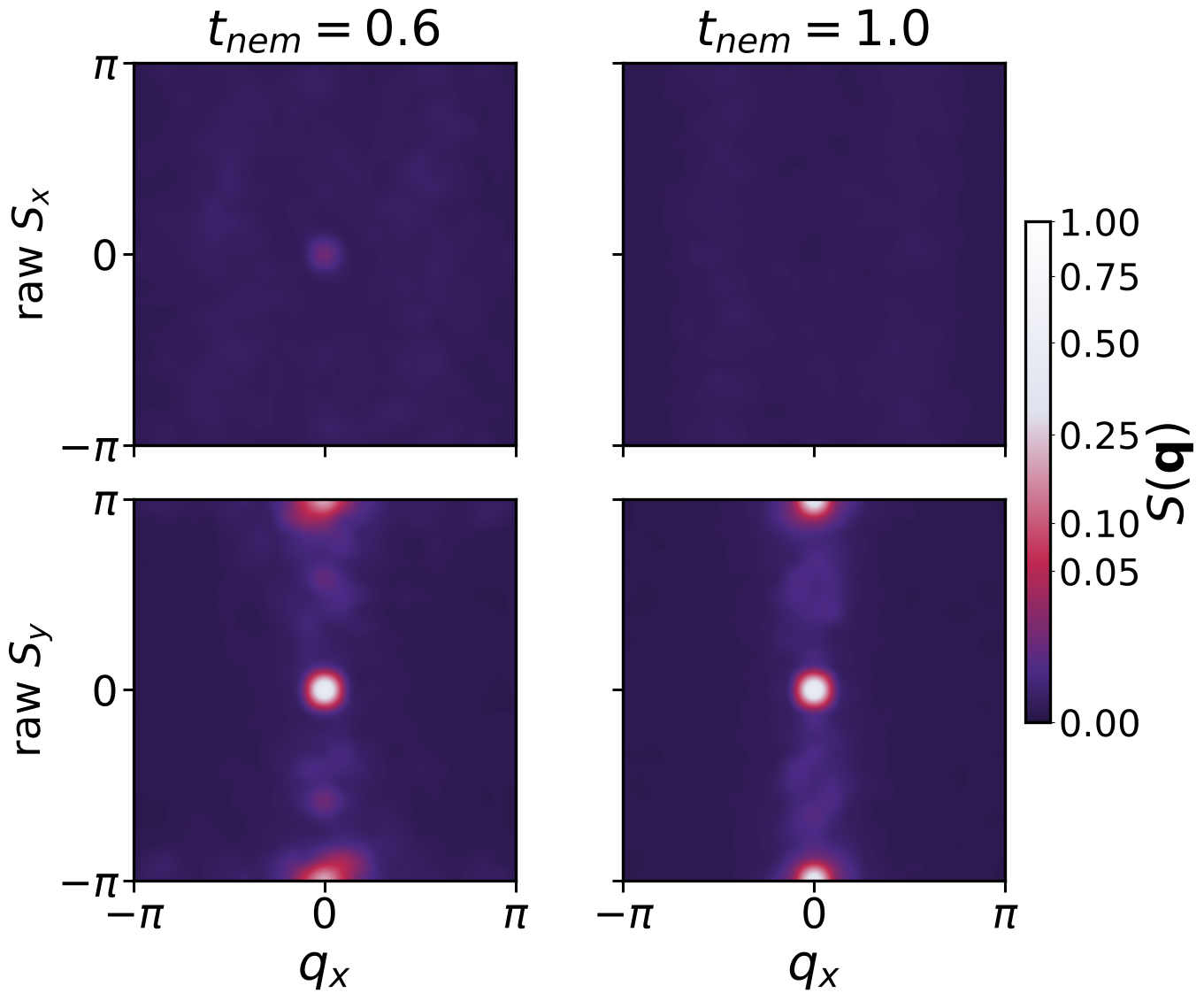}\\[2pt]{\small (c)}
\end{minipage}
\caption{Pairing structure factor of the heating runs. (a) Restricted MC, $T=0.005$, $\tnem=0.6$, $1.0$, $2.2$ (columns); rows from top to bottom are raw $S_x$, raw $S_y$, relaxed $S_x$, relaxed $S_y$. The relaxed $S_x$ at $\tnem=0.6$ is the map of Fig.~2(a) of the main text. (b) Restricted MC, $T=0.010$, raw $S_x$ (top) and raw $S_y$ (bottom). (c) Unrestricted MC, $T=0.005$, $\tnem=0.6$ and $1.0$, raw $S_x$ (top) and raw $S_y$ (bottom). Same color scale in all panels; $\bm q=(0,\pm\pi)$ lie at the upper and lower edges.}
\label{fig:sqheat}
\end{figure}

\emph{Heating run.} Fig.~\ref{fig:sqheat}(a) is the restricted heating run at $T=0.005$. The rows are raw $S_x$, raw $S_y$, relaxed $S_x$ and relaxed $S_y$. At $\tnem=0.6$ the raw $S_x$ and $S_y$ both show sharp peaks at $\bm q=(0,\pm\pi)$. After the relaxation the weight of $S_x$ sits near $\bm q=(0,0.17\pi)$ and is stretched along $q_y$, and this relaxed $S_x$ is the map shown in Fig.~2(a) of the main text. At $\tnem=1.0$ the $(0,\pm\pi)$ peaks stay in both the raw and the relaxed maps. At $\tnem=2.2$ every map has one peak at $\bm q=0$, the uniform extended $s$-wave state. So the $(0,\pi)$ modulation is clear in the raw configurations at $\tnem=0.6$, but the relaxation moves part of it to long wavelengths. This agrees with Sec.~\ref{sec:energies}, since at this $\tnem$ the uniform and the modulated states are close in energy. At $\tnem=1.0$ the modulation survives the relaxation.

At $T=0.010$ (Fig.~\ref{fig:sqheat}(b), raw maps only) the $(0,\pi)$ peak of $S_y$ is still there but weaker, and $S_x$ now has broad spots at $q_x\approx\pm0.6\pi$. These are the same spots as in the main text (Fig.~3(b)) and in Fig.~\ref{fig:thermal1}. At $\tnem=2.2$ the peak at $\bm q=0$ stays.

In the unrestricted MC the two amplitudes $|\Delta^x_i|$ and $|\Delta^y_i|$ are independent (Sec.~\ref{sec:mc}). Fig.~\ref{fig:sqheat}(c) shows its heating run at $\tnem=0.6$ and $1.0$. Here $S_y$ has its main peak at $\bm q=0$ and a smaller but clear peak at $(0,\pi)$, while $S_x$ has no peak. The real-space pairing field of this run is in Fig.~\ref{fig:realspace}.

\begin{figure}[!htb]
\centering
\begin{minipage}[c]{0.49\columnwidth}\centering
\includegraphics[width=\textwidth]{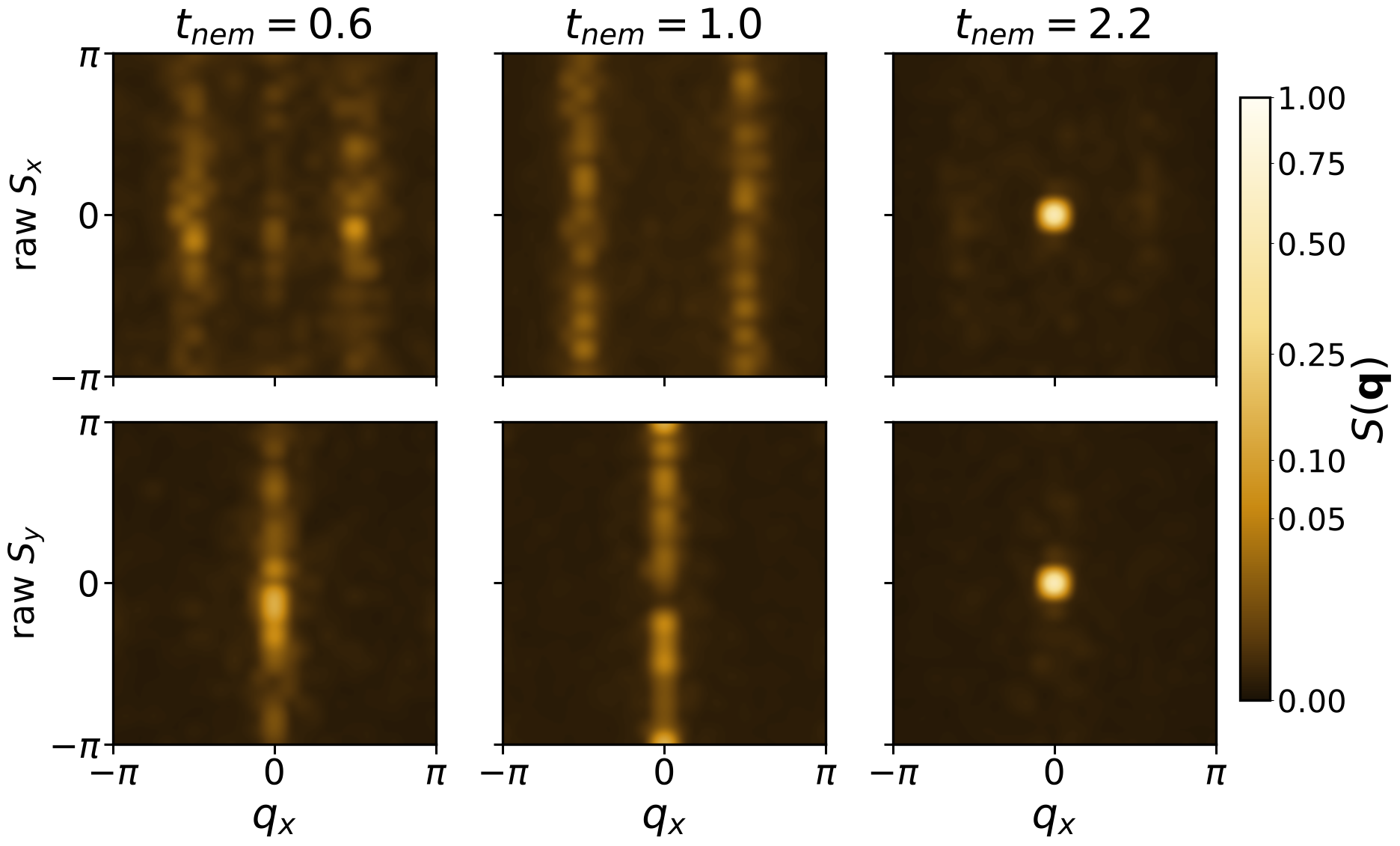}\\[2pt]{\small (a)}
\end{minipage}\hfill
\begin{minipage}[c]{0.49\columnwidth}\centering
\includegraphics[width=0.72\textwidth]{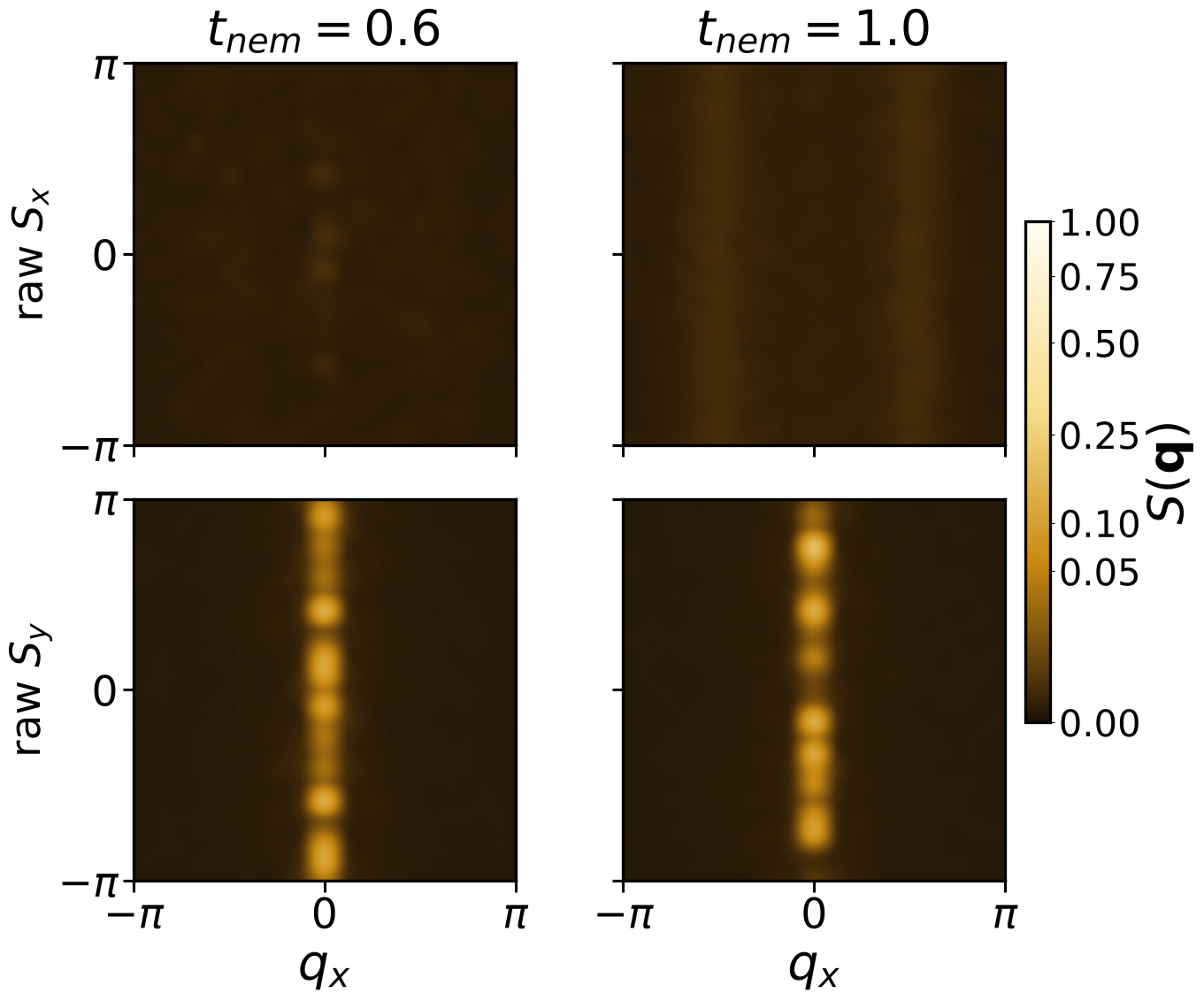}\\[2pt]{\small (b)}
\end{minipage}
\caption{Pairing structure factor of the cooling runs at $T=0.005$, raw $S_x$ (top row) and raw $S_y$ (bottom row). (a) Restricted MC for $\tnem=0.6$, $1.0$, $2.2$. (b) Unrestricted MC for $\tnem=0.6$ and $1.0$. Same color scale as Fig.~\ref{fig:sqheat}.}
\label{fig:sqcool}
\end{figure}

\begin{figure}[!htb]
\centering
\includegraphics[width=0.75\columnwidth]{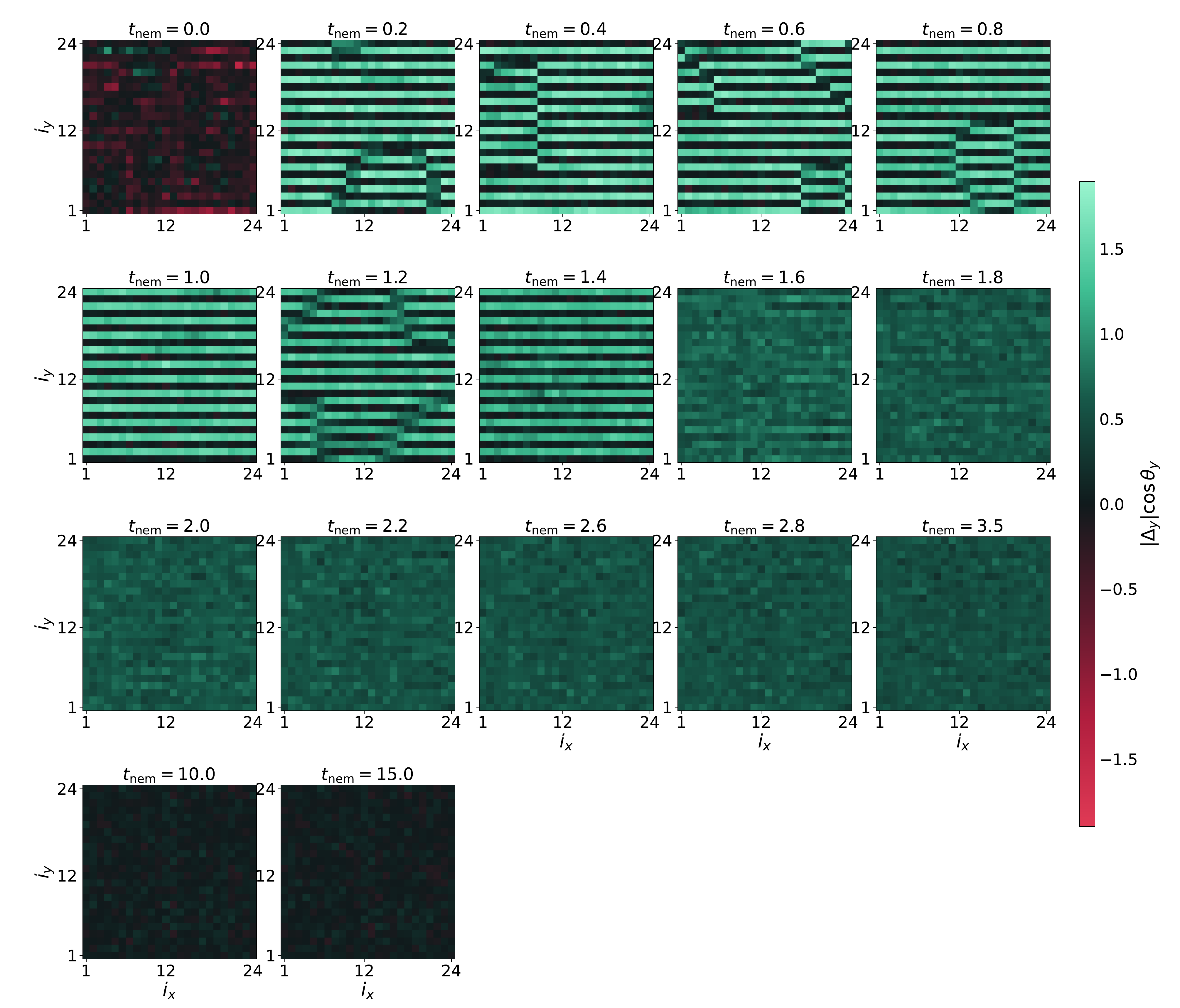}
\caption{Real-space signed pairing field $|\Delta^y_i|\cos\theta^y_i$ of the unrestricted MC (heating run, $T=0.005$, $L=24$) for $\tnem=0$, $0.2$, $0.4$, $0.6$, $0.8$, $1.0$, $1.2$, $1.4$, $1.6$, $1.8$, $2.0$, $2.2$, $2.6$, $2.8$, $3.5$, $10$ and $15$. The color scale is $\pm1.5$ in all panels.}
\label{fig:realspace}
\end{figure}

\emph{Cooling run.} Fig.~\ref{fig:sqcool}(a) is the restricted cooling run, which starts from a random state. It also gives finite-$\bm q$ peaks. At $\tnem=1.0$ the raw $S_y$ has a $(0,\pi)$ peak and $S_x$ shows vertical bands at $q_x\approx\pm\pi/2$. At $\tnem=0.6$ the weight sits at finite $\bm q$ close to $(0,\pm0.17\pi)$ and is stretched along $q_y$, like the relaxed $S_x$ of the heating run. At $\tnem=2.2$ the peak is at $\bm q=0$, as in the heating run. So both the heating and the cooling run give finite-$\bm q$ pairing around the self-dual point, in line with the main text. The peaks are sharper in the heating run, which starts from the PDW state of the constrained MFT. The unrestricted cooling run (Fig.~\ref{fig:sqcool}(b)) gives weaker peaks.

\FloatBarrier
\subsection{Unrestricted Monte Carlo}
\label{sec:freemc}

\begin{figure}[!htb]
\centering
\includegraphics[width=0.55\columnwidth]{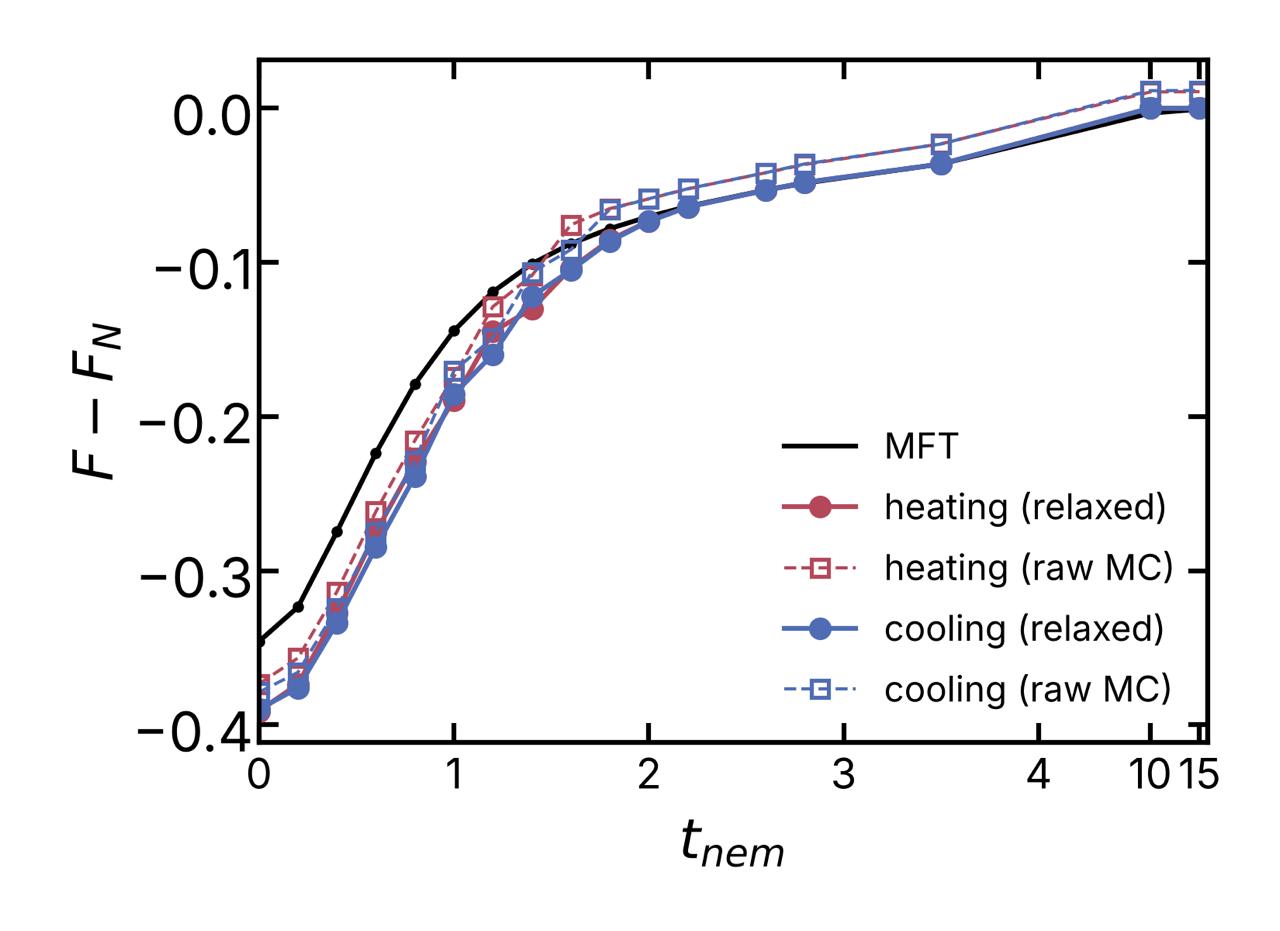}
\caption{Free energy per site measured from the normal state against $\tnem$ at $T=0.005$: free MFT (black line) and the unrestricted MC, heating (red) and cooling (blue), raw (open squares) and relaxed (full circles).}
\label{fig:freemc}
\end{figure}

Fig.~\ref{fig:freemc} shows the free energies of the unrestricted MC (heating and cooling, raw and relaxed) together with the free MFT. This is the unrestricted MC of the Fig.~5 inset of the main text, where the relaxed energies are plotted. The relaxed unrestricted-MC energy lies below the free MFT for $\tnem\lesssim1.6$, and the gap is largest at small $\tnem$ and decreases as $\tnem$ grows. It is also lower than the restricted MC. So the unrestricted MC reaches lower free energies than both the restricted MC and the uniform mean-field states, because it can vary both amplitudes and the spatial pattern. The two MC protocols coincide at large $\tnem$.

\section{Mean-field phase diagrams at zero field}
\label{sec:mfpd}

Here we collect the mean-field results that we compare the Monte Carlo with. The amplitude curves in Fig.~\ref{fig:mfpd2} are from the free MFT of Sec.~\ref{sec:mft}.

\subsection{Temperature and nematicity}
\label{sec:mfpd_T}

\begin{figure}[!htb]
\centering
\includegraphics[width=0.95\columnwidth]{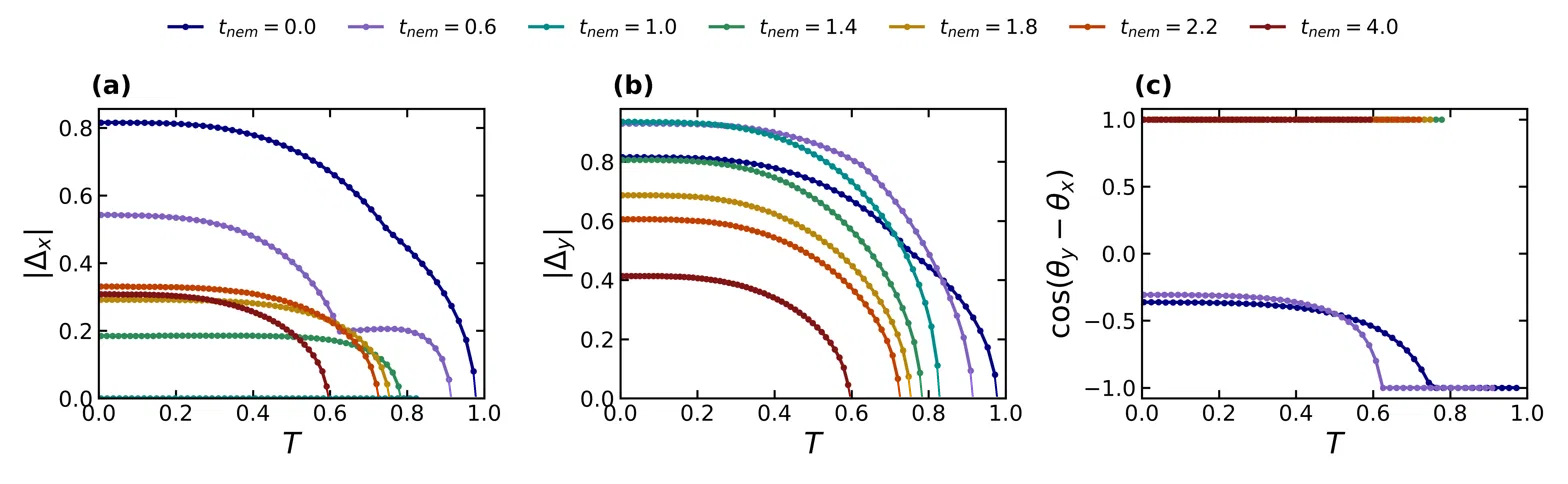}\\[4pt]
\includegraphics[width=0.58\columnwidth]{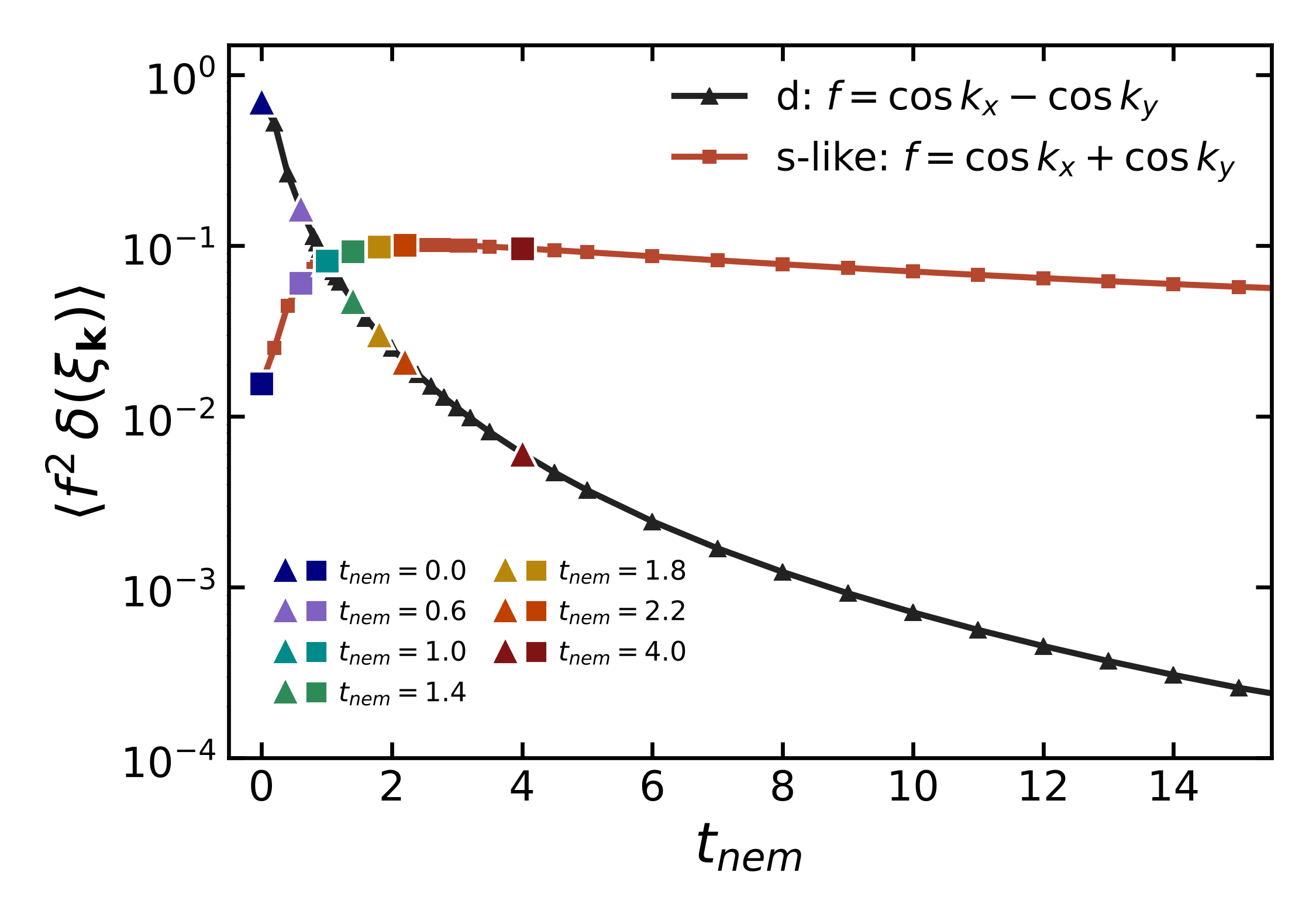}
\caption{Top: free MFT amplitudes (a) $|\Delta_x|$ and (b) $|\Delta_y|$, and (c) $\cos(\theta_y-\theta_x)$ against $T$ for several $\tnem$. Bottom: Fermi-surface weight $\langle f_{\bm k}^2\,\delta(\xi_{\bm k})\rangle$ of the $d$-wave form factor $f_{\bm k}=\cos k_x-\cos k_y$ (triangles) and of the $s$-like form factor $f_{\bm k}=\cos k_x+\cos k_y$ (squares) against $\tnem$.}
\label{fig:mfpd2}
\end{figure}

\begin{figure}[!htb]
\includegraphics[width=0.49\columnwidth]{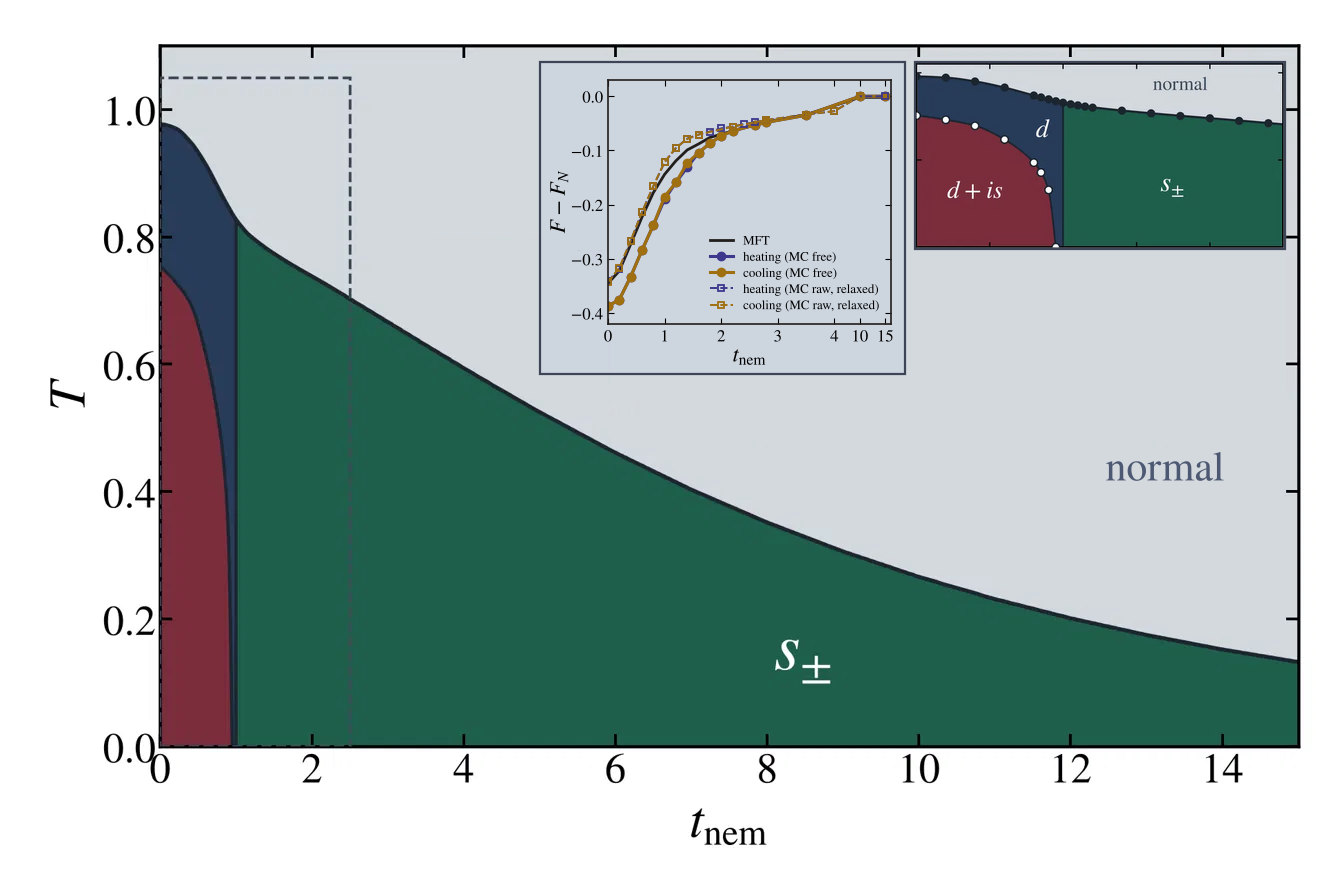}\hfill
\includegraphics[width=0.49\columnwidth]{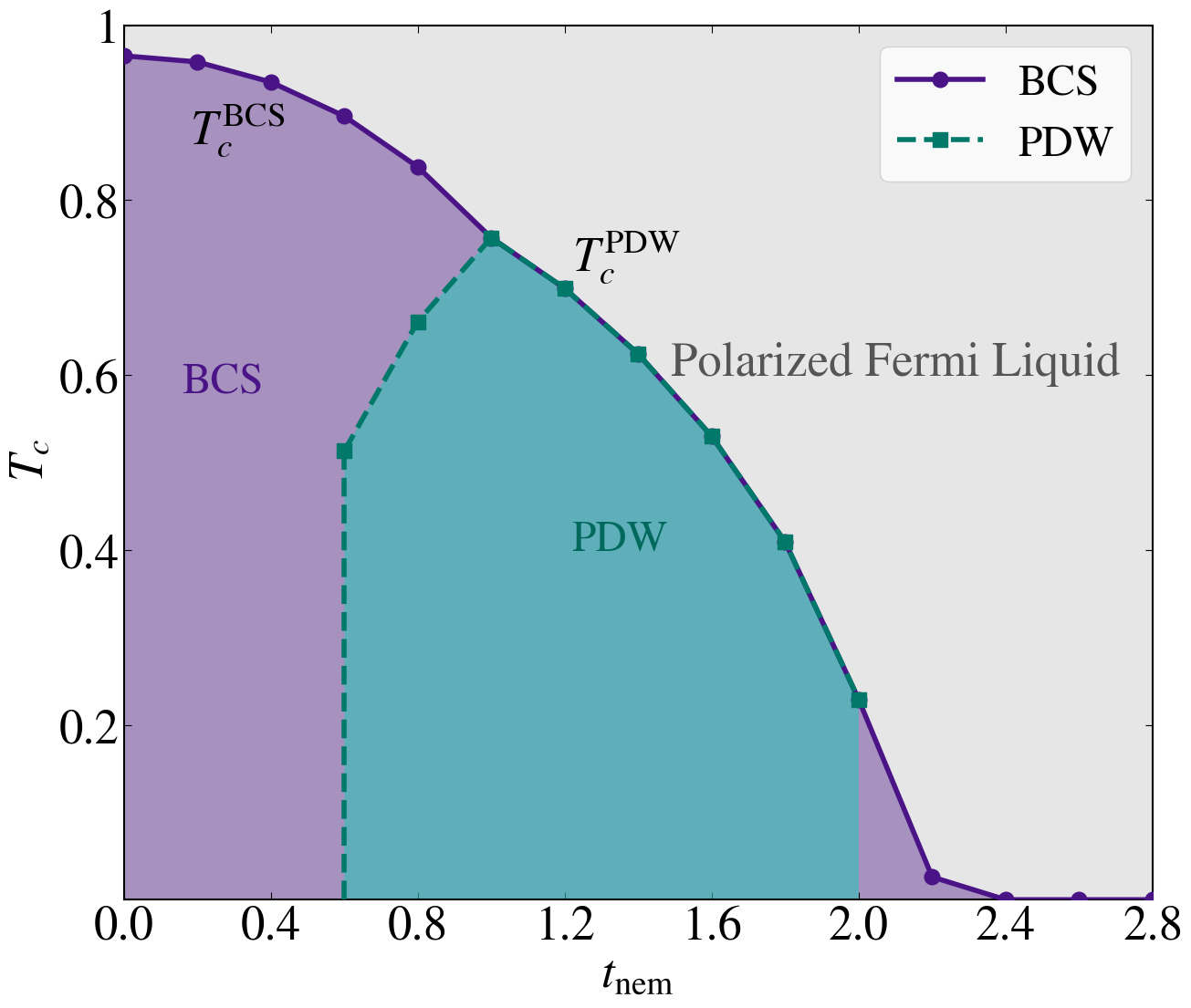}
\caption{Left: MFT phase diagram in the $\tnem$--$T$ plane at $h=0$ with the $d+is$, $d$, $s^{\pm}$ and normal regions; the insets show the free energy of the MFT and the MC against $\tnem$ and an enlargement of the small-$\tnem$ region. Right: transition temperatures of the uniform state ($T_c^{\rm BCS}$) and of the PDW state ($T_c^{\rm PDW}$, constrained MFT) in the MFT at $h=0$.}
\label{fig:mfpd1}
\end{figure}

Fig.~\ref{fig:mfpd1} (left) shows the MFT phase diagram in the $\tnem$--$T$ plane. There are three phases. At low $T$ and $\tnem<1.0$ there is a $d+is$ state. Above it there is a pure $d$-wave state, in a narrow region that closes at $\tnem=1.0$. For $\tnem>1.0$ there is the extended $s$ ($s^{\pm}$) state. The transition temperature is about $0.97$ at $\tnem=0$, and it falls slowly to about $0.13$ at $\tnem=15$. On heating, the $d+is$ state first loses its $s$ component and becomes pure $d$ wave, and only after that is the superconductivity lost. We can see this in the top row of Fig.~\ref{fig:mfpd2}, where $\cos(\theta_y-\theta_x)$ goes from its low-temperature value to $-1$ for $\tnem=0$ and $0.6$, and stays at $1$ for $\tnem\ge1.0$. The amplitudes show that $|\Delta_x|$ is never larger than $|\Delta_y|$. At the self-dual point $\tnem=1.0$ we get $|\Delta_x|=0$, so the pairing lives on the $y$ bonds only.

The finite-temperature MFT diagram at $h=0$ (Fig.~\ref{fig:mfpd1}, right) has two curves, $T_c^{\rm BCS}$ for the uniform state and $T_c^{\rm PDW}$ for the pair-density-wave state, which comes from the constrained MFT. $T_c^{\rm PDW}$ lies below $T_c^{\rm BCS}$ for $0.6\le\tnem\le1.0$. For $1.0\le\tnem\le2.0$ it follows $T_c^{\rm BCS}$, and the PDW appears directly from the normal state. The real-space maps of the constrained MFT pairing field (Fig.~\ref{fig:mffs}, bottom) show stripes, uniform along $x$, for $0.6\le\tnem\le2.0$. The map is uniform at $\tnem=0$ and $0.4$, and zero at $2.2$. So the PDW window of the MFT is $0.6\le\tnem\le2.0$, which is wider than the one of the MC, $\tnem\approx0.5$--$1.5$ (main text).

The biggest difference to the Monte Carlo is the temperature scale. The MFT $T_c$ is almost $1$ at $\tnem=0$, while the MC gives $T_c\approx0.022$ (main text). This is the usual overestimate of a theory without phase fluctuations. The difference is also clear at large $\tnem$. The MFT still has pairing at $\tnem=15$, whereas in the MC the pairing is gone at $\tnem\approx4.7$.

\subsection{Why the pairing symmetry changes}
\label{sec:mfpd_ff}

A simple way to see why the symmetry changes with $\tnem$ is to ask how much of the Fermi surface a given pairing form factor can use. We compute $\langle f_{\bm k}^{2}\,\delta(\xi_{\bm k})\rangle$, an average over the Brillouin zone with the nematic band $\xi_{\bm k}$, for the $d$-wave form factor $f_{\bm k}=\cos k_x-\cos k_y$ and for the $s$-like form factor $f_{\bm k}=\cos k_x+\cos k_y$ (Fig.~\ref{fig:mfpd2}, bottom). At $\tnem=0$ the $d$-wave form factor uses much more of the Fermi surface than the $s$-like one. As $\tnem$ increases, the $d$-wave weight drops quickly, while the $s$-like weight rises and then decreases slowly. The two curves cross near $\tnem\approx1$, which is where the MFT changes from $d$ to $s^{\pm}$. This is only a Fermi-surface argument and it ignores fluctuations. But it follows the same trend as the phase diagram: $d$ wave when the Fermi surface is close to the four-fold symmetric one, and $s^{\pm}$ once it has turned into two open sheets along $k_y$.

\subsection{Spectral weight of the uniform state}
\label{sec:mfpd_fs}

\begin{figure}[!htb]
\centering
\includegraphics[width=0.95\columnwidth]{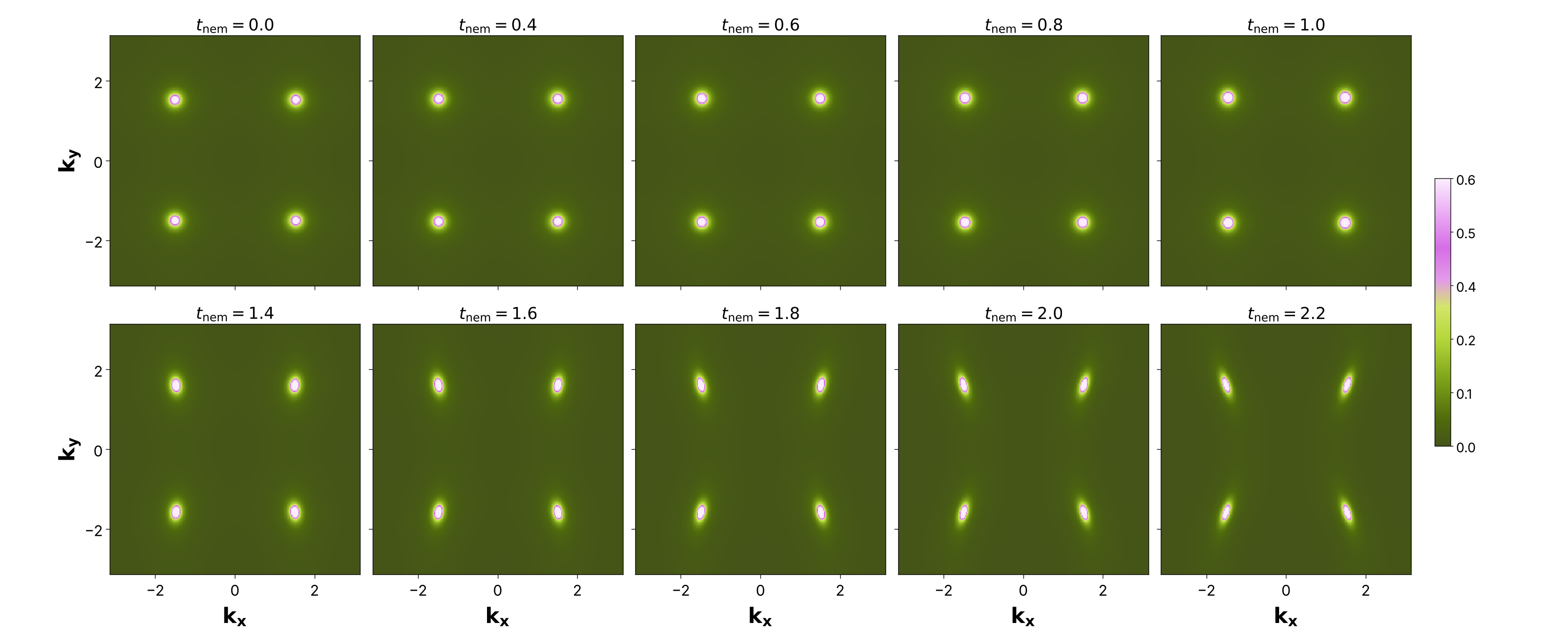}\\[4pt]
\includegraphics[width=0.95\columnwidth]{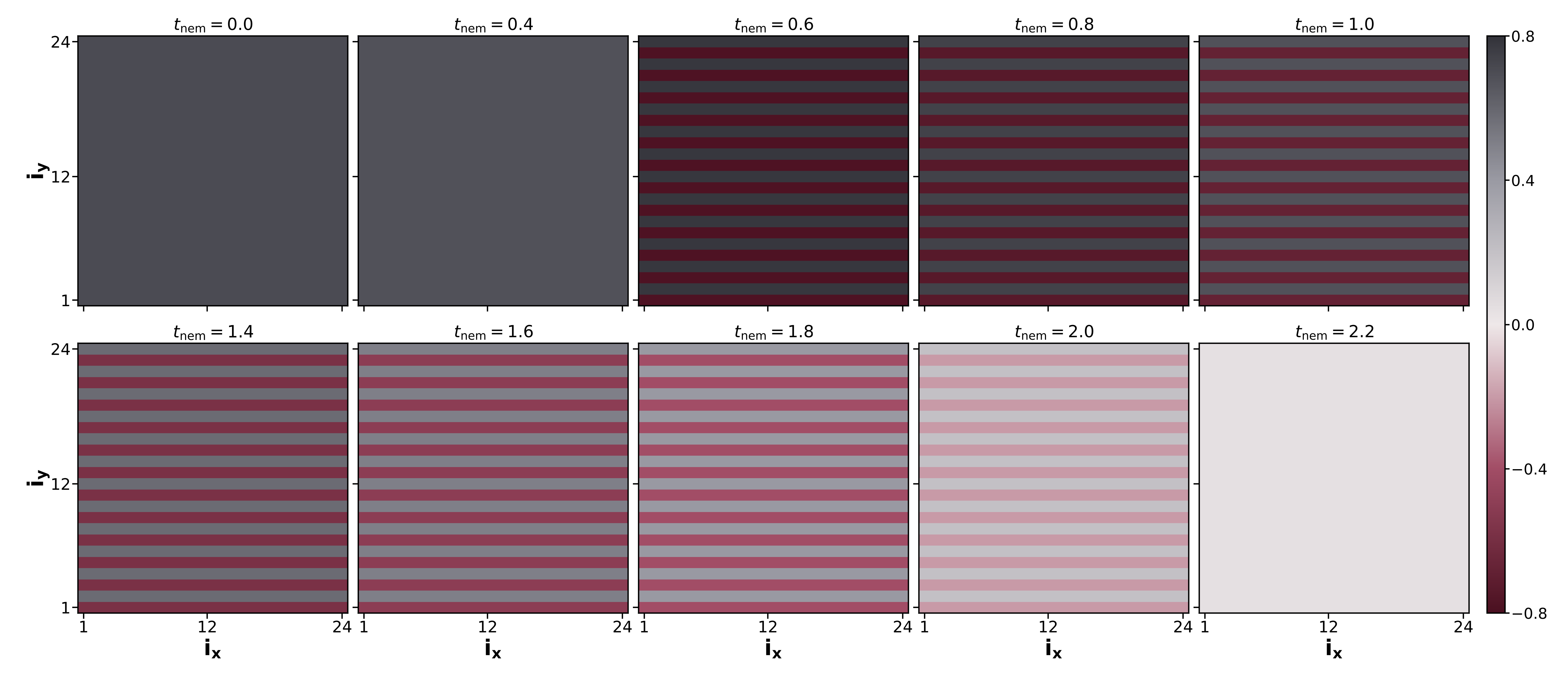}
\caption{Top: MFT low-energy spectral weight $A(\bm k,0)$ of the ground state for $\tnem=0$ to $2.2$. Bottom: real-space maps of the constrained MFT pairing field $\Delta_i$ for the same values of $\tnem$ ($L=24$).}
\label{fig:mffs}
\end{figure}

Fig.~\ref{fig:mffs} (top) shows the low-energy spectral weight $A(\bm k,0)$ of the mean-field ground state. For $\tnem\le1.0$ there are four round spots at $(\pm\pi/2,\pm\pi/2)$. For larger $\tnem$ they become tilted and elongated. The spots at $(\pm\pi/2,0)$ and $(\pm\pi/2,\pm\pi)$ that we see in the MC for the PDW are not there, as expected for a uniform state.

\section{Fermi surface and analytic estimates}
\label{sec:fs}

In this section we explain where the low-energy spectral weight $A(\bm k,\omega\approx0)$ of the main text (Fig.~5) sits, using simple analytic estimates, and we show them on top of the MC maps ($L=24$, $|U|=4.0$, $\mu=-0.2$). We only give the important steps.

Fig.~5 of the main text follows the Bogoliubov Fermi surface (BFS) through its Lifshitz transitions. At $\tnem^{c1}\approx0.5$ the pairing momentum changes from $\bm q=(0,0)$ to $(0,\pi)$ and the four point nodes of the $d+is$ state open into Bogoliubov Fermi pockets. The pockets grow with $\tnem$. At $\tnem^{c2}\approx1.5$, where the PDW gives way to the uniform state, they close back into point-like nodes, and at larger $\tnem$ the nodal points stretch into arcs. These are Lifshitz transitions of the BFS. They are not the normal-state one at $\tnem^{L}=0.1$ discussed below. The estimates in this section are more limited. They give the position of the low-energy features and the zero-energy crossings along selected momentum lines, mainly $k_x=\pm\pi/2$, and they do not map the BFS over the whole Brillouin zone. The zero-energy condition $|t_y|\ge|\mu|/2$ is met for $\tnem\le0.8$ and $\tnem\ge1.2$. Closer to the self-dual point the pockets shrink to hot spots pinned at $k_x=\pm\pi/2$, as in the main text.

\subsection{Normal-state Fermi surface}
\label{sec:fs_normal}

The normal-state band is $\xi_{\bm k}=-2t_{x}\cos k_x-2t_{y}\cos k_y-\mu$ with $t_x=t+\tnem/2$ and $t_y=t-\tnem/2$. At the high-symmetry points its energies are
\begin{equation}
\xi(0,0)=-4t-\mu,\quad \xi(\pi,\pi)=4t-\mu,\quad \xi(\pi,0)=2\tnem-\mu,\quad \xi(0,\pi)=-2\tnem-\mu .
\label{eq:xipoints}
\end{equation}
The first two do not depend on $\tnem$. The Fermi-surface topology of the bare band changes only once, when the saddle point at $(0,\pi)$ crosses the Fermi level at $\tnem^{L}=-\mu/2=0.1$. Below it the Fermi surface is a closed pocket around $\Gamma$. Above it there are two open sheets running along $k_y$ \cite{lifshitz1960}. At the self-dual point $\tnem=1.0$ we have $t_y=0$ and the sheets are straight lines, $\cos k_x=-\mu/(2t_x)$, i.e.\ decoupled chains. For $\tnem>1.0$ the hopping $t_y$ is negative, which is the same as shifting $k_y\to k_y+\pi$. So the Fermi surface is that of a positive-$t_y$ band shifted by $(0,\pi)$. The corrugation of the sheets reverses across the self-dual point, but the topology stays the same.

\subsection{Single-$\bm Q$ Bogoliubov-de Gennes analysis}
\label{sec:fs_bdg}

To find where the low-energy weight sits in the paired states, we take a single pairing momentum $\bm Q$. The pair $(\bm k\upa,\bm Q-\bm k\dna)$ sees the form factor
\begin{equation}
\Delta_{\bm Q}(\bm k)=2|\Delta_x|\cos\!\Big(k_x-\frac{Q_x}{2}\Big)+2|\Delta_y|e^{i\theta_{\rm rel}}\cos\!\Big(k_y-\frac{Q_y}{2}\Big),
\label{eq:DQ}
\end{equation}
with $\theta_{\rm rel}=\theta_y-\theta_x$. For $\bm Q=0$ this is $2|\Delta_x|\cos k_x+2|\Delta_y|e^{i\theta_{\rm rel}}\cos k_y$, and for $\bm Q=(0,\pi)$ it is $2|\Delta_x|\cos k_x+2|\Delta_y|e^{i\theta_{\rm rel}}\sin k_y$. In the basis $(c_{\bm k\upa},c^{\dagger}_{\bm Q-\bm k\dna})$, and with a Zeeman field $h$, the problem is a $2\times2$ matrix,
\begin{equation}
\mathcal H_{\bm k}=\begin{pmatrix}\xi_{\bm k}-h & \Delta_{\bm Q}(\bm k)\\ \Delta^{*}_{\bm Q}(\bm k) & -(\xi_{\bm Q-\bm k}+h)\end{pmatrix},
\end{equation}
with the eigenvalues
\begin{equation}
E_{\pm}(\bm k)=A_{\bm k}-h\pm\sqrt{S_{\bm k}^{2}+|\Delta_{\bm Q}(\bm k)|^{2}},\qquad S_{\bm k}=\tfrac12(\xi_{\bm k}+\xi_{\bm Q-\bm k}),\quad A_{\bm k}=\tfrac12(\xi_{\bm k}-\xi_{\bm Q-\bm k}).
\label{eq:Epm}
\end{equation}
The other spin block follows with $h\to-h$. Zero-energy quasiparticles exist where $(A_{\bm k}-h)^2=S_{\bm k}^2+|\Delta_{\bm Q}(\bm k)|^2$. Where this has no solution, the low-energy weight sits at the minimum of $|E_\pm|$. We go through the three regimes of the main text at $h=0$.

\emph{Uniform $d+is$ ($\tnem\lesssim0.4$).} For $\bm Q=0$ we have $A_{\bm k}=0$ and $E_\pm=\pm\sqrt{\xi_{\bm k}^2+|\Delta(\bm k)|^2}$. For a complex relative phase, $\Delta(\bm k)=0$ needs $\cos k_x=\cos k_y=0$, i.e.\ the four points $(\pm\pi/2,\pm\pi/2)$. There $\xi=-\mu=0.2\neq0$, so the gap does not close at these points. The spectrum is gapped, the gap is smallest on the Fermi surface next to them, and this is the low-energy weight seen in the main text. This does not depend on the amplitudes.

\emph{PDW, $\bm Q=(0,\pi)$ ($0.6\lesssim\tnem\lesssim1.4$).} Here $S_{\bm k}=-2t_x\cos k_x-\mu$ and $A_{\bm k}=-2t_y\cos k_y$. The pair energy $S_{\bm k}$ does not depend on $k_y$ or on $h$. On the lines $\cos k_x=0$ the $x$-bond part of the gap vanishes and $S_{\bm k}=-\mu$ is constant, so the gap is smallest there. All the low-energy weight of the PDW is therefore pinned to $k_x=\pm\pi/2$. On these lines the zero-energy condition gives
\begin{equation}
\cos^{2}k_y^{*}=\frac{\mu^{2}+4|\Delta_y|^{2}}{4t_y^{2}+4|\Delta_y|^{2}} .
\label{eq:pdw}
\end{equation}
A solution exists only if $|t_y|\ge|\mu|/2$, i.e.\ for $\tnem\le0.8$ or $\tnem\ge1.2$. Within the lines $k_x=\pm\pi/2$, no zero-energy solutions are obtained for $0.8<\tnem<1.2$, and the minimum of $|E_\pm|$ on these lines sits at $k_y=0,\pi$ with
\begin{equation}
E_{\min}=|\mu|-2|t_y| ,
\label{eq:Emin}
\end{equation}
which is $|\mu|=0.2$ at the self-dual point. This again does not depend on the amplitudes. So along $k_x=\pm\pi/2$ the Bogoliubov Fermi pockets \cite{agterberg2017,brydon2018} shrink as $\tnem\to1.0$, and in this window the bright spots of $A(\bm k,0)$ are the remaining hot spots, pinned at $k_x=\pm\pi/2$ with a gap minimum $E_{\min}$ along these lines, as described in the main text. Outside the window Eq.~\eqref{eq:pdw} gives zero-energy points on these lines, i.e.\ pockets. For small $|\Delta_y|$, Eq.~\eqref{eq:pdw} gives $\cos k_y^*=\pm|\mu|/(2|t_y|)$, which are the crossings of the normal and the folded Fermi surface ($\xi_{\bm Q-\bm k}=0$) with $k_x=\pm\pi/2$. A larger $|\Delta_y|$ pushes $k_y^*$ towards $0$ and $\pi$. For $|\Delta_y|\gg|t_y|$ the spots sit practically at $k_y=0,\pi$, as at $\tnem=0.6$ and $1.2$. The gapped window $0.8<\tnem<1.2$ lies inside the PDW window of the MC, which suggests a link, but we do not claim that it causes the PDW.

\emph{Nodal extended $s$ ($\tnem\gtrsim1.6$).} For $\theta_{\rm rel}=0$ the gap vanishes on the line $|\Delta_x|\cos k_x+|\Delta_y|\cos k_y=0$. With $\rho=|\Delta_y|/|\Delta_x|$ and $\xi_{\bm k}=0$ we get $\cos k_y^*=\mu/[2(t_x\rho-t_y)]$ and $\cos k_x^*=-\rho\cos k_y^*$. In the limit $\rho\to0$, where the strong $x$ bond dominates, this becomes
\begin{equation}
k_x^{*}=\pm\frac{\pi}{2},\qquad \cos k_y^{*}=-\frac{\mu}{2t_y},
\label{eq:sreg}
\end{equation}
so the Fermi surface is cut at $k_x=\pm\pi/2$. Since $t_y<0$ here, $k_y^*>\pi/2$, and $k_y^*\to\pi/2$ as $\tnem$ grows. A finite $\rho$ moves $k_y^*$ further towards $\pi/2$.

\begin{figure}[!htb]
\centering
\includegraphics[width=0.86\columnwidth]{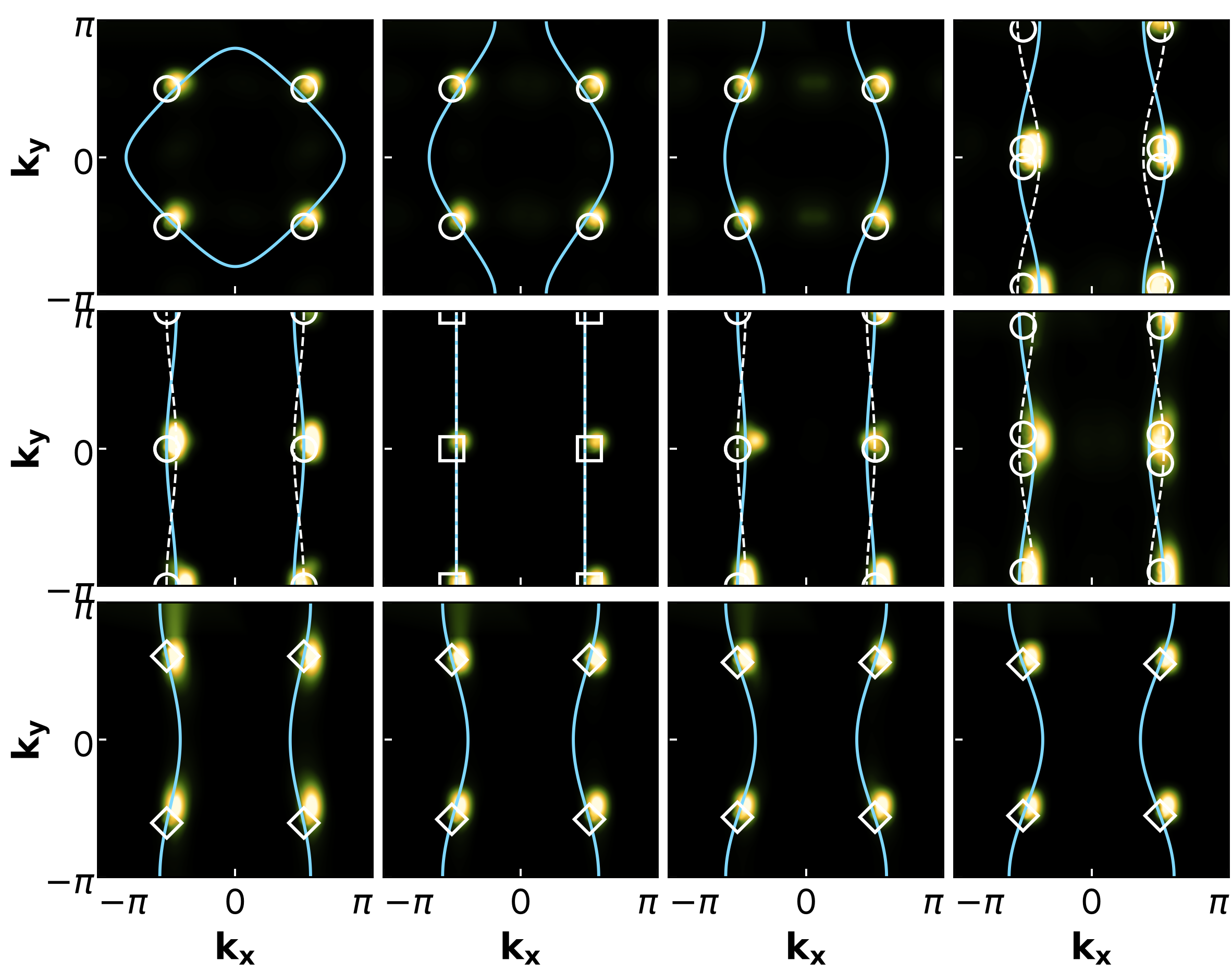}
\caption{Low-energy spectral weight $A(\bm k,\omega\approx0)$ of the MC at $T=0.005$ with the analytic estimates on top. The panels run from left to right and top to bottom through $\tnem=0$, $0.2$, $0.4$, $0.6$, $0.8$, $1.0$, $1.2$, $1.4$, $1.6$, $1.8$, $2.0$, $2.2$. Light-blue line: normal-state Fermi surface $\xi_{\bm k}=0$. White dashed line: folded Fermi surface $\xi_{\bm Q-\bm k}=0$ (PDW panels). Circles: reference gap-zero momenta of the uniform $d+is$ state and the predicted zero-energy points of the PDW state along $k_x=\pm\pi/2$ (Eq.~\eqref{eq:pdw}). Squares: gap minima along $k_x=\pm\pi/2$ for $0.8<\tnem<1.2$, where there is no zero-energy solution. Diamonds: the points of Eq.~\eqref{eq:sreg}.}
\label{fig:fsoverlay}
\end{figure}

Fig.~\ref{fig:fsoverlay} puts these estimates on the MC maps. The points of the $d+is$ state, the pinning to $k_x=\pm\pi/2$, the gap minima near $\tnem=1.0$ and the trend of $k_y^*$ in the $s$ regime do not need the amplitudes, and they agree with the maps within the momentum resolution $\pi/12$ of the $24\times24$ lattice. The circles of the PDW panels also need $|\Delta_y|$. For these we took the value that matches each map, so they are consistency checks and not independent tests.

\section{Temperature evolution, density of states and relative phase}
\label{sec:thermal}

\begin{figure}[!htb]
\centering
\includegraphics[width=0.8\columnwidth]{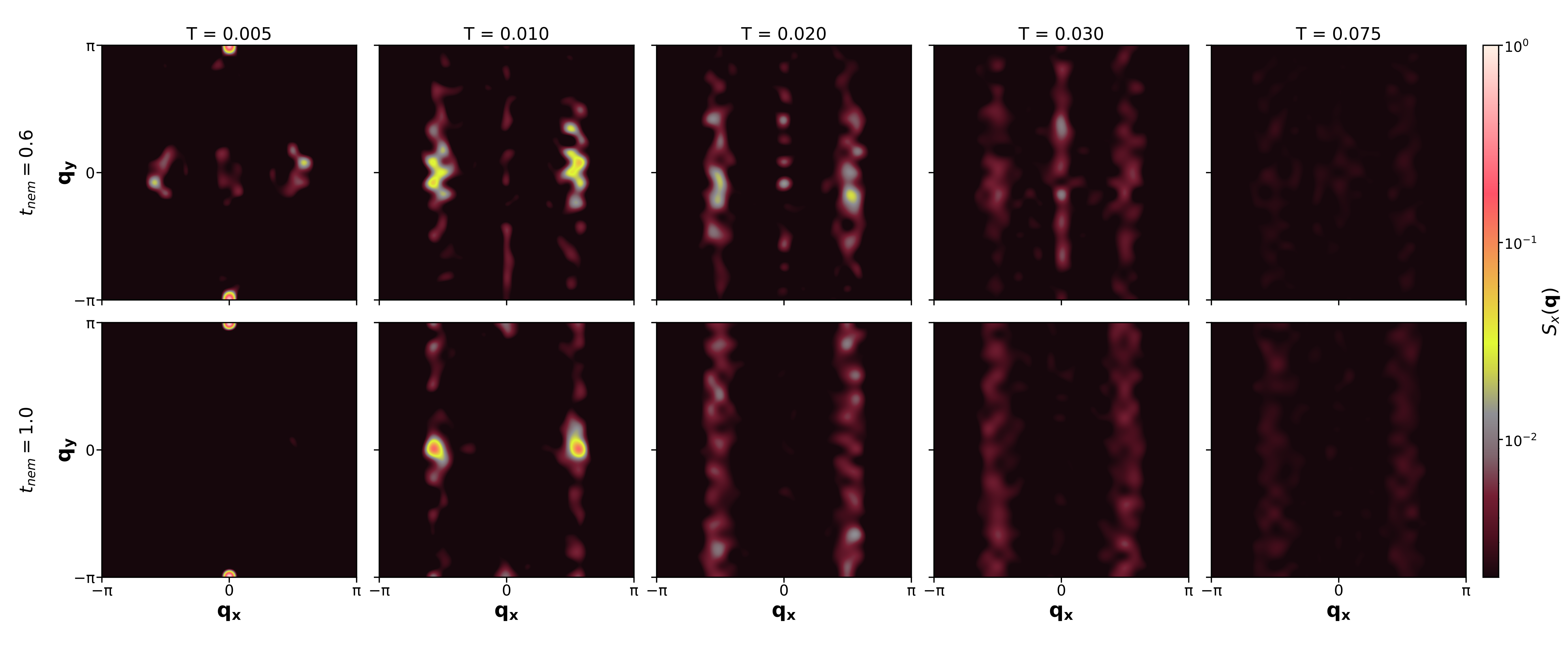}\\[2pt]
\includegraphics[width=0.8\columnwidth]{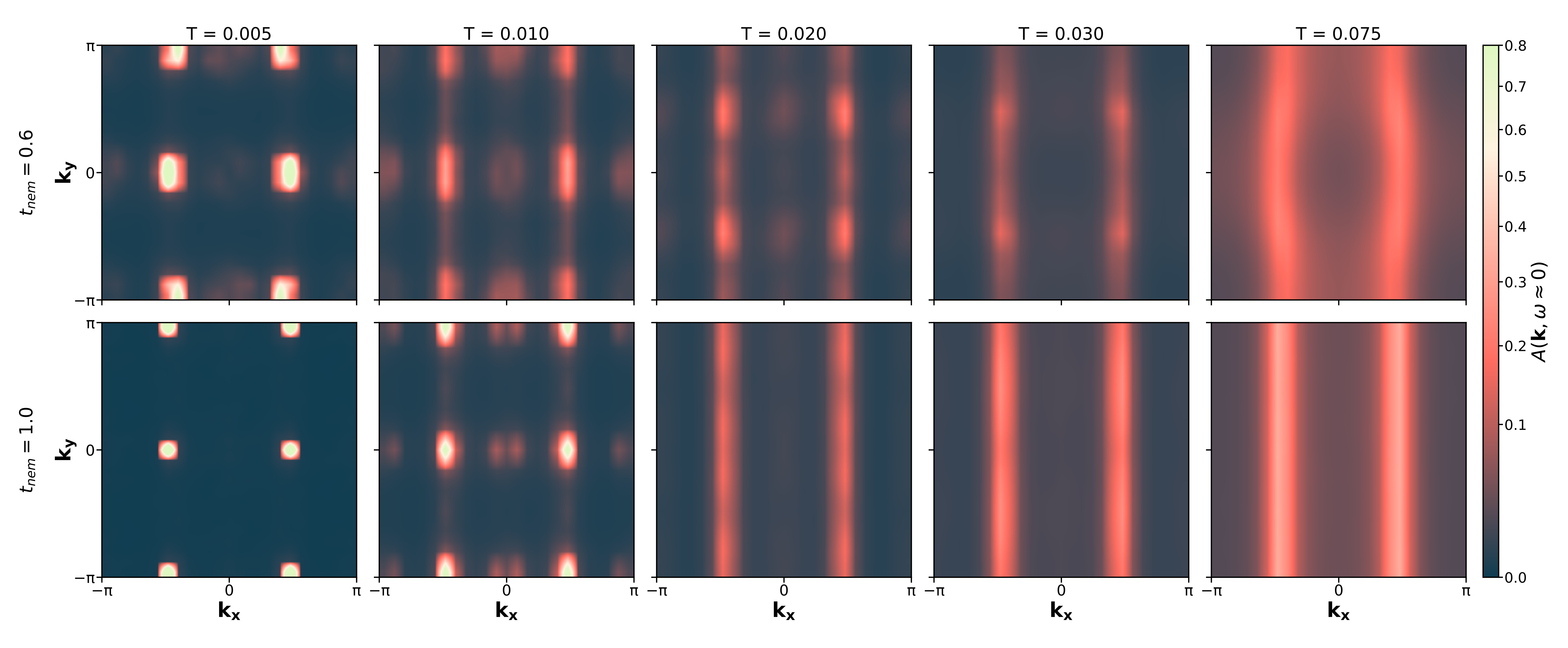}\\[2pt]
\includegraphics[width=0.8\columnwidth]{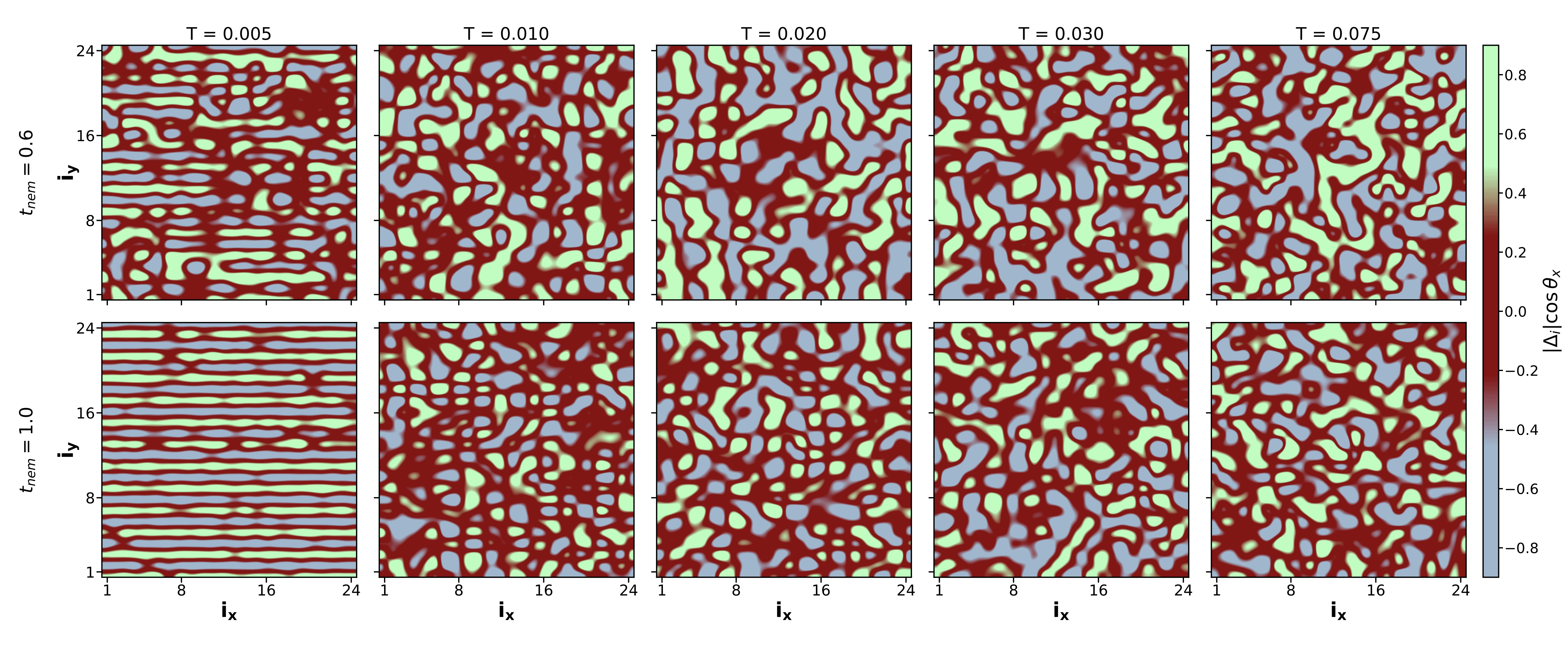}
\caption{Temperature evolution (heating run, $L=24$) for $\tnem=0.6$ (upper row of each strip) and $1.0$ (lower row) at $T=0.005$, $0.010$, $0.020$, $0.030$ and $0.075$. Top: structure factor $S_x(\bm q)$. Middle: low-energy spectral weight $A(\bm k,\omega\approx0)$. Bottom: pairing field $|\Delta_i|\cos\theta^x_i$ of a single configuration.}
\label{fig:thermal1}
\end{figure}

Fig.~\ref{fig:thermal1} follows the melting of the modulated state for $\tnem=0.6$ and $1.0$ (heating run) at $T=0.005$, $0.010$, $0.020$, $0.030$ and $0.075$. The case $\tnem=1.0$ is also discussed in Fig.~3 of the main text.

In the structure factor (top), the sharp peaks at $\bm q=(0,\pm\pi)$ at $T=0.005$ turn into broad peaks at $\bm q\approx(\pm0.6\pi,0)$ at $T=0.010$. At $T=0.020$ and $0.030$ these have become two vertical bands at $q_x\approx\pm\pi/2$, and at $T=0.075$ the bands are weak. At $\tnem=0.6$ there are already weak peaks near $(\pm\pi/2,0)$ at $T=0.005$, next to the main ones.

The low-energy spectral weight (middle) goes through the same steps. The spots at $(\pm\pi/2,0)$ and $(\pm\pi/2,\pm\pi)$ broaden along $k_y$ first. From $T=0.020$ they merge into lines along $k_y$ at $k_x\approx\pm\pi/2$, which is the Fermi surface of the nearly decoupled chains. At $\tnem=0.6$ these lines stay modulated along $k_y$ up to $T=0.030$.

In real space (bottom), the pairing field $|\Delta_i|\cos\theta^x_i$ at $T=0.005$ shows stripes that are uniform along $x$ and alternate along $y$. They are clean at $\tnem=1.0$ and have some defects at $\tnem=0.6$. From $T=0.010$ the stripes break up into irregular domains of both signs, a few lattice spacings wide, so there is no long-range order any more.

\begin{figure}[!htb]
\centering
\includegraphics[width=0.85\columnwidth]{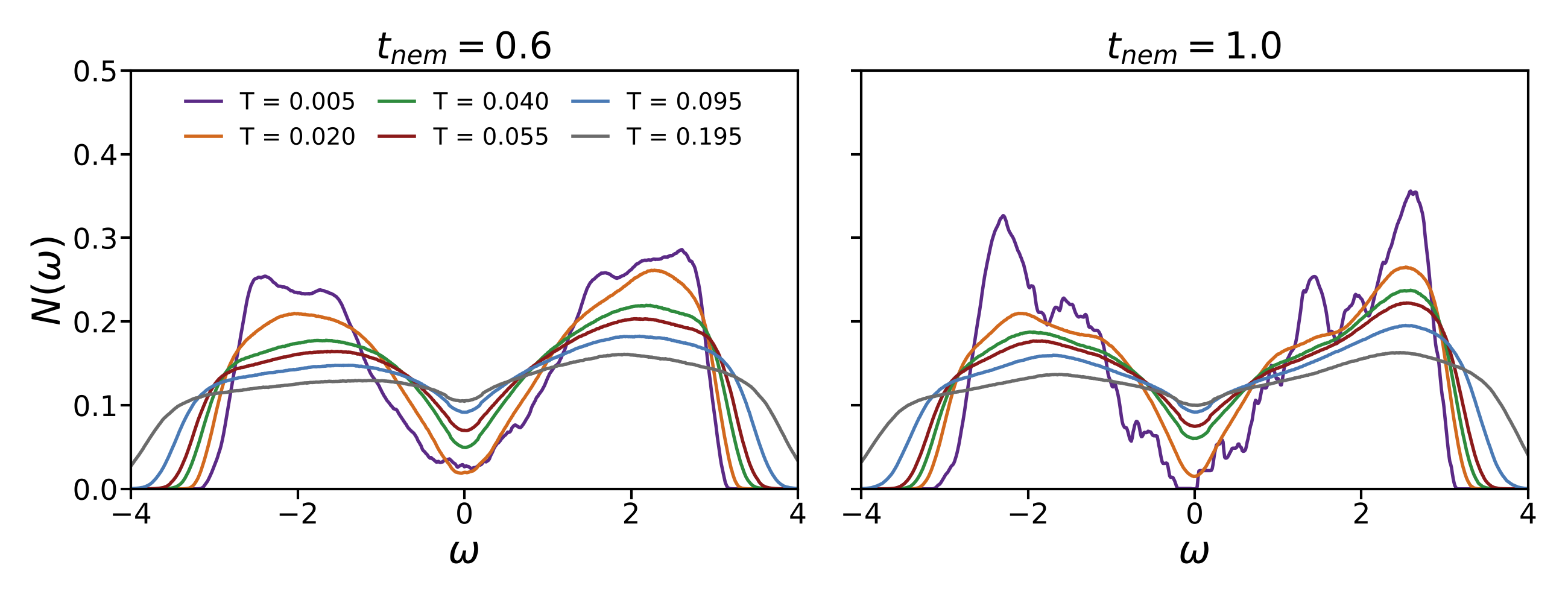}\\[2pt]
\includegraphics[width=0.85\columnwidth]{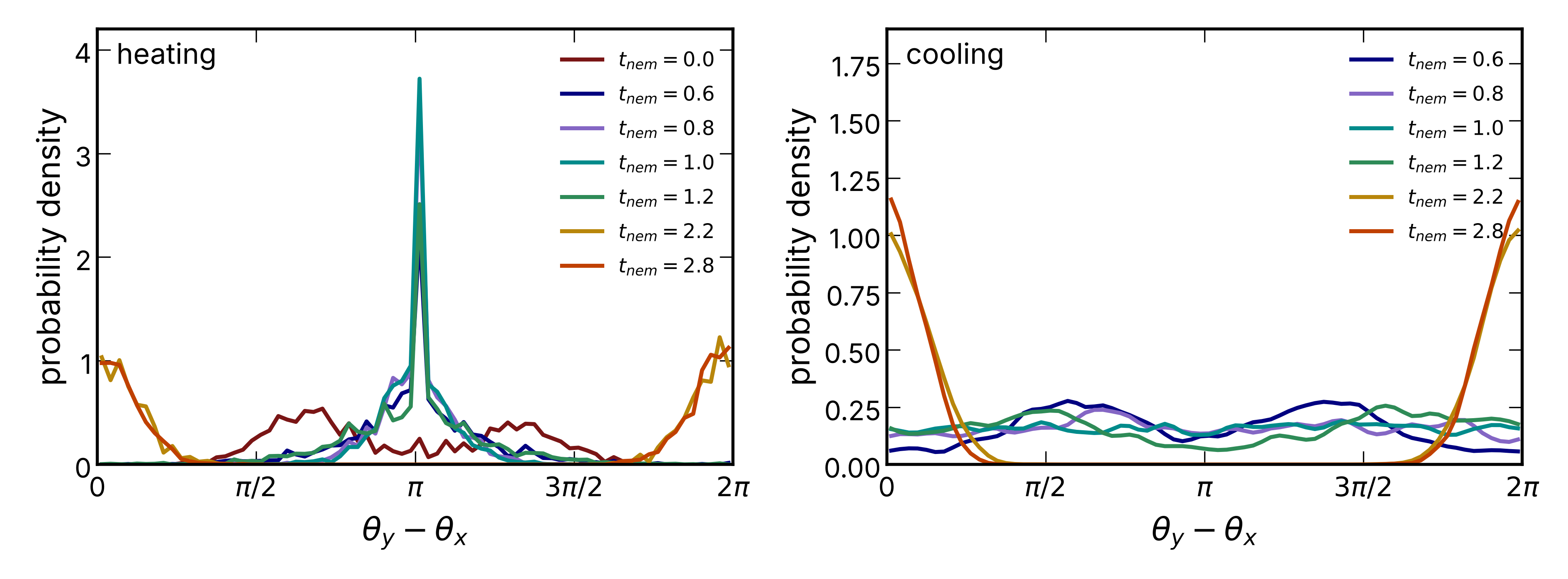}
\caption{Top: density of states $N(\omega)$ for $\tnem=0.6$ and $1.0$ at several temperatures. Bottom: distribution of the relative phase $\theta_y-\theta_x$ at $T=0.005$, heating run (including $\tnem=0.0$) and cooling run, both from raw configurations.}
\label{fig:thermal2}
\end{figure}

Fig.~\ref{fig:thermal2} (top) shows the density of states $N(\omega)$ for the same two values of $\tnem$ at $T=0.005$, $0.020$, $0.040$, $0.055$, $0.095$ and $0.195$. At the lowest temperature it is strongly suppressed around $\omega=0$ for both, and there are sharp peaks at the gap edges. At $\tnem=1.0$ there is a small gap around $\omega=0$, which is of the same order as $E_{\min}$ of Eq.~\eqref{eq:Emin}. The gap of the MC is somewhat smaller, which we put down to the broadening and the disorder of the configurations. As the temperature increases, the peaks broaden and the low-energy region fills up. A shallow dip around $\omega=0$ is still there at $T=0.195$, far above $T_c$. This points to short-range pair correlations at high temperature (main text).

Fig.~\ref{fig:thermal2} (bottom) shows the distribution of the relative phase $\theta_y-\theta_x$ of the raw configurations in the heating run at $T=0.005$ (ten configurations per $\tnem$). The peak positions are listed in Table~\ref{tab:histpeaks}. For $\tnem=0.2$ and $0.4$ there are two broad peaks on the two sides of $\pi$, at $0.62\pi$ and $1.40\pi$ and at $0.60\pi$ and $1.40\pi$. At $\tnem=0.0$ they are at $0.71\pi$ and $1.29\pi$, with a small peak at $\pi$ in between. Two peaks at $\pm$ the same angle are what the two time-reversal partners of the $d+is$ state look like. For $0.6\le\tnem\le1.2$ there is a single peak at $\pi$ ($1.01\pi$), the $d$-wave relative phase, and it is highest for $\tnem=0.8$ and $1.0$. At $\tnem=1.4$ the distribution is weak and broad, with its maximum near $\pi$. For $\tnem\ge1.6$ the peak is at $0$ (the values $1.96\pi$ and $1.99\pi$ are the same point as $0$ on the circle), as expected for the extended $s$ wave. The bin width is $2\pi/72\approx0.03\pi$, so the positions are good to about one bin.

\begin{table}[!htb]
\caption{Peak positions of the distribution of $\theta_y-\theta_x$ (raw configurations, heating run, $T=0.005$) and $\langle\cos(\theta_y-\theta_x)\rangle$ of the same configurations.}
\label{tab:histpeaks}
\centering
\begin{tabular}{ccc}
\toprule
$\tnem$ & peak position(s) & $\langle\cos\rangle$\\
\midrule
0.0 & $0.71\pi$, $1.29\pi$ & $-0.48$\\
0.2 & $0.62\pi$, $1.40\pi$ & $-0.44$\\
0.4 & $0.60\pi$, $1.40\pi$ & $-0.33$\\
0.6 & $1.01\pi$ & $-0.82$\\
0.8 & $1.01\pi$ & $-0.94$\\
1.0 & $1.01\pi$ & $-0.95$\\
1.2 & $1.01\pi$ & $-0.81$\\
1.4 & $1.01\pi$ (weak, broad) & $-0.08$\\
1.6 & $0.04\pi$ & $0.72$\\
1.8 & $0.01\pi$ & $0.83$\\
2.0 & $1.96\pi$ ($\equiv0$) & $0.87$\\
2.2 & $1.96\pi$ ($\equiv0$) & $0.93$\\
2.8 & $1.99\pi$ ($\equiv0$) & $0.94$\\
\bottomrule
\end{tabular}
\end{table}

\section{Zeeman field}
\label{sec:zeeman}

In the main text the Zeeman field $h$ is studied at $\tnem=1.0$ with the MC. Here we give the corresponding mean-field results and a short analytic estimate for the low-energy weight.

\subsection{Mean-field phase diagrams}
\label{sec:zeeman_mf}

\begin{figure}[!htb]
\includegraphics[width=0.49\columnwidth]{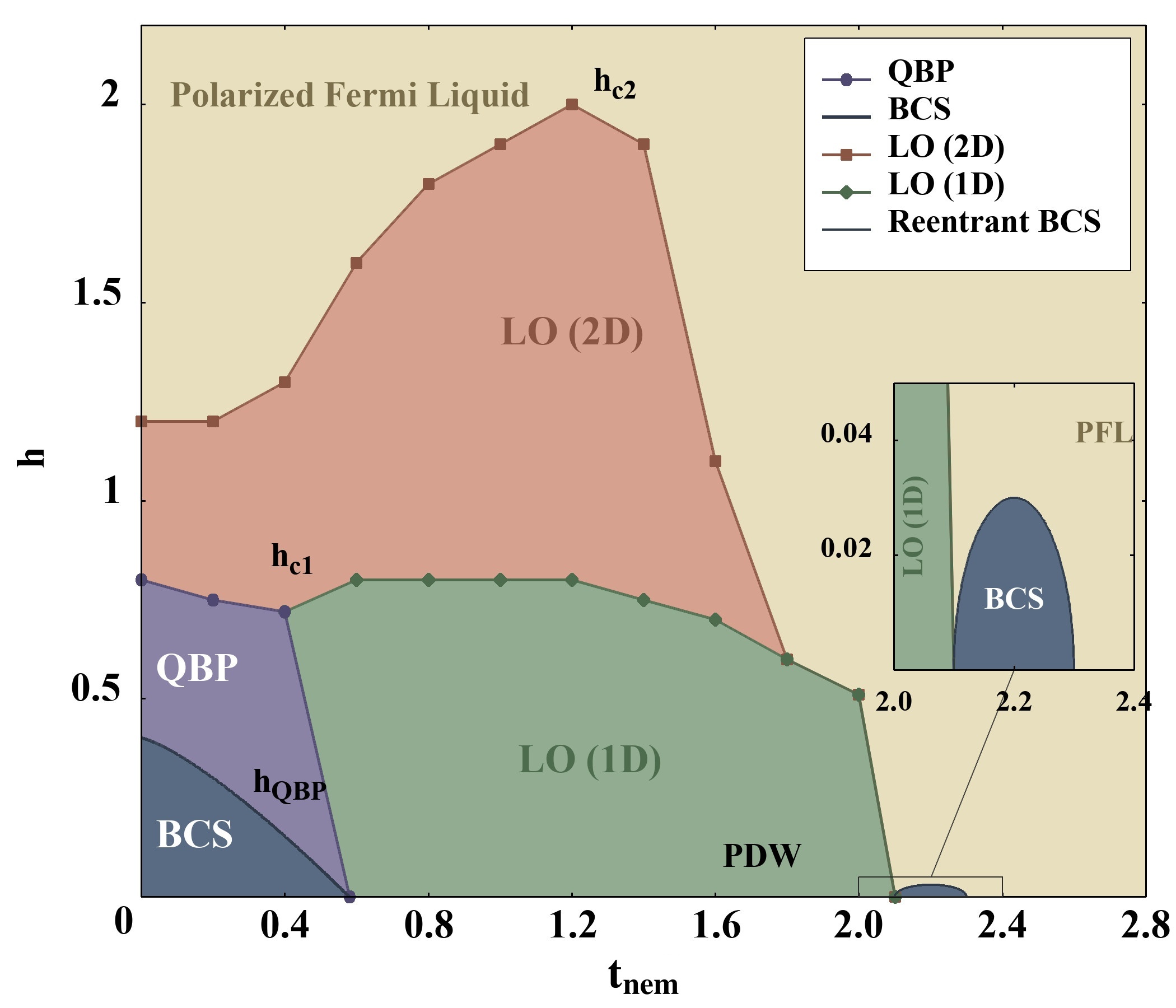}\hfill
\includegraphics[width=0.49\columnwidth]{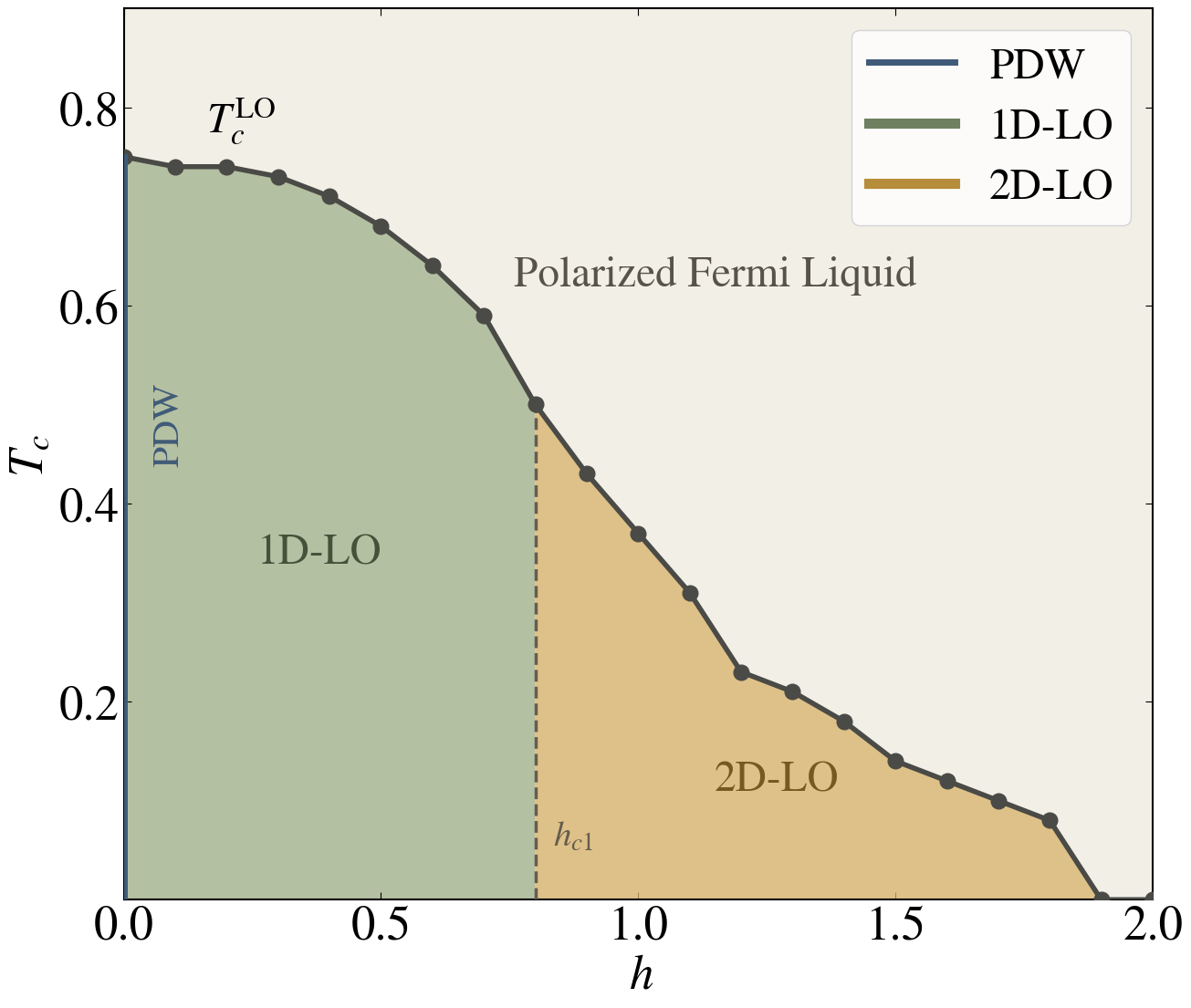}
\caption{Left: MFT ground-state phase diagram in the $\tnem$--$h$ plane (BCS, quantum breached pair (QBP), polarized PDW (1D LO) and 2D LO states, re-entrant BCS and polarized Fermi liquid; the inset enlarges the re-entrant BCS pocket). Right: MFT phase diagram in the $h$--$T$ plane at $\tnem=1.0$.}
\label{fig:zeemanpd}
\end{figure}

Fig.~\ref{fig:zeemanpd} (left) shows the MFT ground state in the $\tnem$--$h$ plane. At weak nematicity there is a BCS state at small $h$. For larger $h$ it turns into a quantum breached pair (QBP) state, which is a superconductor with gapless quasiparticles and a finite magnetization \cite{sarma1963,liu2003,forbes2005}. For $0.6\lesssim\tnem\lesssim2.0$ the state at small $h$ is a polarized PDW (one-dimensional LO) state with $\bm q=(0,\pi)$, which continues the PDW of $h=0$. It gives way to a two-dimensional LO (2D LO) state at $h_{c1}\approx0.8$ for $0.6\lesssim\tnem\lesssim1.2$, and $h_{c1}$ becomes smaller at larger $\tnem$. The upper critical field $h_{c2}$ has its maximum around $\tnem=1.2$ and drops quickly for larger $\tnem$. There is a very small re-entrant BCS pocket around $\tnem\approx2.2$ at very small $h$.

The finite-temperature diagram at $\tnem=1.0$ (Fig.~\ref{fig:zeemanpd}, right) has the same sequence: PDW at $h=0$, then polarized PDW and 2D LO, with $h_{c1}\approx0.8$. In the MFT the transition temperature falls with $h$ and vanishes at a field larger than in the MC. In the MC of the main text, $T_c$ stays at its $h=0$ value up to $h_{c1}$, and the 2D LO state is lost already at $h_{c2}\approx1.5$. So the MFT again overestimates how stable the ordered state is.

\begin{figure}[!htb]
\centering
\includegraphics[width=0.9\columnwidth]{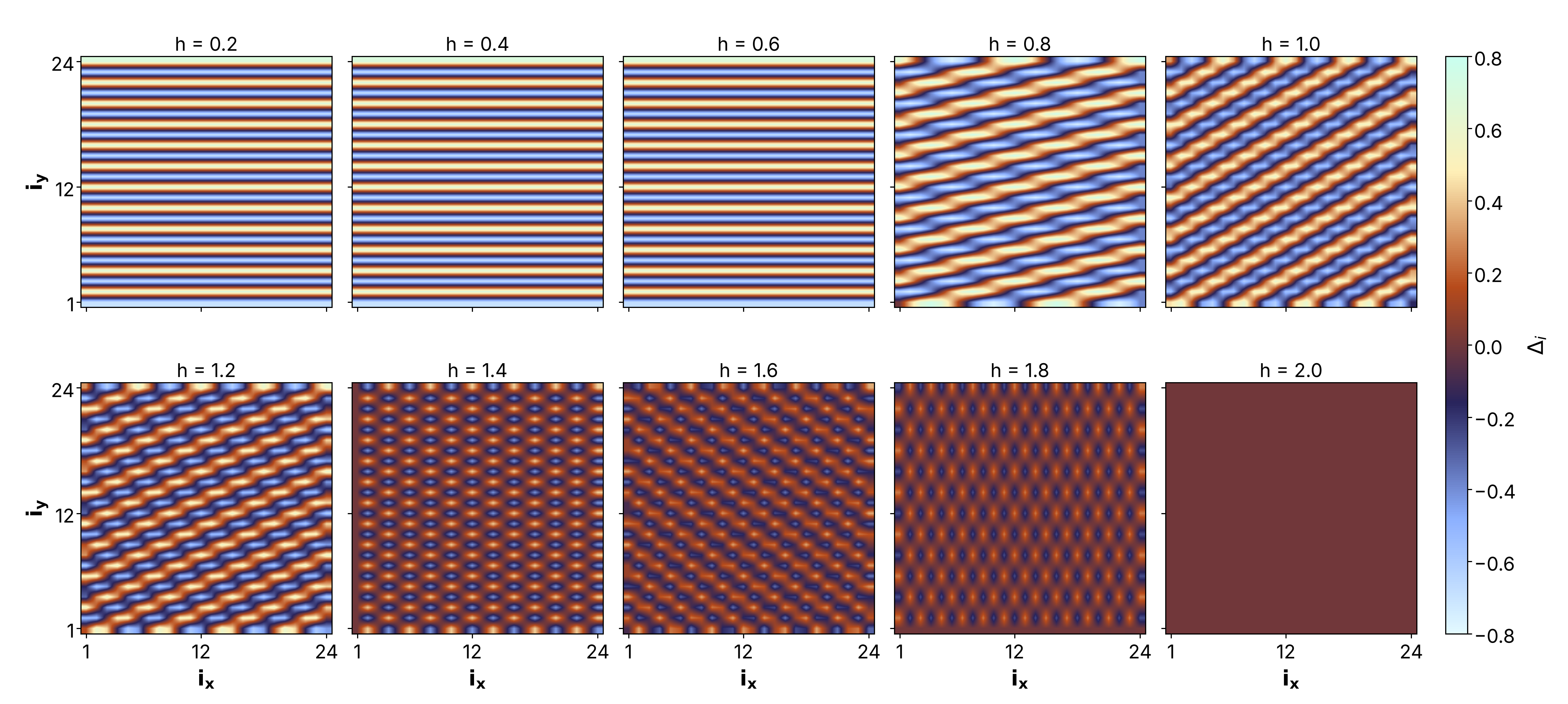}\\[2pt]
\includegraphics[width=0.9\columnwidth]{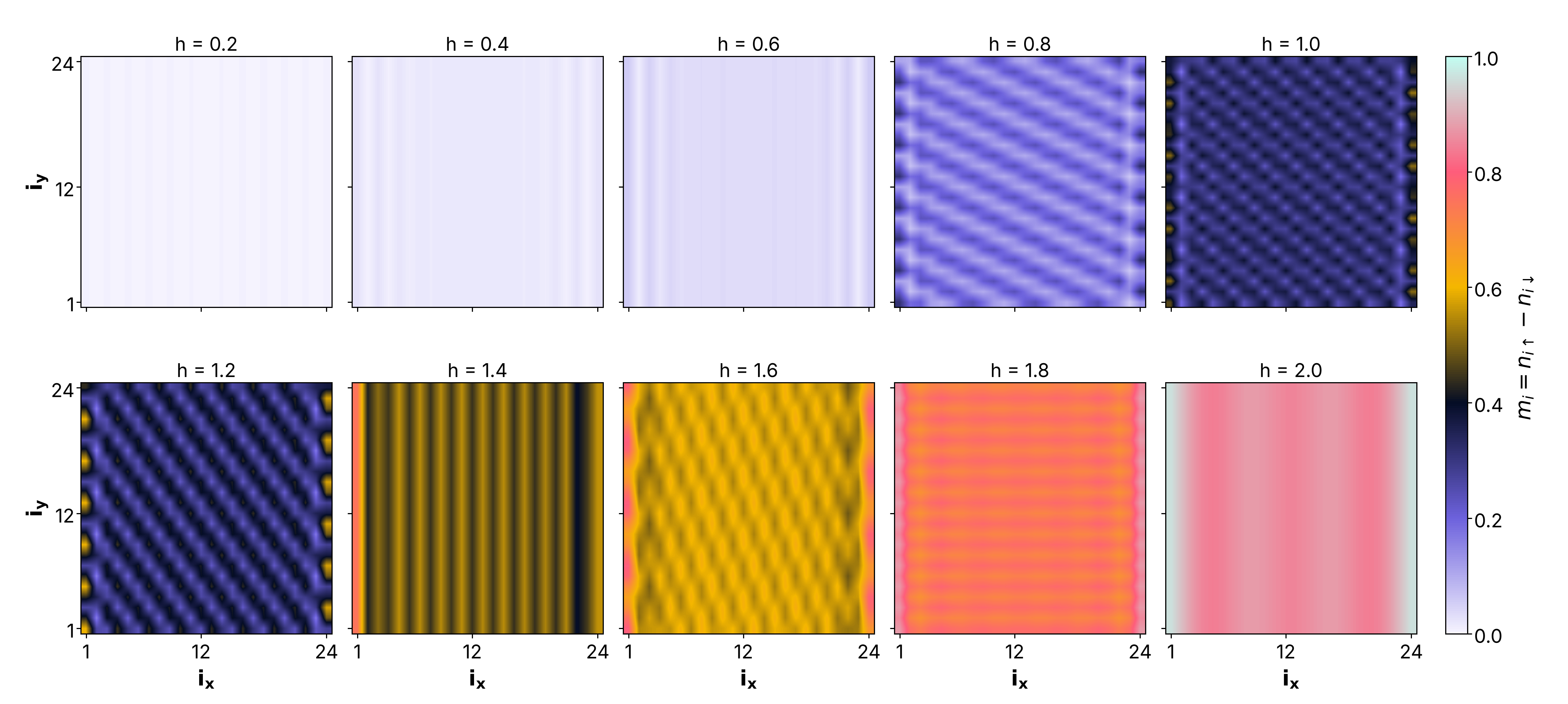}
\caption{MFT real-space maps at $\tnem=1.0$ for $h=0.2$ to $2.0$ ($L=24$). Top: pairing field $\Delta_i$. Bottom: magnetization $m_i=n_{i\upa}-n_{i\dna}$.}
\label{fig:zeemanmaps}
\end{figure}

Fig.~\ref{fig:zeemanmaps} shows the real-space MFT maps at $\tnem=1.0$ for $h=0.2$ to $2.0$. The pairing field $\Delta_i$ has stripes, uniform along $x$ and alternating along $y$, for $h\le0.6$ (the PDW with $\bm q=(0,\pi)$). At $h=0.8$, $1.0$ and $1.2$ the stripes are tilted (a non-collinear $\bm q$). At larger $h$ there is a checkerboard-like or tilted pattern (2D LO), and at $h=2.0$ there is no pairing. The magnetization $m_i=n_{i\upa}-n_{i\dna}$ is very small and almost uniform for $h\le0.6$. For $0.8\le h\le1.2$ it is larger and modulated together with $\Delta_i$, and at the largest fields it grows to almost full polarization.

\begin{figure}[!htb]
\centering
\includegraphics[width=0.9\columnwidth]{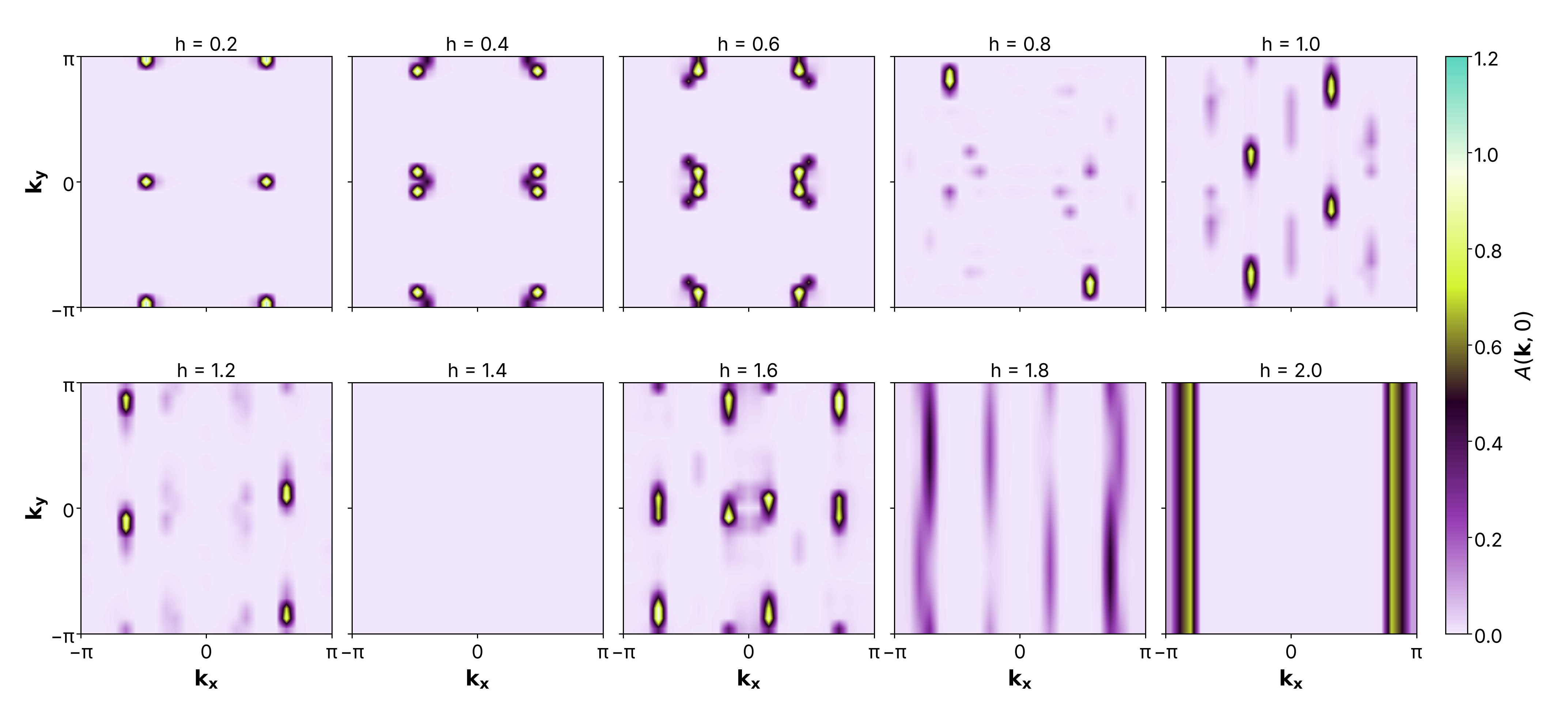}
\caption{MFT low-energy spectral weight $A(\bm k,0)$ at $\tnem=1.0$ for $h=0.2$ to $2.0$.}
\label{fig:zeemanfs}
\end{figure}

The mean-field low-energy spectral weight (Fig.~\ref{fig:zeemanfs}) has the spots of the PDW at $h=0.2$. They split along $k_y$ at $h=0.4$ and $0.6$, and we come back to this splitting below. At $h=0.8$, $1.0$ and $1.2$ the weight sits at a few spots that are shifted in $k_x$ and are not related by the four-fold symmetry, which points to a single modulation vector. At $h=1.4$ there is no weight at $\omega=0$, and at $1.6$ there are spots again. At $h=1.8$ and $2.0$ the weight is on vertical lines, which is the spin-split normal Fermi surface.

\subsection{Analytic estimate at $\tnem=1.0$}
\label{sec:zeeman_an}

\begin{figure}[!htb]
\centering
\includegraphics[width=\columnwidth]{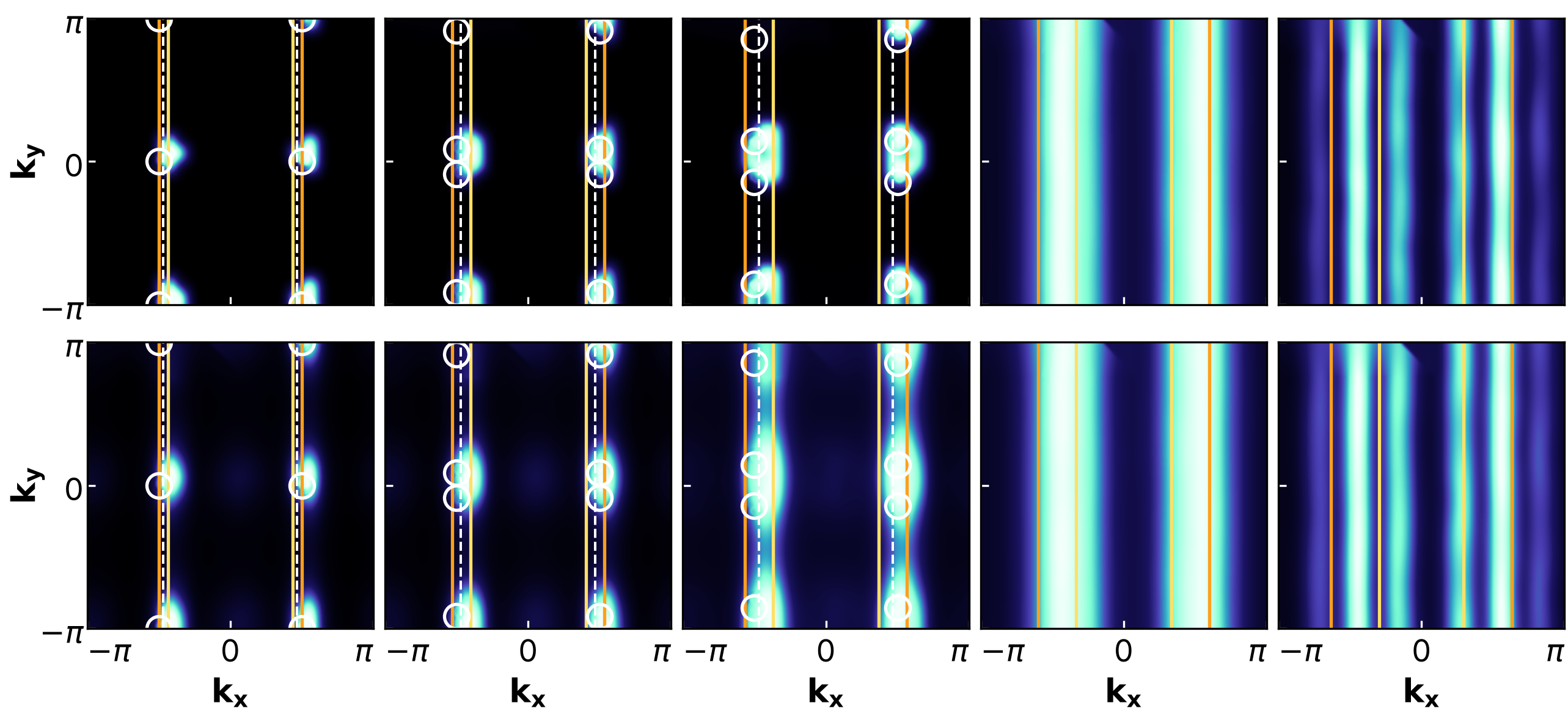}
\caption{MC low-energy spectral weight at $\tnem=1.0$ for $h=0.2$, $0.4$, $0.6$, $0.8$, $1.0$ (left to right) at $T=0.005$ (top) and $0.010$ (bottom). Orange and yellow lines: spin-split Fermi surfaces $\xi_{\bm k}=h$ and $\xi_{\bm k}=-h$. White dashed line: folded Fermi surface $\xi_{\bm Q-\bm k}=0$ (for $h<0.8$). Circles: predicted zero-energy points, Eq.~\eqref{eq:zeeman2}.}
\label{fig:fsoverlayz}
\end{figure}

For a fixed pairing configuration of the PDW, the Zeeman field shifts the Bogoliubov bands through $A_{\bm k}-h$ in Eq.~\eqref{eq:Epm}, because $S_{\bm k}$ does not depend on $h$. Within the low-field PDW regime, the MC results show that the dominant pairing momentum remains locked at $\bm Q=(0,\pi)$, in line with the polarized PDW of the main text. On $k_x=\pm\pi/2$ the zero-energy condition becomes, with $c=\cos k_y$,
\begin{equation}
4(t_y^{2}+|\Delta_y|^{2})\,c^{2}\pm4t_yh\,c+h^{2}-\mu^{2}-4|\Delta_y|^{2}=0 ,
\label{eq:zeeman}
\end{equation}
where the two signs belong to the two spin blocks. At the self-dual point, $t_y=0$, this gives
\begin{equation}
\sin^{2}k_y^{*}=\frac{h^{2}-\mu^{2}}{4|\Delta_y|^{2}} .
\label{eq:zeeman2}
\end{equation}
For $h<|\mu|=0.2$ there is no solution, so at the self-dual point the PDW has no zero-energy states at $k_x=\pm\pi/2$ (the gap minimum there is $|\mu|-h$). For $h>|\mu|$ zero-energy states appear at $k_y^*=0,\pi$ and move away from these points as $h$ grows. These are Bogoliubov Fermi pockets \cite{agterberg2017,brydon2018}. They explain the splitting of the spots that we see at $h=0.4$ and $0.6$ in Fig.~\ref{fig:zeemanfs}, while $\bm Q$ stays at $(0,\pi)$ in the MC. The threshold $h=|\mu|=0.2$ for the gapless pockets is much lower than $h_{c1}\approx0.8$, so a small magnetization is expected below $h_{c1}$. This fits the small $m_i$ of the MFT maps for $h\le0.6$. Fig.~\ref{fig:fsoverlayz} compares Eq.~\eqref{eq:zeeman2} with the MC maps, using the value of $|\Delta_y|$ that matches the $h=0$ map at $\tnem=1.0$. For $h\le0.6$ the MC spots follow the predicted pockets at both temperatures. For $h\ge0.8$ the single-$\bm Q$ description fails. The MC weight spreads along the spin-split normal Fermi surfaces $\xi_{\bm k}=\pm h$, which fits the change to the two-dimensional modulated state, and we show no prediction there.

\end{document}